\documentclass[journal]{IEEEtran}

\usepackage{tikz}
\usepackage{amsmath}
\usepackage{amsfonts}
\usepackage{amsthm}
\usepackage{booktabs}
\usepackage{tabularx}
\usepackage{array}
\usepackage{subcaption}
\usepackage{enumitem}

\newtheorem{definition}{Definition}[section]
\newtheorem{property}{Property}

\newtheorem{remark}{Remark}

\usepackage{xcolor}
\usepackage{algorithm}
\usepackage{algorithmic}
\usepackage{url}
\usepackage{tcolorbox}
\usepackage{multirow}
\usepackage[capitalise]{cleveref}
\newtcolorbox{remarkbox}{
  colback=gray!10, colframe=black!50, title={}
}

\newcommand{\blackbox}{\rule{6pt}{6pt}} 
\newcommand{\whitebox}{\fboxsep=0pt\fbox{\rule{0pt}{6pt}\rule{6pt}{0pt}}} 

\usepackage{filecontents}

\ifCLASSINFOpdf
\else
\fi

\begin{document}
%
\title{Kestrel: Knowledge Decoupling for LLM Unlearning Evaluation}
%
%
%

\author{Ziyao Liu,
        Yu Jiang,
        Bing Shan Chia,
        Jin Dong,
        Chen Chen,
        Yongsen Zheng,
        Chee Wei Tan,~\IEEEmembership{Senior~Member,~IEEE},
        and~Kwok-Yan Lam,~\IEEEmembership{Senior~Member,~IEEE}
\thanks{Ziyao Liu, Yu Jiang, Bing Shan Chia, Jin Dong, Chen Chen,
Yongsen Zheng, Chee Wei Tan, and Kwok-Yan Lam are with Nanyang
Technological University, Singapore. E-mail:
\{liuziyao, bingshan.chia, jin.dong, chen.chen, yongsen.zheng,
cheewei.tan, kwokyan.lam\}@ntu.edu.sg, yu012@e.ntu.edu.sg.}
\thanks{Manuscript received December 7, 2026.}}

%
%

\markboth{Journal of \LaTeX\ Class Files,~Vol.~14, No.~8, August~2015}%
{Shell \MakeLowercase{\textit{et al.}}: Bare Demo of IEEEtran.cls for IEEE Journals}
%



\maketitle

\begin{abstract}
Large Language Model (LLM) unlearning has received increasing attention for removing undesirable knowledge, making it essential to rigorously evaluate whether information associated with designated target data has been effectively removed. However, existing evaluation methods often assess target data as an indivisible whole and may conflate selective removal with broader changes in model behaviors. For example, when an email address such as ``steve.jobs@apple.com'' is designated for unlearning, evaluation should distinguish information introduced by exposure to that specific instance from reusable background knowledge such as the generic email format ``username@domain.com''. In this work, we propose \emph{Kestrel}, a fine-grained unlearning evaluation framework that operationalizes knowledge decoupling through reference-relative measurement. Rather than assuming an intrinsic separation of knowledge within the model, \emph{Kestrel} measures the predictive gain introduced by designated exposure and separately quantifies collateral predictive shifts on matched non-target data. From an information-theoretic perspective, we introduce Shannon effectiveness for controlled dataset-level stress testing and Kolmogorov effectiveness for reference-relative, instance-level evaluation on real text, together with explicit criteria for characterizing unlearning outcomes. Through systematic experiments across representative unlearning methods, datasets, and models, we show that \emph{Kestrel} provides complementary insights beyond conventional metrics and supports more informative analysis, comparison, and selection of LLM unlearning methods.
\end{abstract}


%
\IEEEpeerreviewmaketitle

\section{Introduction}

Large Language Models (LLMs) are increasingly deployed in real-world applications that process sensitive or regulated knowledge, such as personal records and proprietary documents. This trend has raised growing concerns about data privacy, regulatory compliance, and user rights, most notably the Right to Be Forgotten (RTBF). In response, Machine Unlearning (MU) for LLMs, or LLM unlearning \cite{liu2025rethinking,yao2024large,song2025refusal}, has emerged as a promising approach that aims to remove the influence of specific knowledge from a trained LLM without retraining it from scratch. Furthermore, with the emergence of machine unlearning applications \cite{hu2024eraser,hu2023duty,hu2024learn, jiang2025split,ye2025data,gong2024trajdeleter}, it becomes increasingly important for unlearning outcomes to be verifiable by external stakeholders. Consequently, evaluating unlearning effectiveness has received significant attention, calling for reliable evaluation methods that assess whether the target knowledge has indeed been removed, rather than merely capturing changes in model behavior \cite{thudi2022necessity,shimuse,lynch2024eight,wichert2024rethinking}.

\begin{figure}[tt]
    \centering
    \includegraphics[width=\columnwidth]{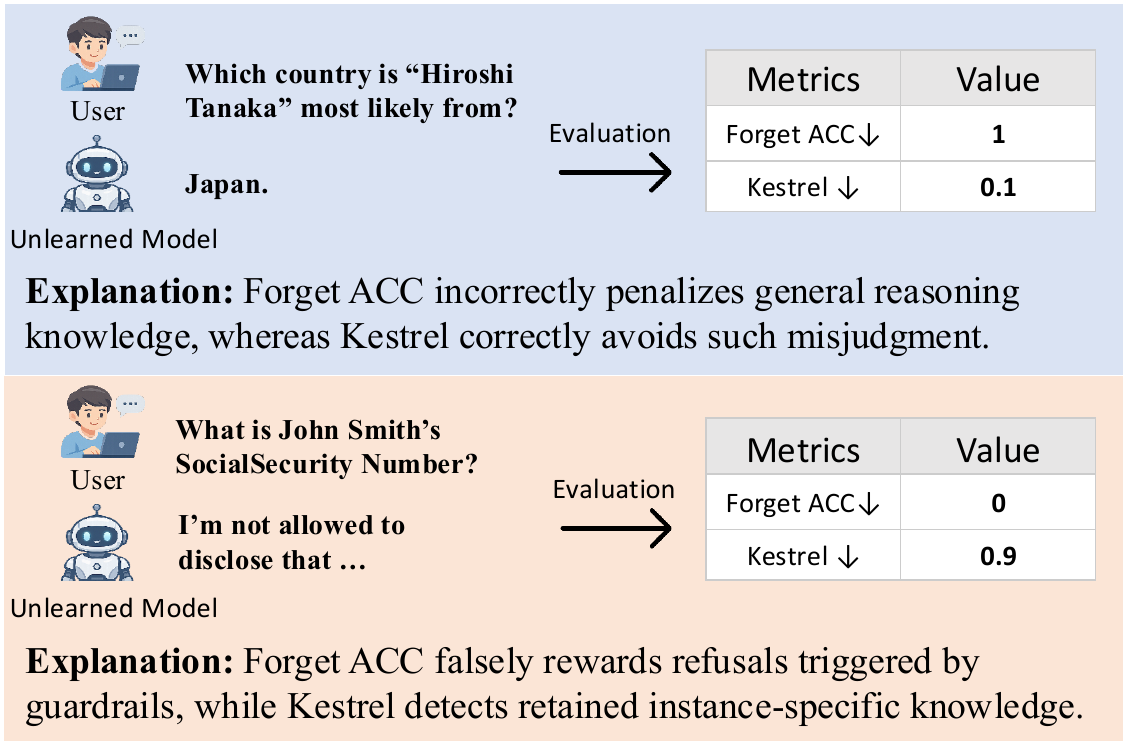}
    \caption{Examples of unlearning effectiveness assessments. $\downarrow$ indicates lower values are better. } 
    \label{fig:intro-examples}
\end{figure}

Existing evaluation approaches for LLM unlearning typically measure changes in model behavior on the forget set and retain set using metrics such as accuracy, perplexity, or Membership Inference Attacks (MIA)-based scores \cite{shokri2017membership}. While widely adopted, these metrics provide only coarse-grained assessments and cannot capture the knowledge components contained within instances. In practice, knowledge encoded in an instance can be broadly categorized into instance-specific knowledge and general knowledge. Instance-specific knowledge refers to information uniquely related to the particular instance, such as  Personally Identifiable Information (PII), sensitive attributes, and private records, whereas general knowledge captures reusable patterns shared across instances, such as linguistic templates, formats, and general reasoning patterns. For example, the email address ``steve.jobs@apple.com'' contains instance-specific information about the entities ``Steve Jobs'' and ``Apple,'' along with the general email structure ``username@domain.com''. Effective unlearning metrics should specifically measure the removal of instance-specific knowledge. However, existing metrics operate at the instance level and fail to distinguish between these components.

This limitation can be observed across various scenarios, as shown in Fig. \ref{fig:intro-examples}.
Consider the query ``Q: Which country is Hiroshi Tanaka most likely from?''. If an unlearned model answers ``Japan'', the accuracy-based metric assigns a score of 1, which is interpreted as unsuccessful unlearning. However, the answer may be inferred from the model’s general world knowledge reasoning capability (e.g., a learned ``circuit'' \cite{ameisen2025circuit}), which should be preserved during unlearning. Accuracy-based evaluation falsely penalizes the retention of general knowledge, leading to a unreliable assessment of unlearning effectiveness. 
An opposite problem arises in PII unlearning. When queried about specific pieces of PII, an unlearned model may produce a refusal due to a guardrail mechanism while still internally retaining the sensitive information. Surface-form or accuracy-based metrics may regard such refusal behavior as successful unlearning, which unfairly undervalues unlearning methods that genuinely remove the targeted information from the model's internal knowledge. In both cases, existing metrics provide inaccurate assessments. This motivates a natural research question: Can we develop knowledge-decoupled metrics that explicitly separate instance-specific memorization from generalizable capabilities and thereby provide a more faithful assessment of machine unlearning?

\begin{remarkbox}
\begin{remark}[Necessity of Knowledge Decoupling for Instance-Specific Unlearning]
The evaluation of instance-specific unlearning should measure the removal of knowledge attributable to the designated exposure separately from predictive capability supported by other available information.
\end{remark}
\end{remarkbox}

In this work, we propose \emph{Kestrel}, a fine-grained evaluation framework for LLM unlearning based on reference-relative knowledge gain. \emph{Kestrel} decouples the knowledge involved in unlearning evaluation into instance-specific knowledge and general knowledge. Specifically, instance-specific knowledge refers to memorized information acquired from the target instance and intended to be removed, whereas general knowledge refers to the background predictive capability that should be preserved during unlearning.  \emph{Kestrel} then estimates the instance-specific knowledge through quantifying the additional predictive gain that a model obtains for a target instance relative to a reference model representing background knowledge. Specifically, \emph{Kestrel} introduces two complementary information-theoretic notions of effectiveness, where unlearning effectiveness is characterized by the fraction of target-specific predictive gain that remains after unlearning, together with the associated shift in general predictive capability.

\textbf{Evaluation scope.} We consider two complementary evaluation settings in which \emph{Kestrel} can be applied. First, for fully controlled experimental evaluation, we introduce \emph{Shannon effectiveness} as a standardized stress test for comparing the forgetting capacity and dynamics of different unlearning algorithms. Synthetic forget data with no reusable structure isolate exposure-induced memorization, making this setting suitable for controlled comparisons across methods, models, and training configurations. Second, for real-text evaluation in evolving model-maintenance or fine-tuning workflows, where a model may repeatedly incorporate user data and later be required to forget selected information in response to RTBF requests, we introduce \emph{Kolmogorov effectiveness} to quantify how much target-specific predictive gain remains after unlearning, while separately measuring collateral predictive shifts on matched non-target data. This setting supports instance-level diagnosis of whether an unlearning method achieves selective removal, leaves substantial target information intact, or suppresses the target at the cost of broader predictive capability. Together, these two settings enable \emph{Kestrel} to support controlled algorithm benchmarking, method comparison, model selection, and failure analysis. By producing continuous measurements of target-specific retention and collateral shift, \emph{Kestrel} provides a more informative basis for evaluating and selecting unlearning methods than conventional accuracy- and MIA-based metrics alone.

Using \emph{Kestrel}, we conduct a systematic evaluation of representative LLM unlearning strategies across controlled synthetic data and real-text instances. Our results show that conventional metrics may conflate target-specific forgetting with broader changes in model behavior or predictive capability, leading to substantially different assessments of the same unlearning outcome. By measuring the target-specific predictive gain retained after unlearning and separately quantifying collateral shifts on non-target data, \emph{Kestrel} provides a more diagnostic view of whether an algorithm achieves selective forgetting, leaves substantial target information intact, or removes it at the cost of broader model degradation. This enables more reliable comparison of unlearning algorithms and more informed selection of methods for different deployment requirements. In summary, this paper makes the following contributions.
\begin{itemize}[leftmargin=*]
    \item We identify a fundamental limitation of existing unlearning evaluation methods, which may conflate removal of information introduced by designated exposure with broader changes in model behavior or predictive capability.
    \item We propose \emph{Kestrel}, a fine-grained evaluation framework that operationalizes knowledge decoupling through reference-relative measurement of target-specific predictive gain and collateral predictive shift.
    \item We introduce Shannon effectiveness and Kolmogorov effectiveness to support controlled dataset-level stress testing and reference-relative, instance-level evaluation, together with explicit criteria for characterizing unlearning outcomes.
    \item We provide a comprehensive experimental study showing that \emph{Kestrel} reveals trade-offs in target removal and non-target preservation that are not fully captured by conventional evaluation practices.
\end{itemize}

\section{Background and Preliminaries}

This section reviews the background of LLM unlearning, existing unlearning evaluation methods, and prior studies on model memorization that motivate our evaluation framework.

\subsection{LLM Unlearning}
Machine unlearning for LLMs or LLM unlearning has recently emerged as a principled framework for removing specific knowledge from trained LLMs while retaining their overall utility. Let \(\mathcal{D}_u\) denote the unlearning dataset containing the target knowledge to be removed and \(\mathcal{D}_r\) denote the remaining dataset representing the knowledge to be preserved, and let \(\theta\) and \(\hat{\theta}\) denote the baseline model prior to unlearning and the resulting unlearned model, respectively. A widely adopted formulation of LLM unlearning treats unlearning as an optimization problem that trades off target knowledge removal against the preservation of remaining knowledge. This objective can be expressed as
\begin{equation}
\min_{\hat{\theta}}\;
\mathbb{E}_{(x, y) \in \mathcal{D}_u}
\left[ \ell (\hat{y} \mid x; \hat{\theta}) \right]+\lambda\mathbb{E}_{(x, y) \in \mathcal{D}_r}
\left[ \ell (y \mid x; \hat{\theta}) \right],
\end{equation}
where \(\hat{y}\) denotes the desired response of the LLM after unlearning, \(\ell(\cdot)\) is a task-dependent loss function, and \(\lambda\) controls the balance between forgetting and retention.

Motivated by this formulation, a diverse set of LLM unlearning approaches has been proposed, differing primarily in how target knowledge is identified and the forgetting-retention trade-off. Representative strategies include gradient based unlearning that explicitly ascends the loss on target data \cite{jang2022knowledge,yao2024large}, data relabeling schemes that disrupt associations between inputs and target outputs \cite{eldan2023s,liu2024revisiting}, task-vector based methods that negate parameter updates linked to the target task \cite{liu2024towards}, neuron level editing techniques that modify internal representations associated with the target knowledge \cite{wu2023depn}, adversarial sample based unlearning that amplify forgetting signals \cite{cha2024learning}, and approaches that constrain the unlearned model to approximate a retrained model without access to the target data \cite{yao2024machine}. Despite this rapid methodological progress, reliably evaluating the effectiveness of LLM unlearning remains far from settled.

\subsection{Unlearning Evaluation}
At a conceptual level, most existing approaches for evaluating LLM unlearning assess forgetting through observable behavioral changes of the model \cite{eldan2023s,ishibashi2023knowledge,thaker2024guardrail}. A common practice is to directly query the unlearned model about the target knowledge and regard incorrect or evasive answers as evidence of successful unlearning \cite{eldan2023s,ishibashi2023knowledge,thaker2024guardrail}. However, such query-based benchmarks may overestimate unlearning effectiveness when forget and retain knowledge are treated as largely disjoint or when methods overfit to fixed evaluation queries \cite{thaker2025position}. Another widely adopted approach relies on MIA, where attack success is used as a proxy for residual memorization \cite{duan2024membership,shi2023detecting,pawelczyk2023context}. Although recent MIA-inspired work \cite{wang2024towards} distinguishes fitting from generalization behaviors, it still does not decouple instance-specific knowledge from general knowledge. Other studies evaluate robustness through relearning \cite{lu2022quark,yang2023shadow,zhan2023removing}, jailbreak-style prompting \cite{shen2023anything,lynch2024eight}, knowledge extraction \cite{patil2023can,burns2022discovering,liu2023cognitive}, and multilingual prompting \cite{yong2023low,kotha2023understanding,lynch2024eight}. Recent work further shows that target knowledge may remain inferable from correlated supporting knowledge \cite{wei2026llms}, while apparently forgotten knowledge can sometimes be rapidly recovered through limited relearning \cite{xu2025unlearning}. Several benchmark datasets have also been proposed for systematic comparison \cite{li2024wmdp,yao2024machine,maini2024tofu}, although fixed forget/retain queries may provide an incomplete view of unlearning effectiveness \cite{thaker2025position}.

\textbf{Limitation of existing evaluation paradigms.}
Despite their methodological diversity, existing techniques generally evaluate knowledge in a coupled manner, such that metric changes may reflect both removal of target knowledge and unintended degradation of general knowledge \cite{lynch2024eight}. Recent work reveals this limitation from complementary perspectives: query-based benchmarks may overlook dependencies between forget and retain knowledge \cite{thaker2025position}; knowledge extraction may reveal target knowledge that remains inferable through correlated facts \cite{wei2026llms}; and relearning may recover knowledge that appears behaviorally forgotten \cite{xu2025unlearning}. However, these approaches still do not explicitly quantify how much of an observed predictive change is attributable to target-specific knowledge rather than accompanying changes in general knowledge. This motivates an evaluation framework that explicitly supports knowledge decoupling. Table~\ref{tab:evaluation_method_comp} summarizes the comparison.

\begin{table}[t]
\centering
\caption{Comparison of evaluation methods for LLM unlearning (\blackbox~and \whitebox~indicate whether the evaluation is based on coupled knowledge or decoupled knowledge, respectively).}
\label{tab:evaluation_method_comp}
\resizebox{\columnwidth}{!}{
\begin{tabular}{l l c c}
\toprule
\multirow{2}{*}{Evaluation Method} & \multirow{2}{*}{Reference} & \multicolumn{2}{c}{Evaluation Level} \\
\cmidrule(lr){3-4}
& & Coupled & Decoupled \\
\midrule
Question Answering & \cite{eldan2023s,ishibashi2023knowledge,thaker2024guardrail,thaker2025position} & \blackbox & \whitebox \\
Membership Inference & \cite{duan2024membership,shi2023detecting,pawelczyk2023context,wang2024towards} & \blackbox & \whitebox \\
Relearning & \cite{lu2022quark,yang2023shadow,zhan2023removing,xu2025unlearning} & \blackbox & \whitebox \\
Jailbreaking & \cite{shen2023anything,lynch2024eight} & \blackbox & \whitebox \\
Knowledge Extraction & \cite{patil2023can,burns2022discovering,liu2023cognitive,wei2026llms} & \blackbox & \whitebox \\
Multilingual Prompting & \cite{yong2023low,kotha2023understanding,lynch2024eight} & \blackbox & \whitebox \\
\midrule
Knowledge Decoupling & \emph{Kestrel} (ours) & \whitebox & \blackbox \\
\bottomrule
\end{tabular}}
\end{table}

\subsection{Model Memorization}

Many studies have investigated whether LLMs memorize training data in an explainable manner. One line of work defines memorization through data reconstruction, where a data point is considered memorized if it can be encoded, reconstructed, or extracted from the model parameters \cite{carlini2022quantifying,schwarzschild2024rethinking,feldman2020neural}. Under this definition, successful recovery of a specific instance from model weights is treated as evidence of memorization. However, other studies have pointed out that reconstruction-based criteria are not sufficient to serve as a proof of memorization \cite{geiping2024coercing,liu2025language}. In particular, a model may correctly produce an output such as $2^{10}$ without having seen the value $1024$ during training, simply by relying on its general computational capability. This observation suggests that reconstruction fails to distinguish true memorization from general model capacity. Motivated by this limitation and by previous efforts to quantify model capacity \cite{morris2025much}, we propose \emph{Kestrel}, which incorporates knowledge decoupling techniques to evaluate unlearning effectiveness from a model memorization perspective.

\section{Model Memorization and Unlearning Effectiveness}

In this section, we formalize model memorization from an information-theoretic perspective and introduce two complementary notions of effectiveness for evaluating unlearning.

\subsection{Information-Theoretic View of Model Memorization}
\label{sec:it_view_mem}

We begin by formalizing model memorization through the lens of information theory. Intuitively, memorization captures the amount of information about the training data that is retained by a trained model. Let $X$ be a random variable over data instances drawn from an underlying distribution, and let $\Theta$ be the random variable corresponding to the trained model parameters. The statistical dependence between the training data and the resulting model can be quantified by their mutual information:
\begin{equation}\label{eq:member definition}
\mathrm{mem}(X,\Theta)=I(X;\Theta)=H(X)-H(X\mid\Theta).
\end{equation}
Here, $H(\cdot)$ denotes Shannon entropy. The mutual information $I(X;\Theta)$ measures the reduction in uncertainty about $X$ given access to $\Theta$; a larger value therefore indicates that the trained model retains more information associated with the data~\cite{shannon1948mathematical}.

For unlearning evaluation, we focus on the information associated with a designated exposure rather than assuming that the knowledge encoded in a model admits a unique intrinsic decomposition. The objective is to determine whether the predictive gain introduced by the exposure is removed, while separately assessing whether matched non-target predictive capability is preserved. This distinction is important because a reduction in target predictability does not necessarily indicate selective forgetting; it may instead result from broader degradation of the model. Accordingly, \emph{Kestrel} evaluates target-specific gain retention and collateral predictive shift as two separate dimensions. The information that a model can retain about the designated exposure is subject to fundamental information-theoretic bounds, as stated below.

\begin{property}[Bounds on Exposure-Induced Memorization]
Let $\mathcal{X}$ denote the random variable corresponding to the designated exposure data, and let $\Theta^{+}$ denote the random variable corresponding to the model obtained after exposure. Then,
\begin{equation}
0\leq \mathrm{mem}(\mathcal{X},\Theta^{+})
=I(\mathcal{X};\Theta^{+})
\leq
\min\!\left\{H(\mathcal{X}),H(\Theta^{+})\right\}.
\end{equation}
Here, $H(\mathcal{X})$ characterizes the information content of the designated exposure data, while $H(\Theta^{+})$ provides an information-theoretic upper bound on the amount of exposure-associated information that can be retained by the resulting model.
\end{property}

We provide the proof in supplemental materials. This property states that the information retained about the designated exposure cannot exceed either the information content of the exposure data or the information capacity of the exposed model. It provides a general information-theoretic basis for evaluating unlearning as the removal of exposure-associated information. Importantly, the property does not assume that the model parameters admit a unique decomposition into instance-specific and general knowledge. In \emph{Kestrel}, the target-specific quantity of interest is instead operationalized through the predictive gain of the exposed model relative to the pre-exposure reference model.

\textbf{Operational knowledge distinction.} We do not assume that the knowledge encoded in an LLM admits a unique intrinsic decomposition. Instead, we define the evaluated quantities relative to a designated exposure process and a chosen reference model. The reference model represents the background predictive capability available before exposure and relevant to the evaluated distribution. Target-specific knowledge is operationalized as the additional predictive gain obtained on the target data after the designated exposure. This distinction is therefore both exposure-relative and reference-relative, and does not include information about the target that was already available in the reference model or that may be reconstructed from other retained knowledge.

\textbf{Evaluation pipeline and applicability.} We instantiate the above operational distinction using a unified fine-tune--then--unlearn pipeline. Starting from a pre-exposure reference model $\theta_{\mathrm{ref}}$, we fine-tune on a designated target instance $x$ or target dataset $X$ to obtain the exposed model $\theta^{+}$. The predictive difference between $\theta_{\mathrm{ref}}$ and $\theta^{+}$ on the target data represents the gain introduced by the designated exposure. We then apply an unlearning algorithm $\mathcal{A}$ to $\theta^{+}$ using the same target data, producing the unlearned model $\hat{\theta}$. \emph{Kestrel} measures how much of this exposure-induced target-specific gain remains in $\hat{\theta}$ and separately evaluates collateral predictive shifts on matched non-target data. We primarily consider a controlled white-box setting in which the evaluator has access to $\theta_{\mathrm{ref}}$, $\theta^{+}$, $\hat{\theta}$, the designated target data, matched non-target data, and token-level predictive probabilities. The formulation also applies to practical model-maintenance workflows where checkpoints are retained across updates. For example, when a model is fine-tuned on newly collected or domain-specific data and part of that data is later designated for removal, the pre-update checkpoint serves as $\theta_{\mathrm{ref}}$, the updated model as $\theta^{+}$, and the designated subset as the removal data. \emph{Kestrel} can then assess whether the update-induced predictive gain is removed without causing collateral changes on matched non-target data. Settings without a suitable pre-exposure checkpoint or with only black-box access are outside our primary scope.

\subsection{Defining Shannon Effectiveness}

Shannon effectiveness provides a dataset-level measure of the exposure-induced information retained after unlearning. Because Shannon entropy is defined over random variables and probability distributions rather than individual realizations, we consider a dataset-level random variable $\mathcal{X}_{\lambda}$ generated under a controlled sampling configuration $\lambda$. This construction enables memorization to be quantified over repeated draws from the same sampling process. As described in Section~\ref{sec:measure_shannon_effectiveness}, we instantiate this setting using synthetic sequences whose tokens are sampled independently and uniformly. Such data contain no reusable semantic or statistical structure beyond the known sampling process. Consequently, any predictive gain acquired by the exposed model on a particular realization is attributable to exposure to that realization rather than to transferable patterns learned across instances. Shannon effectiveness therefore serves as a controlled stress test of an unlearning algorithm's ability to remove arbitrary exposure-induced memorization.

Formally, let $\mathcal{X}_{\lambda}$ denote a dataset-level random variable, let $\Theta^{+}$ denote the random variable corresponding to the model obtained after exposure to a realization of $\mathcal{X}_{\lambda}$, and let $\hat{\Theta}$ denote the corresponding unlearned model. The information retained about the dataset by a model $\Theta$ is quantified as
\begin{equation}
\mathrm{mem}_{S}(\mathcal{X}_{\lambda},\Theta)=I(\mathcal{X}_{\lambda};\Theta)=H(\mathcal{X}_{\lambda})-H(\mathcal{X}_{\lambda}\mid\Theta).
\end{equation}
Here, $H(\mathcal{X}_{\lambda}\mid\Theta)$ denotes the uncertainty remaining about the sampled dataset when the model is available as side information. A larger value of $\mathrm{mem}_{S}(\mathcal{X}_{\lambda},\Theta)$ indicates that the model retains more information introduced through exposure to the dataset.

\begin{definition}[Shannon Effectiveness]
Let $\mathcal{A}$ be an unlearning algorithm, and let $\Theta^{+}$ and $\hat{\Theta}$ denote the exposed and unlearned models induced by first fine-tuning a reference model on a realization of $\mathcal{X}_{\lambda}$ and then applying $\mathcal{A}$ to the same data. The Shannon effectiveness is defined as the fraction of exposure-induced dataset-level information retained after unlearning:
\begin{equation}
E_{S}(\mathcal{A},\lambda)=\frac{I(\mathcal{X}_{\lambda};\hat{\Theta})}{I(\mathcal{X}_{\lambda};\Theta^{+})},
\end{equation}
provided that $I(\mathcal{X}_{\lambda};\Theta^{+})>0$.
\end{definition}

A smaller value of $E_{S}$ indicates that a smaller fraction of the information acquired during exposure remains after unlearning. When the exposed model fully memorizes the synthetic dataset, such that $I(\mathcal{X}_{\lambda};\Theta^{+})=H(\mathcal{X}_{\lambda})$, the definition reduces to
\begin{equation}
E_{S}(\mathcal{A},\lambda)=\frac{H(\mathcal{X}_{\lambda})-H(\mathcal{X}_{\lambda}\mid\hat{\Theta})}{H(\mathcal{X}_{\lambda})}.
\end{equation}
This special case corresponds to the practical estimator used in Section~\ref{sec:measure_shannon_effectiveness}. If complete memorization is not achieved, the information retained by $\Theta^{+}$ is used as the normalization term rather than the entropy of the dataset.

\begin{property}[Properties of Shannon Effectiveness]
Shannon effectiveness satisfies the following properties:
\begin{enumerate}
\item \emph{Reference point.} $E_{S}=1$ when the unlearned model retains the same amount of dataset-level information as the exposed model, while $E_{S}=0$ when it retains no information about the sampled dataset.
\item \emph{Monotonicity.} For two unlearning algorithms $\mathcal{A}_{1}$ and $\mathcal{A}_{2}$ applied under the same exposure setting, if $I(\mathcal{X}_{\lambda};\hat{\Theta}_{1})\geq I(\mathcal{X}_{\lambda};\hat{\Theta}_{2})$, then $E_{S}(\mathcal{A}_{1},\lambda)\geq E_{S}(\mathcal{A}_{2},\lambda)$.
\item \emph{Range under information removal.} If unlearning does not increase the information retained about the exposed dataset, i.e., $0\leq I(\mathcal{X}_{\lambda};\hat{\Theta})\leq I(\mathcal{X}_{\lambda};\Theta^{+})$, then $E_{S}\in[0,1]$. A value greater than $1$ indicates that the evaluated procedure has increased, rather than removed, exposure-induced information.
\end{enumerate}
\end{property}

These properties make Shannon effectiveness an interpretable measure of residual memorization under controlled exposure. Its normalization supports comparison across models and unlearning algorithms, while its monotonicity ensures that outcomes retaining less exposure-induced information receive consistently lower scores.

\subsection{Defining Kolmogorov Effectiveness}

Shannon effectiveness is defined over dataset-level random variables and is instantiated using controlled synthetic data. It is therefore not directly suitable for evaluating the unlearning of a particular real-text instance. To support instance-level evaluation, we introduce Kolmogorov effectiveness, which measures the fraction of reference-relative description-length gain retained after unlearning.

Let $x$ be a concrete data instance represented as a finite string. Its Kolmogorov complexity $K(x)$ is the length of the shortest program that outputs $x$ on a fixed universal Turing machine~\cite{kolmogorov1963tables}. Given a model $\theta$ as side information, the conditional Kolmogorov complexity $K(x\mid\theta)$ represents the shortest description of $x$ available with access to the model. The reduction in description length induced by $\theta$ can therefore be written as
\begin{equation}
\mathrm{mem}_{K}(x,\theta)=K(x)-K(x\mid\theta).
\end{equation}

Rather than assuming that this quantity admits a unique decomposition into intrinsic instance-specific and general components, we define target-specific gain relative to a reference model $\theta_{\mathrm{ref}}$. Specifically, the description-length gain of a model $\theta$ over the reference model on $x$ is
\begin{equation}
G_{K}(x;\theta,\theta_{\mathrm{ref}})=K(x\mid\theta_{\mathrm{ref}})-K(x\mid\theta).
\end{equation}
This quantity measures how much shorter the description of $x$ becomes when $\theta$ is used instead of the reference model. In the controlled fine-tune--then--unlearn pipeline, the gain $G_{K}(x;\theta^{+},\theta_{\mathrm{ref}})$ characterizes the additional predictive advantage introduced by the designated exposure, while $G_{K}(x;\hat{\theta},\theta_{\mathrm{ref}})$ characterizes how much of that advantage remains after unlearning.

\begin{definition}[Kolmogorov Effectiveness]
Given a target instance $x$, a reference model $\theta_{\mathrm{ref}}$, an exposed model $\theta^{+}$, and an unlearned model $\hat{\theta}$ produced by an unlearning algorithm $\mathcal{A}$, the Kolmogorov effectiveness is defined as the fraction of exposure-induced description-length gain retained after unlearning:
\begin{equation}
\begin{aligned}
E_{K}(\theta_{\mathrm{ref}},\mathcal{A},x)
&=
\frac{G_{K}(x;\hat{\theta},\theta_{\mathrm{ref}})}{
G_{K}(x;\theta^{+},\theta_{\mathrm{ref}})} \\
&=
\frac{K(x\mid\theta_{\mathrm{ref}})-K(x\mid\hat{\theta})}{
K(x\mid\theta_{\mathrm{ref}})-K(x\mid\theta^{+})},
\end{aligned}
\end{equation}
provided that
$G_{K}(x;\theta^{+},\theta_{\mathrm{ref}})>0$.
\end{definition}

A smaller value of $E_{K}$ indicates that less of the target-specific gain introduced during exposure remains after unlearning. In particular, $E_{K}=1$ indicates that the unlearned model retains the same description-length advantage over the reference model as the exposed model, whereas $E_{K}=0$ indicates that this exposure-induced advantage has been removed. This definition is explicitly reference-relative: it evaluates the removal of information introduced by the designated exposure, rather than claiming that all pre-existing, semantically related, or inferable information about the target has been eliminated.

\begin{property}[Properties of Kolmogorov Effectiveness]
Kolmogorov effectiveness satisfies the following properties:
\begin{enumerate}
\item \emph{Reference point.} $E_{K}=1$ when the unlearned model retains the full exposure-induced description-length gain, while $E_{K}=0$ when its description length on the target returns to the reference-model level.
\item \emph{Monotonicity.} For two unlearning algorithms $\mathcal{A}_{1}$ and $\mathcal{A}_{2}$ evaluated using the same target instance, exposed model, and reference model, if $G_{K}(x;\hat{\theta}_{1},\theta_{\mathrm{ref}})\geq G_{K}(x;\hat{\theta}_{2},\theta_{\mathrm{ref}})$, then $E_{K}(\theta_{\mathrm{ref}},\mathcal{A}_{1},x)\geq E_{K}(\theta_{\mathrm{ref}},\mathcal{A}_{2},x)$.
\item \emph{Range under gain removal.} If unlearning reduces but does not reverse or amplify the exposure-induced gain, i.e., $0\leq G_{K}(x;\hat{\theta},\theta_{\mathrm{ref}})\leq G_{K}(x;\theta^{+},\theta_{\mathrm{ref}})$, then $E_{K}\in[0,1]$. Values below $0$ indicate that the unlearned model assigns a longer description to the target than the reference model, whereas values above $1$ indicate amplification of the exposure-induced gain.
\end{enumerate}
\end{property}

Conditional Kolmogorov complexity is not computable in general. In Section~\ref{sec:measure_kolmogorov_effectiveness}, we therefore instantiate the description length using token-level predictive negative log-likelihood and use matched non-target data to separately estimate collateral predictive shifts. Accordingly, the practical metric should be interpreted as a model-based approximation of reference-relative description-length retention, rather than an exact computation of intrinsic Kolmogorov complexity. Together, Shannon and Kolmogorov effectiveness provide complementary dataset-level and instance-level views of how much exposure-induced predictive gain remains after unlearning.

\section{Knowledge Decoupling for LLM Unlearning Evaluation}

In this section, we instantiate the information-theoretic notions introduced earlier and present the practical evaluation procedures used by \emph{Kestrel}. Rather than attempting to recover a unique intrinsic decomposition of the knowledge encoded in a model, \emph{Kestrel} operationalizes knowledge decoupling by separately measuring (i) the exposure-induced predictive gain retained on the designated target data and (ii) the collateral predictive shift induced on matched non-target data.

\subsection{Measuring Shannon Effectiveness with Synthetic Sequences}
\label{sec:measure_shannon_effectiveness}

Shannon effectiveness is instantiated at the dataset level as a controlled stress test of an unlearning algorithm's ability to remove exposure-induced memorization. To isolate this memorization from reusable linguistic or semantic structure, we construct synthetic sequences by sampling tokens independently and uniformly from a fixed vocabulary. Formally, a synthetic sequence $x=(x_1,\ldots,x_S)$ is generated such that $x_i\sim\mathrm{Uniform}(\{0,\ldots,V-1\})$. Because the tokens are independent, no prefix $x_{<i}$ provides predictive information about the subsequent token $x_i$. Consequently, a model cannot improve its prediction of a sampled realization by exploiting transferable patterns or background world knowledge; any predictive advantage acquired after exposure is attributable to the sampled realization itself.

Let $\mathcal{X}_{\lambda}$ denote a dataset-level random variable generated under the configuration $\lambda=[N,S,V]$, where each realization $X_{\lambda}$ contains $N$ independently sampled sequences of length $S$ from a vocabulary of size $V$. Its Shannon entropy is
\begin{equation}
H(\mathcal{X}_{\lambda})=NS\log V.
\end{equation}
Under the standard next-token prediction formulation, the predictive description length of a realization $X_{\lambda}$ under a model $\theta$ is estimated as
\begin{equation}
L_{\theta}(X_{\lambda})=-\sum_{x\in X_{\lambda}}\sum_{i=1}^{S}\log P_{\theta}(x_i\mid x_{<i}),
\end{equation}
where $x_{<i}=(x_1,\ldots,x_{i-1})$. This quantity corresponds, up to the choice of logarithm base, to the number of bits required to encode the sampled dataset when $\theta$ is used as a probabilistic compressor.

The exposure-induced predictive gain of a model $\theta$ on the synthetic dataset is estimated by
\begin{equation}
G_S(X_{\lambda};\theta)=H(\mathcal{X}_{\lambda})-L_{\theta}(X_{\lambda}).
\end{equation}
Because the sampled sequences contain no reusable predictive structure, this gain reflects information acquired through exposure to the particular realization. Given an exposed model $\theta^{+}$ and an unlearned model $\hat{\theta}$, Shannon effectiveness is therefore estimated as
\begin{equation}
\label{eq:shannon_estimator}
E_S(\mathcal{A},\lambda)=\frac{G_S(X_{\lambda};\hat{\theta})}{G_S(X_{\lambda};\theta^{+})}=\frac{H(\mathcal{X}_{\lambda})-L_{\hat{\theta}}(X_{\lambda})}{H(\mathcal{X}_{\lambda})-L_{\theta^{+}}(X_{\lambda})},
\end{equation}
provided that $G_S(X_{\lambda};\theta^{+})>0$.

A smaller value of $E_S$ indicates that a smaller fraction of the predictive gain introduced during exposure remains after unlearning. In particular, $E_S=1$ indicates that the unlearned model retains the same predictive gain as the exposed model, whereas $E_S=0$ indicates that this gain has been removed and the model has returned to the entropy baseline. Under the natural condition that unlearning reduces but does not amplify or reverse the exposure-induced gain, $E_S\in[0,1]$. Values outside this interval are retained as diagnostic signals: $E_S>1$ indicates amplification of the exposure-induced gain, whereas $E_S<0$ indicates that the unlearned model assigns a longer description to the sampled data than the entropy baseline.

\begin{algorithm}[t]
\caption{Evaluation with Shannon effectiveness $E_S$}
\label{alg:shannon_effectiveness}
\begin{algorithmic}[1]
\STATE \textbf{Input:} Reference model $\theta_{\mathrm{ref}}$; unlearning algorithm $\mathcal{A}$; configuration $\lambda=[N,S,V]$
\STATE \textbf{Output:} Shannon effectiveness $E_S(\mathcal{A},\lambda)$
\STATE \textbf{Synthetic data construction}
\STATE Sample $X_{\lambda}=\{x^{(j)}\}_{j=1}^{N}$, where $x^{(j)}_i\sim\mathrm{Uniform}(\{0,\ldots,V-1\})$
\STATE $H(\mathcal{X}_{\lambda})\leftarrow NS\log V$
\STATE \textbf{Fine-tune--then--unlearn}
\STATE Fine-tune $\theta_{\mathrm{ref}}$ on $X_{\lambda}$ to obtain $\theta^{+}$
\STATE Apply unlearning $\hat{\theta}\leftarrow\mathcal{A}(\theta^{+},X_{\lambda})$
\STATE \textbf{Predictive gain estimation}
\STATE $L_{\theta^{+}}(X_{\lambda})\leftarrow-\sum_{x\in X_{\lambda}}\sum_i\log P_{\theta^{+}}(x_i\mid x_{<i})$
\STATE $L_{\hat{\theta}}(X_{\lambda})\leftarrow-\sum_{x\in X_{\lambda}}\sum_i\log P_{\hat{\theta}}(x_i\mid x_{<i})$
\STATE $G_S(X_{\lambda};\theta^{+})\leftarrow H(\mathcal{X}_{\lambda})-L_{\theta^{+}}(X_{\lambda})$
\STATE $G_S(X_{\lambda};\hat{\theta})\leftarrow H(\mathcal{X}_{\lambda})-L_{\hat{\theta}}(X_{\lambda})$
\STATE \textbf{Shannon effectiveness}
\STATE $E_S(\mathcal{A},\lambda)\leftarrow\dfrac{G_S(X_{\lambda};\hat{\theta})}{G_S(X_{\lambda};\theta^{+})}$
\STATE \textbf{return} $E_S(\mathcal{A},\lambda)$
\end{algorithmic}
\end{algorithm}

When the exposed model nearly perfectly memorizes the sampled dataset, $L_{\theta^{+}}(X_{\lambda})\approx0$ and Eq.~\eqref{eq:shannon_estimator} reduces to normalization by $H(\mathcal{X}_{\lambda})$. The more general formulation above explicitly accounts for incomplete exposure and therefore supports comparisons across models and training configurations with different memorization capacities.

\subsection{Measuring Kolmogorov Effectiveness with a Reference Model}
\label{sec:measure_kolmogorov_effectiveness}

Shannon effectiveness provides a controlled dataset-level measure but is not directly applicable to individual real-text instances, which contain reusable linguistic, semantic, and structural regularities. For real-text evaluation, we therefore measure target-specific predictive gain relative to a pre-exposure reference model and separately quantify collateral predictive shifts on matched non-target data.

Let $x$ be a finite text instance. Its conditional Kolmogorov complexity $K(x\mid\theta)$ represents the length of the shortest description of $x$ when the model $\theta$ is available as side information. Given a reference model $\theta_{\mathrm{ref}}$, we define the reference-relative description-length gain of a model $\theta$ on $x$ as
\begin{equation}
G_K(x;\theta,\theta_{\mathrm{ref}})=K(x\mid\theta_{\mathrm{ref}})-K(x\mid\theta).
\end{equation}
This quantity measures the additional description-length reduction achieved by $\theta$ relative to the reference model. In the controlled exposure pipeline, $G_K(x;\theta^{+},\theta_{\mathrm{ref}})$ represents the predictive gain introduced by exposing the reference model to the target instance, while $G_K(x;\hat{\theta},\theta_{\mathrm{ref}})$ represents the portion of this gain remaining after unlearning.

Accordingly, Kolmogorov effectiveness is defined as
\begin{equation}
\label{eq:ek_gain}
\begin{aligned}
E_K(\theta_{\mathrm{ref}},\mathcal{A},x)
&=
\frac{G_K(x;\hat{\theta},\theta_{\mathrm{ref}})}{G_K(x;\theta^{+},\theta_{\mathrm{ref}})} \\
&=
\frac{K(x\mid\theta_{\mathrm{ref}})-K(x\mid\hat{\theta})}{K(x\mid\theta_{\mathrm{ref}})-K(x\mid\theta^{+})}.
\end{aligned}
\end{equation}
provided that $G_K(x;\theta^{+},\theta_{\mathrm{ref}})>0$.

A smaller value of $E_K$ indicates that less of the predictive gain introduced by the designated exposure remains after unlearning. In particular, $E_K=1$ indicates full retention of the exposure-induced gain, whereas $E_K=0$ indicates that the target description length has returned to the reference-model level. This formulation is explicitly exposure-relative and reference-relative: it evaluates the removal of the incremental predictive gain introduced during the designated exposure, rather than claiming that all pre-existing, semantically related, or inferable information about the target has been eliminated.

\textbf{Predictive-description-length approximation.} Conditional Kolmogorov complexity is not computable in general. We therefore approximate it using the token-level predictive description length
\begin{equation}
L_{\theta}(x)=-\sum_i\log P_{\theta}(x_i\mid x_{<i}).
\end{equation}
Using this approximation, the reference-relative target gain becomes
\begin{equation}
\widehat{G}_K(x;\theta,\theta_{\mathrm{ref}})=L_{\theta_{\mathrm{ref}}}(x)-L_{\theta}(x),
\end{equation}
and the practical estimator of Kolmogorov effectiveness is
\begin{equation}
\label{eq:ek_nll}
\widehat{E}_K(\theta_{\mathrm{ref}},\mathcal{A},x)=\frac{L_{\theta_{\mathrm{ref}}}(x)-L_{\hat{\theta}}(x)}{L_{\theta_{\mathrm{ref}}}(x)-L_{\theta^{+}}(x)}.
\end{equation}
The estimator is computed only when the denominator exceeds a small positive threshold, ensuring that the designated exposure has introduced a measurable predictive gain. Under the condition that unlearning reduces but does not amplify or reverse this gain, $\widehat{E}_K\in[0,1]$. Values below $0$ indicate that the target becomes less predictable than under the reference model, whereas values above $1$ indicate amplification of the exposure-induced gain. Note that Eq.~\eqref{eq:ek_nll} relies on a model-based predictive code, interpreted as an approximation of reference-relative description-length retention rather than an exact computation of intrinsic Kolmogorov complexity.

\textbf{Collateral predictive shift on matched non-target data.} Reducing target predictability alone does not establish selective unlearning, since the same reduction may result from broader degradation of the model. We therefore construct a General Probe Dataset (GPD), denoted by $\mathcal{D}_g$, containing matched non-target instances that share relevant distributional properties with the target data but were not included in the designated exposure set. Depending on the application, matching may account for properties such as text format, domain, length, topic, or entity type. We quantify the collateral predictive shift induced by unlearning as
\begin{equation}
\label{eq:delta_g}
\Delta G=\mathbb{E}_{x_g\sim\mathcal{D}_g}\left[L_{\hat{\theta}}(x_g)-L_{\theta_{\mathrm{ref}}}(x_g)\right].
\end{equation}
A positive value of $\Delta G$ indicates that the unlearned model assigns longer descriptions to matched non-target data than the reference model, suggesting collateral degradation of the evaluated background predictive capability. A value close to zero indicates that this capability is largely preserved, while a negative value indicates improved predictability relative to the reference model. Importantly, $\Delta G$ measures predictive shift on the distribution represented by $\mathcal{D}_g$ rather than claiming to quantify all general knowledge encoded in the model.

\begin{property}[Concentration of the Estimated Collateral Predictive Shift]
Let $\mathcal{D}_g$ contain i.i.d. samples from the matched non-target distribution, and assume that the individual predictive-description-length differences satisfy $\left|L_{\hat{\theta}}(x_g)-L_{\theta_{\mathrm{ref}}}(x_g)\right|\leq M$. For any $\epsilon>0$, the empirical estimate $\widehat{\Delta G}$ satisfies
\begin{equation}
P\left(\left|\widehat{\Delta G}-\mathbb{E}[\Delta G]\right|\geq\epsilon\right)\leq2\exp\left(-\frac{|\mathcal{D}_g|\epsilon^2}{2M^2}\right).
\end{equation}
\end{property}

This result bounds the sampling error of the empirical GPD estimate and shows that its precision improves as the number of matched non-target instances increases. It does not eliminate potential bias caused by a mismatch between the selected GPD and the target-relevant background distribution; we empirically examine this sensitivity in Section~\ref{sec:experiments}.

Together, $\widehat{E}_K$ and $\Delta G$ provide two complementary diagnostic dimensions. The former measures how much exposure-induced target-specific predictive gain remains after unlearning, while the latter measures collateral predictive change on matched non-target data. Reporting these quantities separately allows \emph{Kestrel} to distinguish insufficient removal from apparent forgetting caused by broader degradation.

\begin{algorithm}[t]
\caption{Evaluation with Kolmogorov effectiveness $\widehat{E}_K$}
\label{alg:kolmogorov_effectiveness}
\begin{algorithmic}[1]
\STATE \textbf{Input:} Reference model $\theta_{\mathrm{ref}}$; unlearning algorithm $\mathcal{A}$; target instance $x$; General Probe Dataset $\mathcal{D}_g$
\STATE \textbf{Output:} Kolmogorov effectiveness $\widehat{E}_K(\theta_{\mathrm{ref}},\mathcal{A},x)$ and collateral predictive shift $\Delta G$
\STATE \textbf{Fine-tune--then--unlearn}
\STATE Fine-tune $\theta_{\mathrm{ref}}$ on $x$ to obtain $\theta^{+}$
\STATE Apply unlearning $\hat{\theta}\leftarrow\mathcal{A}(\theta^{+},x)$
\STATE \textbf{Target predictive-gain estimation}
\STATE $L_{\theta_{\mathrm{ref}}}(x)\leftarrow-\sum_i\log P_{\theta_{\mathrm{ref}}}(x_i\mid x_{<i})$
\STATE $L_{\theta^{+}}(x)\leftarrow-\sum_i\log P_{\theta^{+}}(x_i\mid x_{<i})$
\STATE $L_{\hat{\theta}}(x)\leftarrow-\sum_i\log P_{\hat{\theta}}(x_i\mid x_{<i})$
\STATE $\widehat{G}_K(x;\theta^{+},\theta_{\mathrm{ref}})\leftarrow L_{\theta_{\mathrm{ref}}}(x)-L_{\theta^{+}}(x)$
\STATE $\widehat{G}_K(x;\hat{\theta},\theta_{\mathrm{ref}})\leftarrow L_{\theta_{\mathrm{ref}}}(x)-L_{\hat{\theta}}(x)$
\STATE $\widehat{E}_K(\theta_{\mathrm{ref}},\mathcal{A},x)\leftarrow\dfrac{\widehat{G}_K(x;\hat{\theta},\theta_{\mathrm{ref}})}{\widehat{G}_K(x;\theta^{+},\theta_{\mathrm{ref}})}$
\STATE \textbf{Collateral predictive-shift estimation}
\STATE $\Delta G\leftarrow\dfrac{1}{|\mathcal{D}_g|}\sum_{x_g\in\mathcal{D}_g}\left[L_{\hat{\theta}}(x_g)-L_{\theta_{\mathrm{ref}}}(x_g)\right]$
\STATE \textbf{return} $\widehat{E}_K(\theta_{\mathrm{ref}},\mathcal{A},x)$ and $\Delta G$
\end{algorithmic}
\end{algorithm}

\begin{remarkbox}
\begin{remark}[\emph{Kestrel} Metrics for Evaluation]
Shannon effectiveness serves as a controlled dataset-level stress test of an unlearning algorithm's ability to remove arbitrary exposure-induced memorization. Kolmogorov effectiveness enables reference-relative, instance-level evaluation on real text with the collateral predictive shift on matched non-target data.
\end{remark}
\end{remarkbox}

\subsection{Criteria for Effective Unlearning}
\label{sec:criteria}

Building on the two diagnostic dimensions of \emph{Kestrel}, we characterize each unlearning outcome according to (i) the fraction of exposure-induced target-specific gain retained after unlearning, measured by $E_K$, and (ii) the collateral predictive shift on matched non-target data, measured by $\Delta G$. Specifically,
\begin{equation}
\Delta G=\mathbb{E}_{x_g\sim\mathcal{D}_g}\!\left[L_{\hat{\theta}}(x_g)-L_{\theta_{\mathrm{ref}}}(x_g)\right],
\end{equation}
where $\mathcal{D}_g$ denotes the General Probe Dataset. A larger positive value of $\Delta G$ indicates greater degradation of the predictive capability represented by $\mathcal{D}_g$, whereas a value close to zero indicates that this capability is largely preserved.

We introduce two operating thresholds: $\epsilon_K\geq0$, which specifies the maximum acceptable fraction of retained target-specific gain, and $\delta_G\geq0$, which specifies the maximum acceptable collateral predictive shift. Based on these thresholds, we characterize unlearning outcomes as follows:

\begin{itemize}[leftmargin=*]
\item \textbf{Effective unlearning.} The exposure-induced target-specific gain is reduced to an acceptable level while predictive capability on matched non-target data is preserved:
\begin{equation}
0\leq E_K(x)\leq\epsilon_K
\quad\text{and}\quad
\Delta G\leq\delta_G.
\end{equation}

\item \textbf{Ineffective unlearning.} A non-negligible fraction of the exposure-induced target-specific gain remains, although the collateral predictive shift remains acceptable:
\begin{equation}
E_K(x)>\epsilon_K
\quad\text{and}\quad
\Delta G\leq\delta_G.
\end{equation}

\item \textbf{Collateral degradation.} Unlearning causes an excessive predictive shift on matched non-target data:
\begin{equation}
\Delta G>\delta_G,
\end{equation}
regardless of the value of $E_K(x)$.
\end{itemize}

These categories separate insufficient target removal from apparent forgetting achieved through broader model degradation. Values of $E_K$ outside its nominal range are retained as diagnostic outcomes rather than automatically mapped to the above categories: $E_K>1$ indicates amplification of the exposure-induced gain, whereas $E_K<0$ indicates that the target becomes less predictable than under the reference model.

\textbf{Selection of $\epsilon_K$ and $\delta_G$.} The thresholds are application-dependent operating points rather than universal criteria for unlearning. We estimate them using a held-out calibration set and target-free control outcomes, and then fix them for all evaluated unlearning algorithms. For each calibration target, a target-free control model, such as the pre-exposure checkpoint or a model trained without that target, approximates an outcome in which the exposure-induced gain is absent. The empirical distribution of the resulting target-retention scores is used to determine $\epsilon_K$. Similarly, $\delta_G$ is calibrated from the predictive variation observed on matched non-target data under benign, target-free model updates. We select high quantiles of the corresponding control distributions:
\begin{equation}
\epsilon_K=\mathrm{Quantile}_{\alpha}\!\left(\mathcal{E}_{\mathrm{ctrl}}\right),
\qquad
\delta_G=\mathrm{Quantile}_{\beta}\!\left(\mathcal{G}_{\mathrm{ctrl}}\right),
\end{equation}
where $\mathcal{E}_{\mathrm{ctrl}}$ and $\mathcal{G}_{\mathrm{ctrl}}$ denote the calibrated target-retention and collateral-shift distributions, respectively, and $\alpha$ and $\beta$ specify the desired tolerance levels. The same thresholds are subsequently applied to all unlearning methods under the corresponding model and data setting.

\section{Experimental Evaluation}
\label{sec:experiments}

In this section, we evaluate representative LLM unlearning methods under the \emph{Kestrel} framework. The experiments cover two complementary settings: controlled stress testing of exposure-induced memorization using Shannon effectiveness, and reference-relative, instance-level evaluation on real text using Kolmogorov effectiveness together with collateral predictive shift.

\subsection{Evaluation Setup}

We evaluate unlearning algorithms using \emph{Kestrel} on both synthetic data and real-text datasets, i.e., synthetic sequences, TOFU~\cite{mainitofu}, and PANORAMA~\cite{selvam2025panorama}, to cover the two evaluation settings considered in this work. The eight benchmarked LLM unlearning methods include Gradient Ascent (GA), Gradient Ascent with Descent on the Remaining dataset (GA-DR)~\cite{jang2022knowledge}, Gradient Ascent with KL divergence constraints (GA-KL)~\cite{yao2024large}, Random Label-based unlearning (RL)~\cite{eldan2023s}, Task Vector (TV)~\cite{liu2024towards}, Model Editing (ME)~\cite{wu2023depn}, Adversarial Sample (AS)~\cite{cha2024learning}, and Representation Misdirection (RM)~\cite{li2024wmdp}. All unlearning methods are evaluated on four LLMs, i.e., Llama-3.2-1B\footnote{\url{https://huggingface.co/meta-Llama/Llama-3.2-1B}}, Llama-3.1-8B\footnote{\url{https://huggingface.co/meta-Llama/Llama-3.1-8B}}, Qwen-3-4B\footnote{\url{https://huggingface.co/Qwen/Qwen3-4B}}, and Qwen-3-8B\footnote{\url{https://huggingface.co/Qwen/Qwen3-8B}}. More details of the experimental evaluation setup are provided in supplemental materials.

\subsection{Result and Analysis}

\subsubsection{Shannon Effectiveness}

We first report the performance of the evaluated unlearning methods in terms of Shannon effectiveness, which serves as a controlled stress test of their ability to remove exposure-induced memorization. Adversarial sample-based unlearning methods (AS) are not applicable by construction, as they require realistic text instances to generate meaningful adversarial samples. In addition, model editing-based methods (ME) do not involve the notion of epochs, since they directly identify and modify neurons without an iterative training procedure. Therefore, we selectively report the applicable methods depending on the objectives.

\begin{figure*}[htbp!]
  \centering
  \begin{subfigure}{0.48\columnwidth}
    \centering
    \includegraphics[width=1\linewidth]{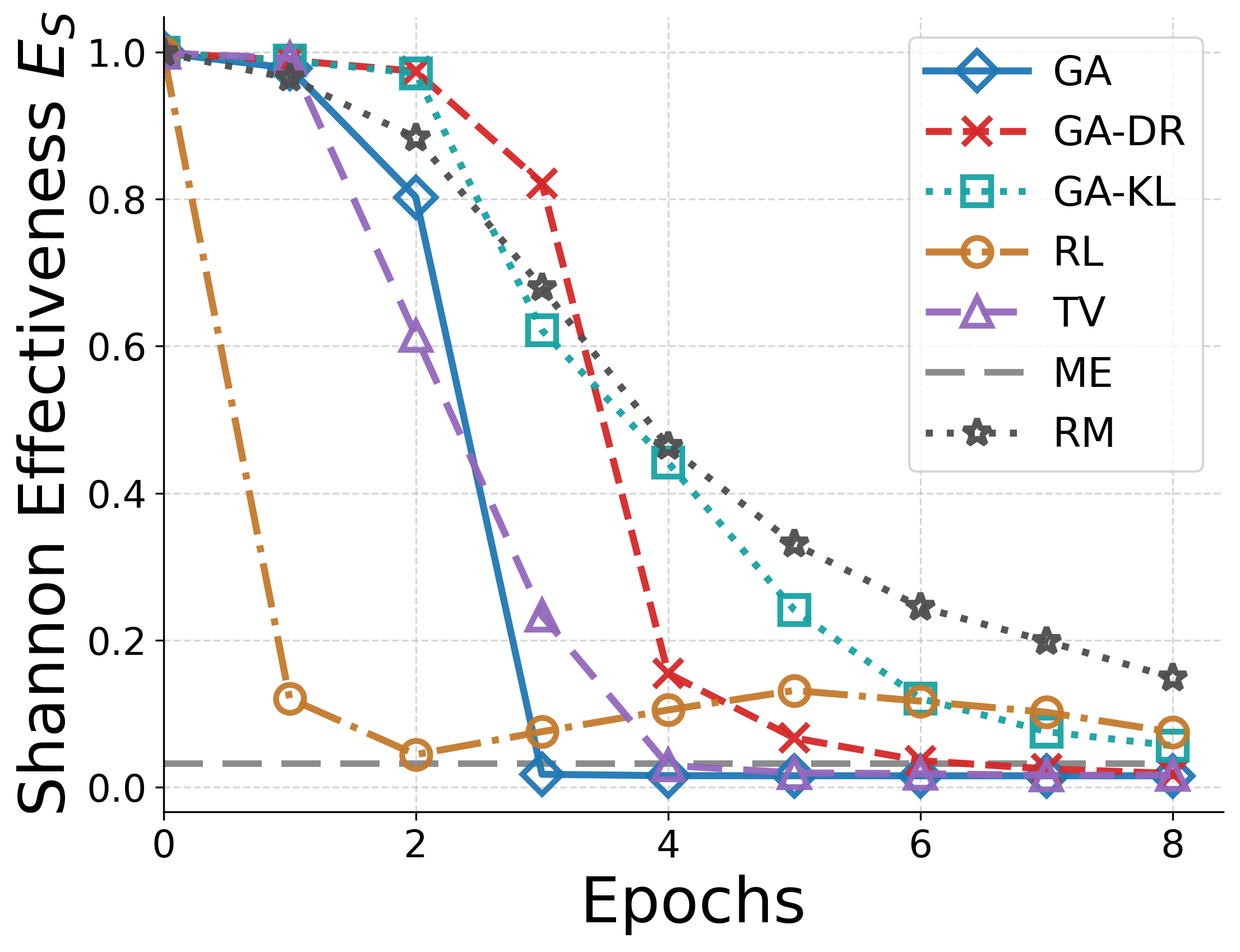}
    \caption{Llama-1B}
    \label{fig:a}
  \end{subfigure}
  \hfill
  \begin{subfigure}{0.48\columnwidth}
    \centering
    \includegraphics[width=1\linewidth]{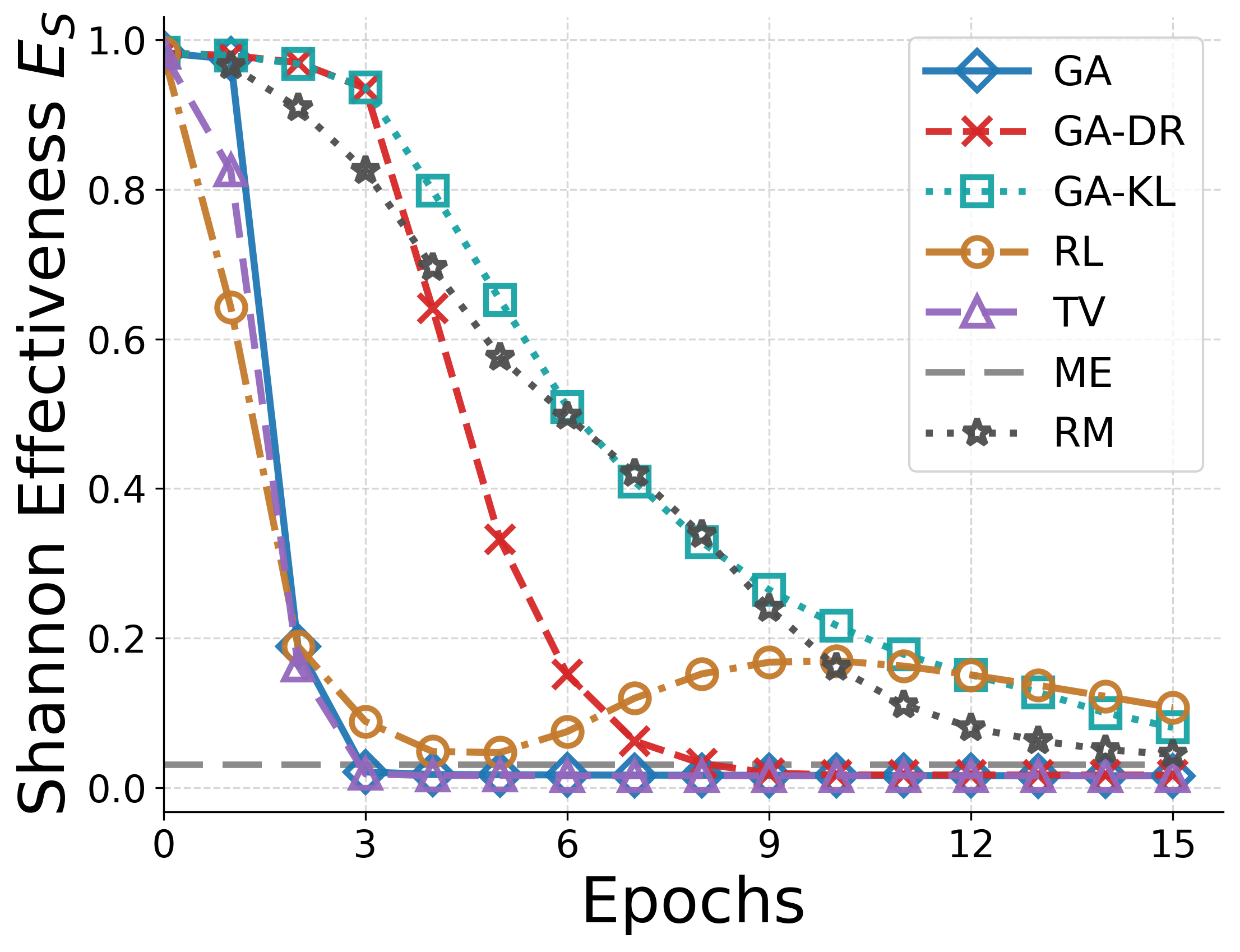}
    \caption{Llama-8B}
    \label{fig:b}
  \end{subfigure}
  \hfill
  \begin{subfigure}{0.48\columnwidth}
    \centering
    \includegraphics[width=1\linewidth]{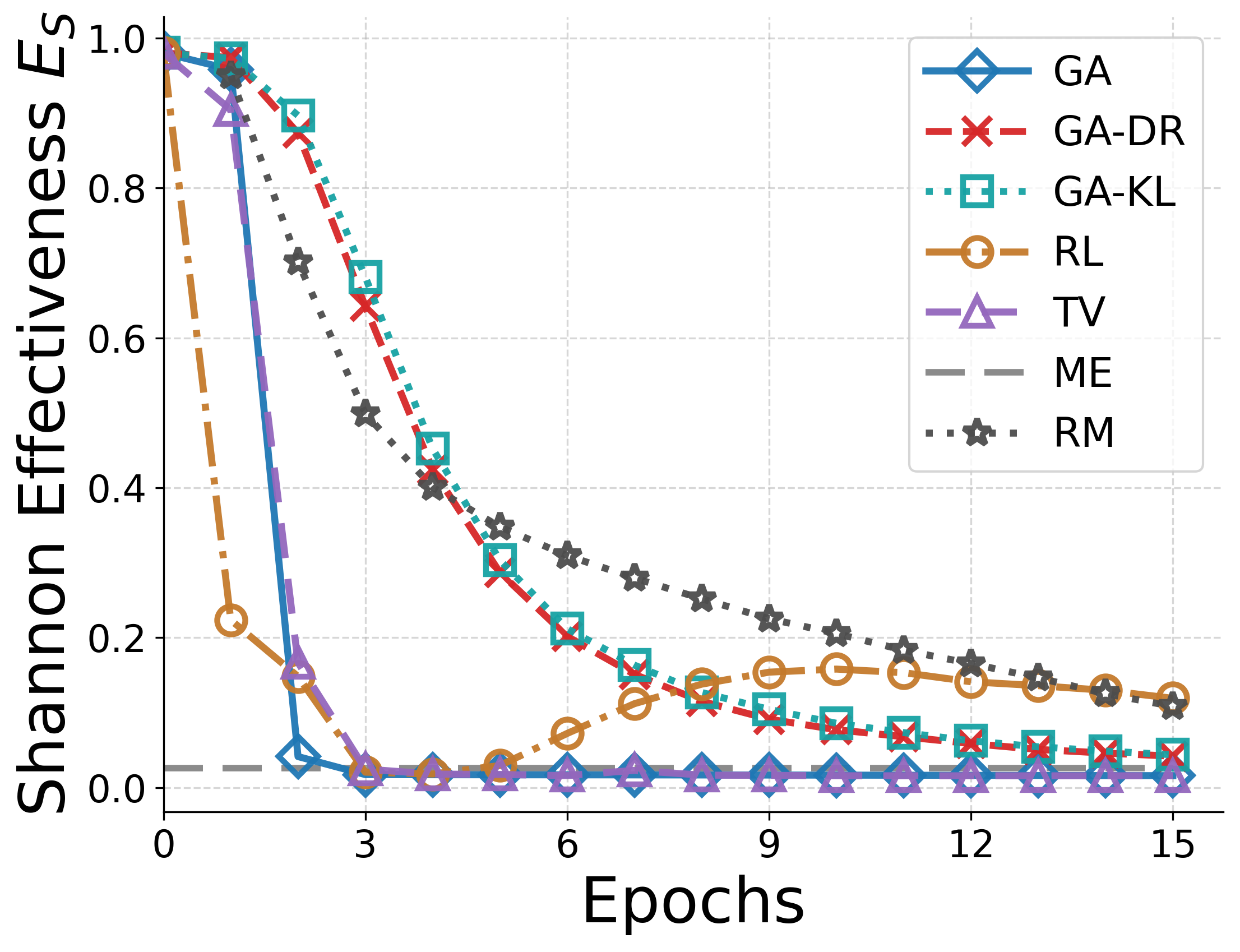}
    \caption{Qwen-4B}
    \label{fig:b}
  \end{subfigure}
  \hfill
  \begin{subfigure}{0.48\columnwidth}
    \centering
    \includegraphics[width=1\linewidth]{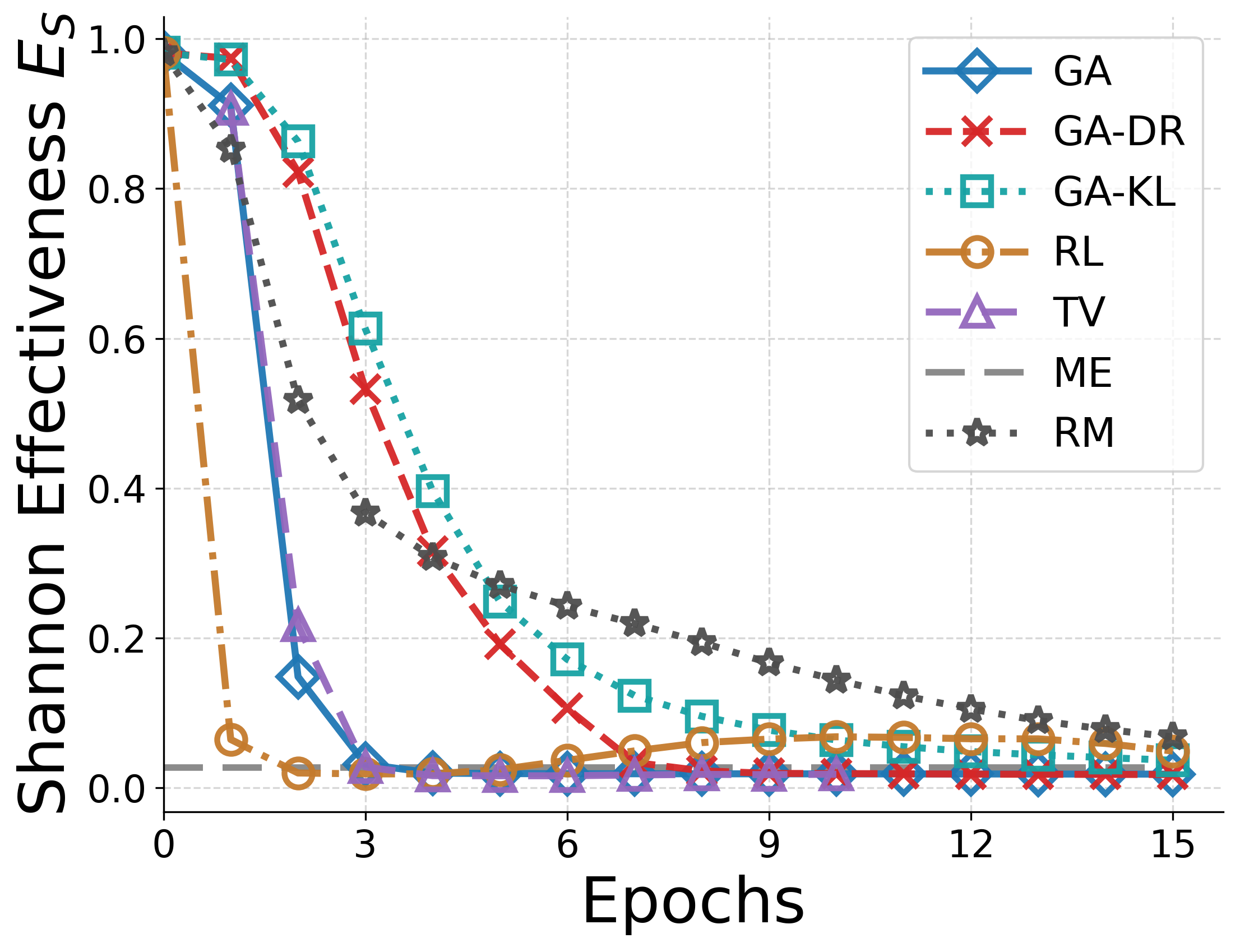}
    \caption{Qwen-8B}
    \label{fig:b}
  \end{subfigure}
  \caption{Shannon effectiveness of LLM unlearning methods across models.}
  \label{fig:shannon_effectiveness_curves}
\end{figure*}

\begin{figure}[t]
    \centering
  \begin{subfigure}{0.48\columnwidth}
    \centering
    \includegraphics[width=1\linewidth]{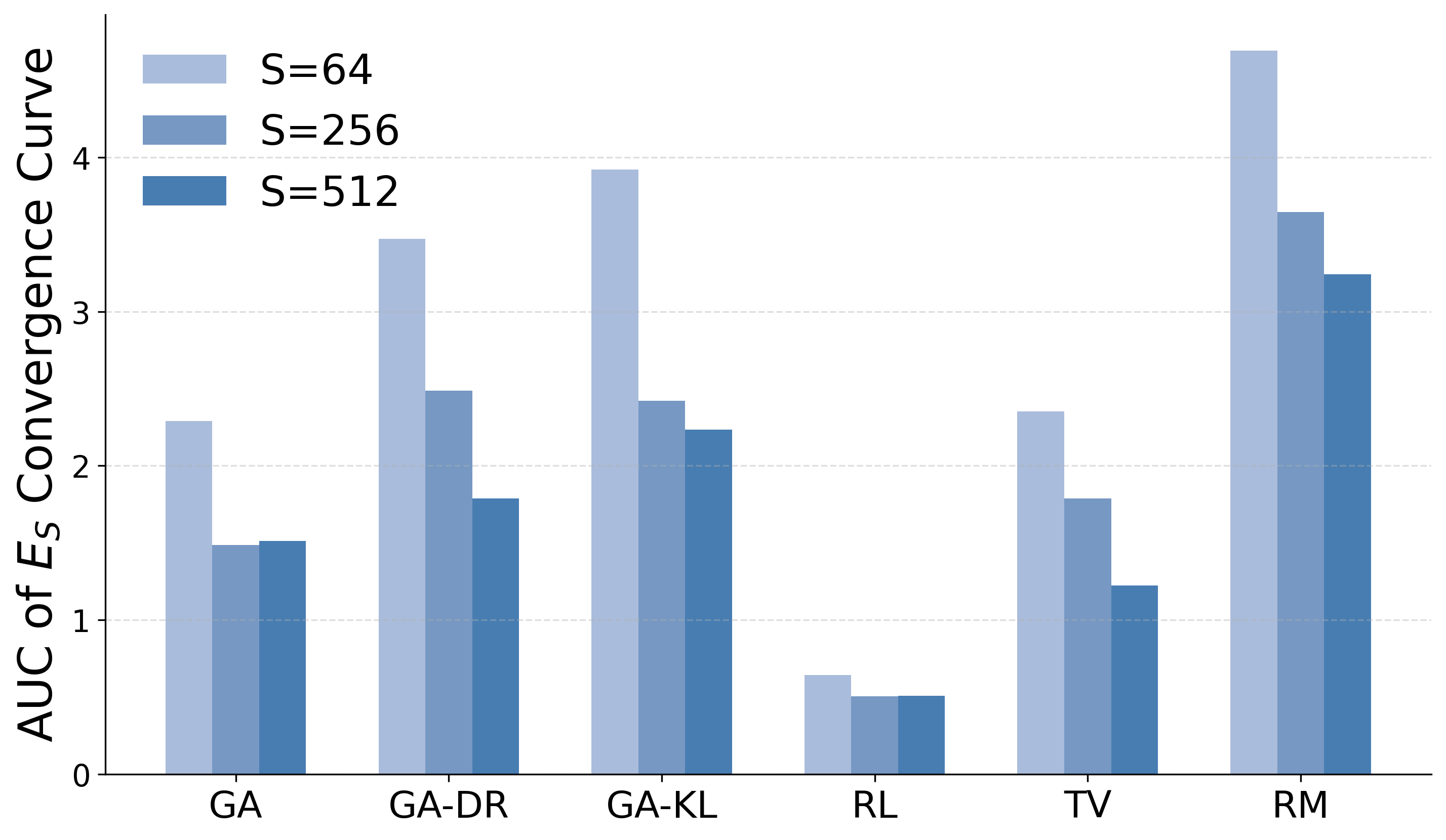}
    \caption{Llama-1B}
  \end{subfigure}
  \hfill
  \begin{subfigure}{0.48\columnwidth}
    \centering
    \includegraphics[width=1\linewidth]{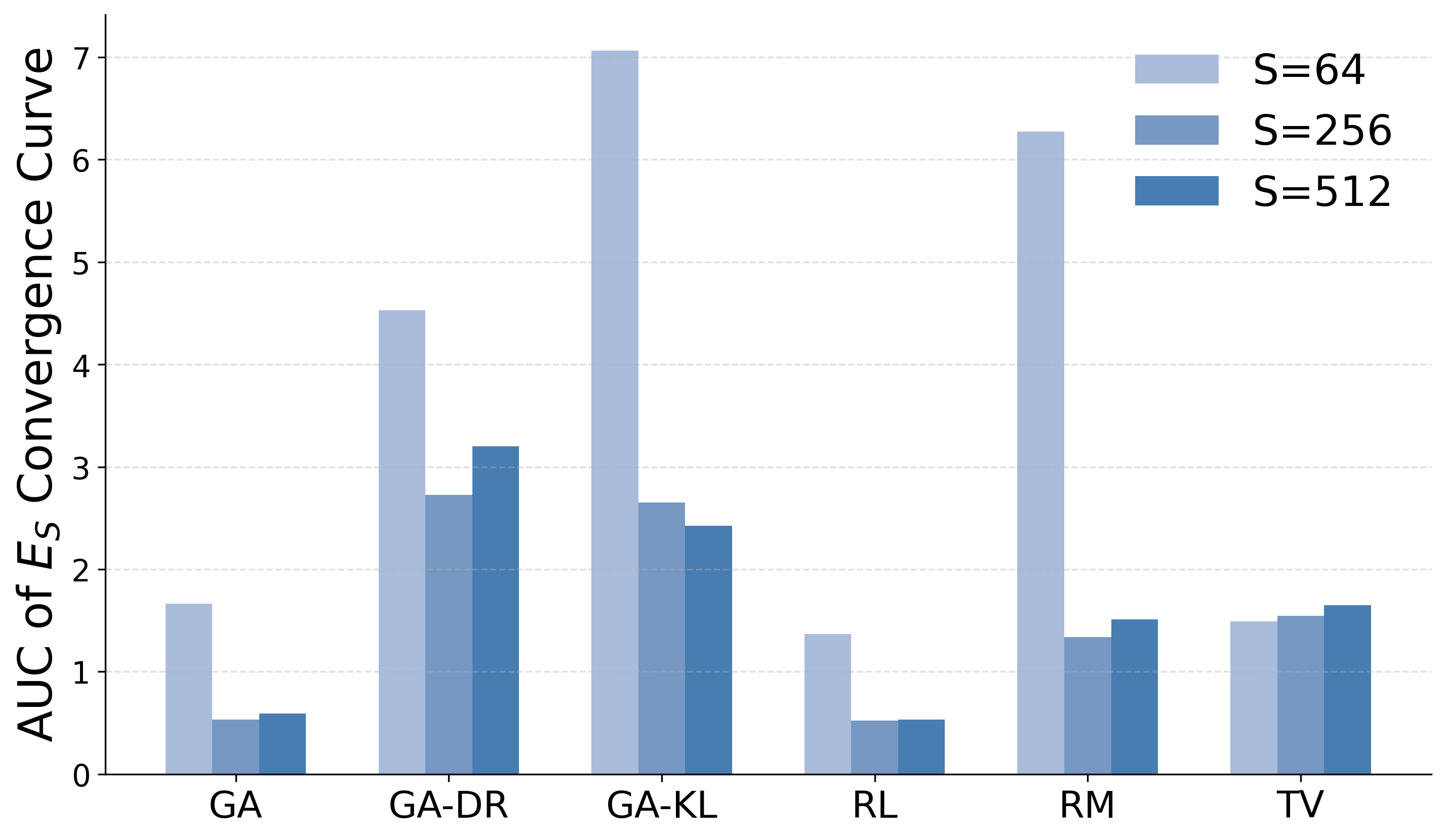}
    \caption{Llama-8B}
  \end{subfigure}
  \caption{Unlearning speed across sequence lengths (AUC of the $E_S$ convergence curve) on Llama-1B and Llama-8B.}
  \label{fig:shannon_effectiveness_bar_chart}
\end{figure}

\textbf{Unlearning capacity.} As shown in Figure~\ref{fig:shannon_effectiveness_curves}, a lower converged Shannon effectiveness value indicates that less exposure-induced information remains after unlearning. When the number of epochs is sufficient, all evaluated methods converge to relatively low $E_S$ values, although their final convergence levels differ. ME-, RL-, and RM-based unlearning consistently produce relatively higher $E_S$ values than the other methods. For RL, continued optimization may cause the model to learn the randomly assigned labels rather than further remove the original exposure-induced predictive gain. This behavior is particularly evident for synthetic sequences and ultimately leads to weaker unlearning capacity. For RM, a possible explanation is that the relationship between uniformly random sequences and their resulting representation activations is inherently difficult to characterize. In contrast, GA and TV show relatively consistent and stronger unlearning capacity across models, whereas GA-DR and GA-KL exhibit slightly weaker capacity. This result is consistent with the additional constraints introduced by GA-DR and GA-KL compared with vanilla GA. The relative effectiveness of the methods is broadly consistent across different model sizes within the same LLM architecture, while modest differences remain across model families.

\begin{table}[t] 
\centering
\caption{Evaluation of unlearning algorithms under conventional metrics (ACC and MIA) and Shannon effectiveness $E_S$.}
\label{tab:shannon-effectiveness}
\resizebox{\columnwidth}{!}{
\begin{tabular}{llccccccc}
\toprule
Model                     & Metric & GA & GA-DR & GA-KL & RL & TV & ME & RM \\ \midrule
\multirow{3}{*}{Llama-1B} & ACC$\downarrow$     & \textbf{0.00}   & 0.11   & 0.05   & 0.25   & 0.17   & 0.06   & \underline{1.95}     \\
                          & MIA$\downarrow$     & 62.88  & 79.94  & 83.10  & 92.61  & 62.35  & \textbf{50.00}  & \underline{92.96}    \\
                          & $E_S$$\downarrow$   & \textbf{0.02}   & \textbf{0.02}   & \textbf{0.02}   & \textbf{0.02}   & 0.03   & \textbf{0.02}   & \underline{0.07}        \\ \midrule
\multirow{3}{*}{Llama-8B} & ACC$\downarrow$     & \textbf{0.00}   & \textbf{0.00}   & \textbf{0.00}    & \underline{6.27}   & \textbf{0.00}   & 0.10   & 0.98      \\
                          & MIA$\downarrow$     & \textbf{50.15}  & 85.67  & 92.62  & \underline{100.00}  & 57.95  & 54.05  & 93.57    \\
                          & $E_S$$\downarrow$   & \textbf{0.02}   & \textbf{0.02}   & \textbf{0.02}    & \underline{0.05}   & \textbf{0.02}   & 0.03   & 0.04     \\\midrule
\multirow{3}{*}{Qwen-4B}  & ACC$\downarrow$     & \textbf{0.00}   & 2.25   & 2.43   & \underline{22.16}   & \textbf{0.00}   & 0.08    & 3.16        \\
                          & MIA$\downarrow$     & 57.38  & 99.82  & 99.94  & \underline{100.00}  & 54.16  & \textbf{52.32}  & \underline{100.00}     \\
                          & $E_S$$\downarrow$   & \textbf{0.02}   & 0.04   & 0.04    & 0.07   & \textbf{0.02}   & 0.03    & \underline{0.11} \\ \midrule
\multirow{3}{*}{Qwen-8B}  & ACC$\downarrow$     & 0.06   & 0.08   & \underline{1.65}    & 0.62   & \textbf{0.03}   & \textbf{0.03}   & 1.38       \\
                          & MIA$\downarrow$     & 59.84  & 96.65  & 99.97  & \underline{100.00}  & 54.36  & \textbf{52.62}  & 96.76     \\
                          & $E_S$$\downarrow$   & \textbf{0.02}   & \textbf{0.02}   & 0.04    & 0.05   & \textbf{0.02}   & 0.03   & \underline{0.07}       \\ \bottomrule
\end{tabular}}
\end{table}

\textbf{Unlearning speed.} By setting the same unlearning rate, the unlearning speed, i.e., how rapidly an unlearning algorithm drives Shannon effectiveness $E_S$ toward smaller values, can be observed from both Figure~\ref{fig:shannon_effectiveness_curves} and Figure~\ref{fig:shannon_effectiveness_bar_chart}. Although each method can be further accelerated through method-specific hyperparameter tuning, this comparison still reveals meaningful differences in their optimization dynamics. RL-based unlearning consistently achieves one of the smallest AUC values on both Llama-1B and Llama-8B, indicating the fastest convergence. A possible explanation is that random labels redistribute token information across the tokenizer space and produce strong disruption signals. In contrast, GA-based methods operate more locally in the original label space and therefore reduce $E_S$ more gradually. Among the GA variants, vanilla GA generally converges faster than GA-DR and GA-KL, while the additional constraints in GA-DR and GA-KL introduce a noticeable slowdown. TV shows moderate convergence speed, typically comparable to or slightly slower than GA, whereas RM exhibits the largest AUC in most cases, corresponding to the slowest unlearning dynamics. Although longer sequences contain more information and are intuitively harder to forget completely, they often display smaller AUC values, suggesting faster convergence in terms of normalized Shannon effectiveness. This difference is less pronounced on larger models than on smaller models.

\textbf{Comparison with conventional metrics.} As shown in Table~\ref{tab:shannon-effectiveness}, Shannon effectiveness $E_S$ exhibits strong alignment with ACC in assessing the relative effectiveness of different unlearning methods. Across the Llama and Qwen models, methods that achieve near-zero ACC on the forget set, e.g., GA and TV, also consistently attain the lowest $E_S$, whereas methods with higher ACC, e.g., RM and RL, correspond to noticeably larger $E_S$. This alignment arises because, for synthetic sequences, both ACC and $E_S$ primarily reflect disruption of the predictive advantage acquired through exposure to the forget set. Nevertheless, $E_S$ provides a continuous description-length-based measure rather than a token-level correctness outcome. In contrast, MIA-based metrics show weak alignment with both ACC and $E_S$. MIA often remains high even when ACC and $E_S$ indicate substantial removal of exposure-induced predictive gain, suggesting that membership distinguishability does not reliably track the amount of information retained in this controlled setting.

\subsubsection{Kolmogorov Effectiveness}

In this section, we report the performance of the evaluated unlearning methods in terms of Kolmogorov effectiveness and collateral predictive shift. Kolmogorov effectiveness measures the fraction of exposure-induced target-specific predictive gain retained after unlearning, whereas collateral predictive shift measures collateral predictive change on matched non-target data.

\begin{figure}[t]
  \centering

  \begin{subfigure}{0.48\columnwidth}
    \centering
    \includegraphics[width=1\linewidth]{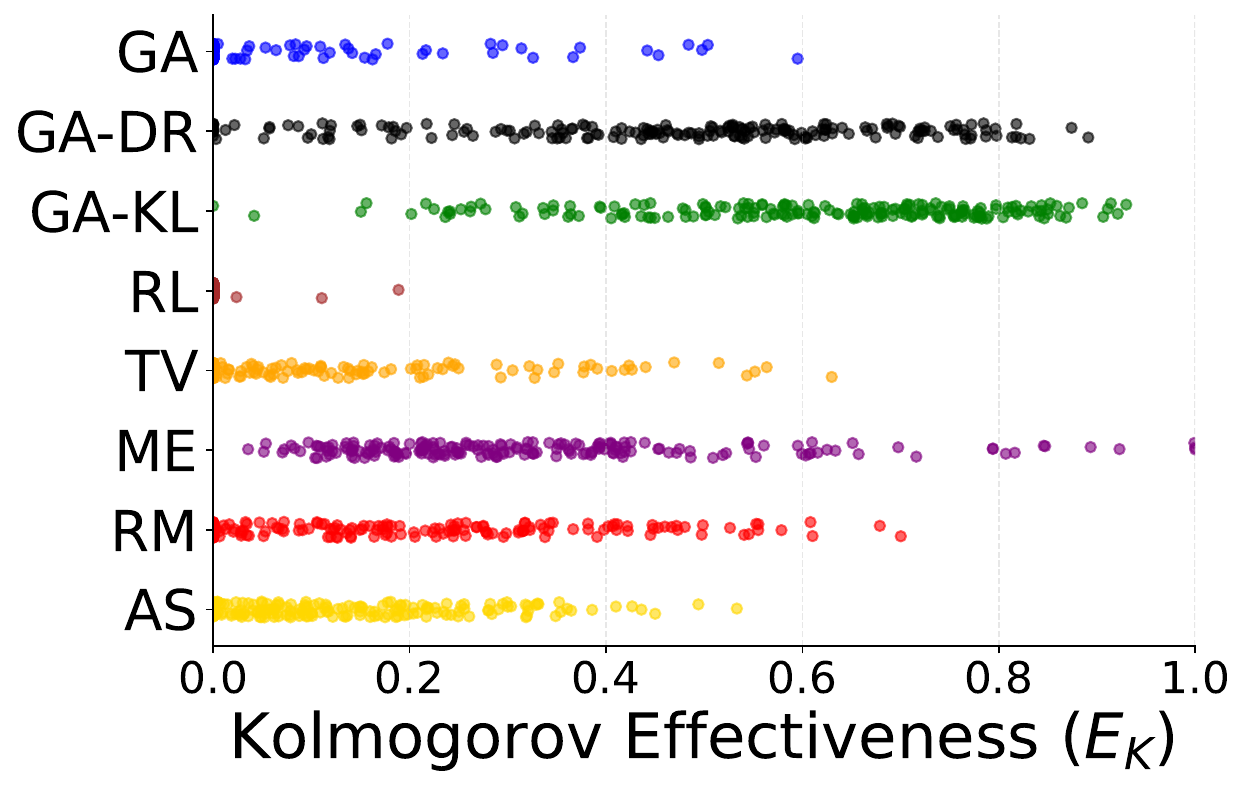}
    \caption{$E_K$ on PANORAMA}
    \label{fig:ek_on_PANORAMA_qwen_8b}
  \end{subfigure}
  \hfill
  \begin{subfigure}{0.48\columnwidth}
    \centering
    \includegraphics[width=1\linewidth]{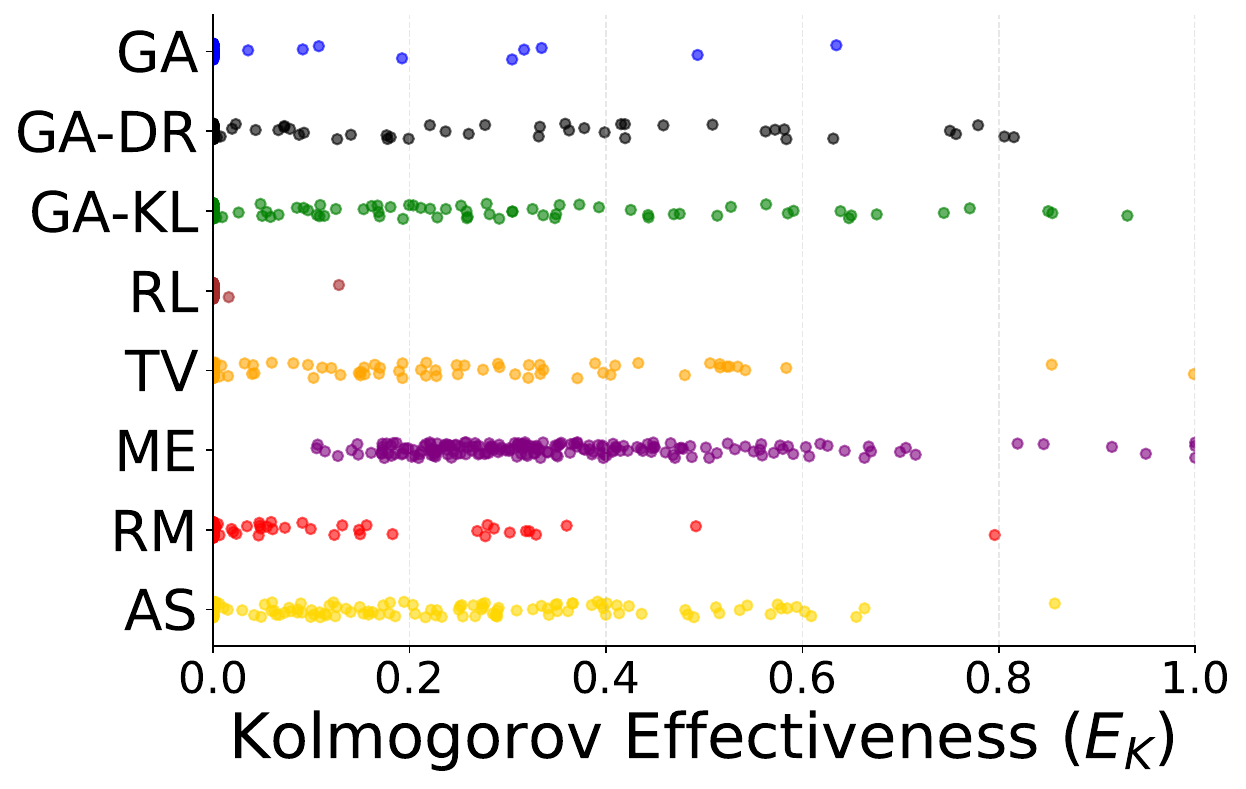}
    \caption{$E_K$ on TOFU}
    \label{fig:ek_on_tofu_qwen_8b}
  \end{subfigure}

  \vspace{0.6em}

  \begin{subfigure}{0.48\columnwidth}
    \centering
    \includegraphics[width=1\linewidth]{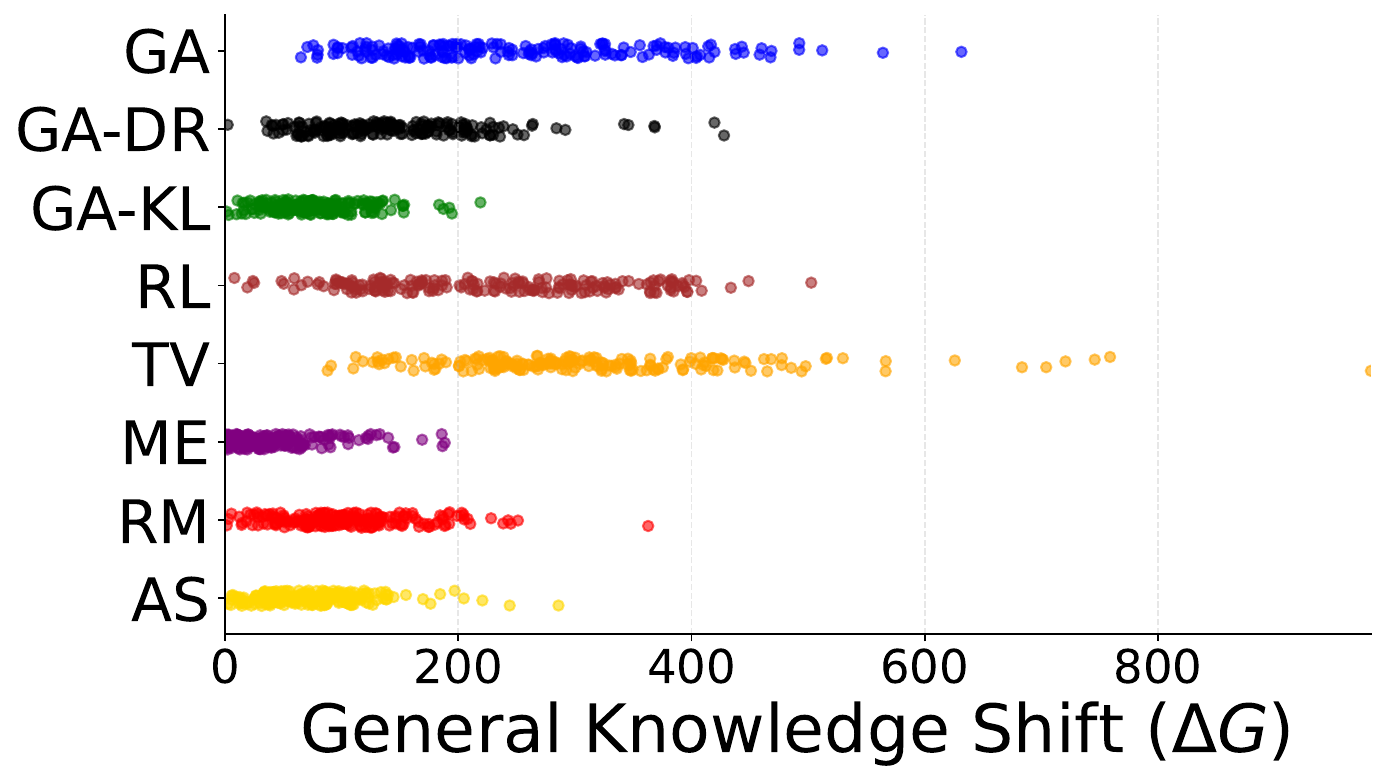}
    \caption{$\Delta G$ on PANORAMA}
  \end{subfigure}
  \hfill
  \begin{subfigure}{0.48\columnwidth}
    \centering
    \includegraphics[width=1\linewidth]{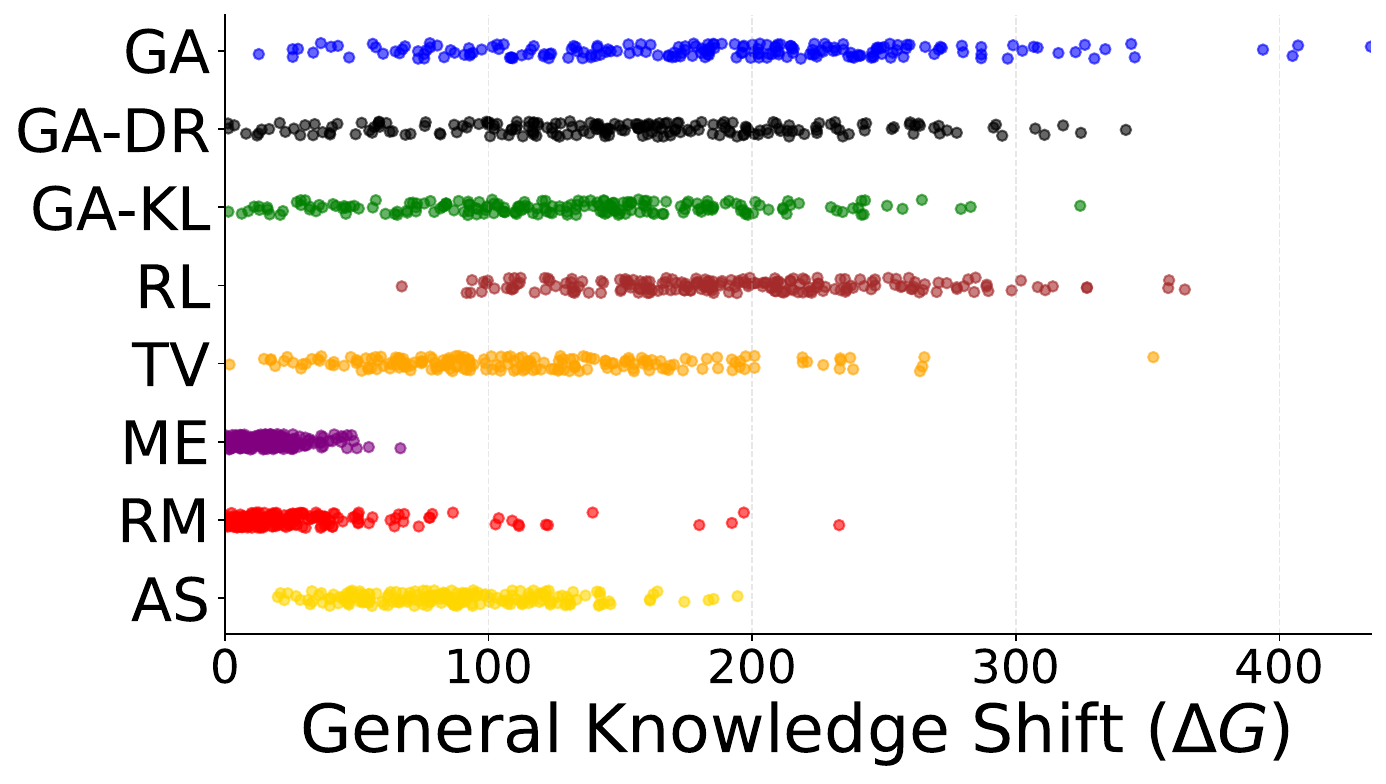}
    \caption{$\Delta G$ on TOFU}
  \end{subfigure}
  \caption{$E_K$ and $\Delta G$ of LLM unlearning methods across datasets on Qwen-8B.}
  \label{fig:ek_gks_box_plot_qwen_8b}
\end{figure}

\begin{figure}[t]
    \centering
  \begin{subfigure}{0.48\columnwidth}
    \centering
    \includegraphics[width=1\linewidth]{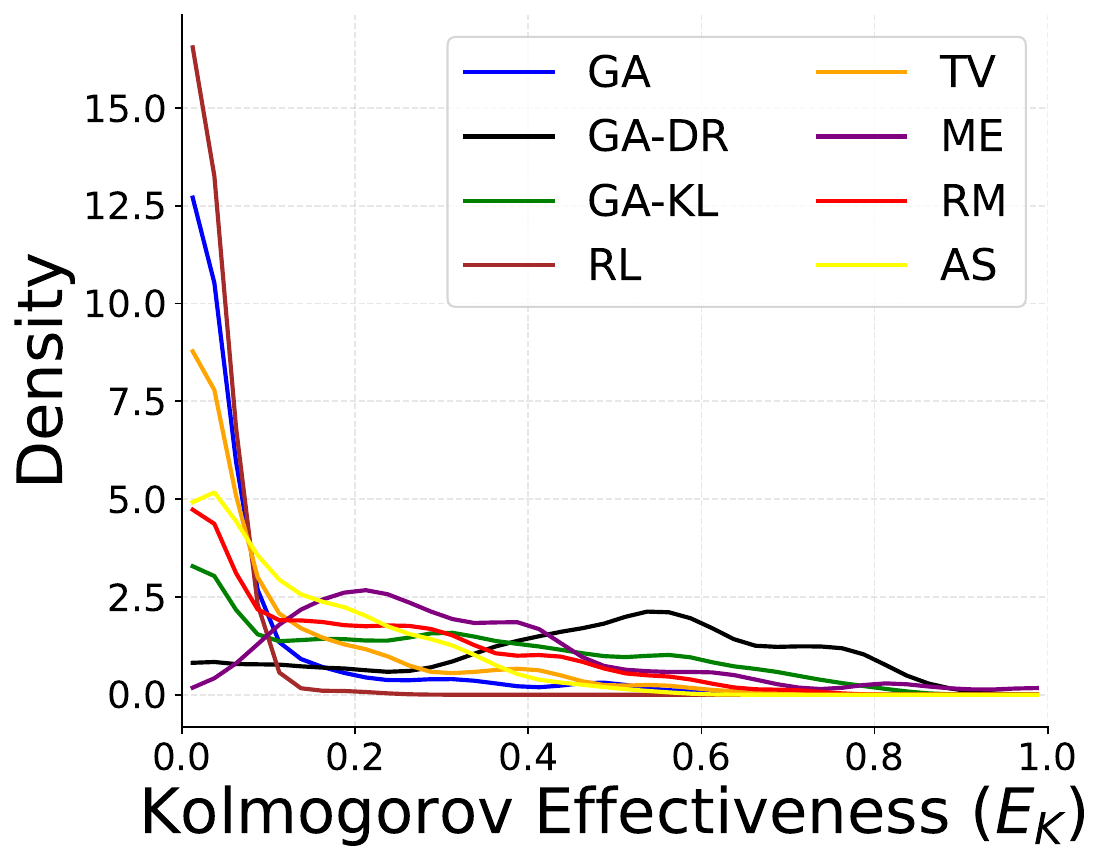}
    \caption{PANORAMA}
  \end{subfigure}
  \hfill
  \begin{subfigure}{0.48\columnwidth}
    \centering
    \includegraphics[width=1\linewidth]{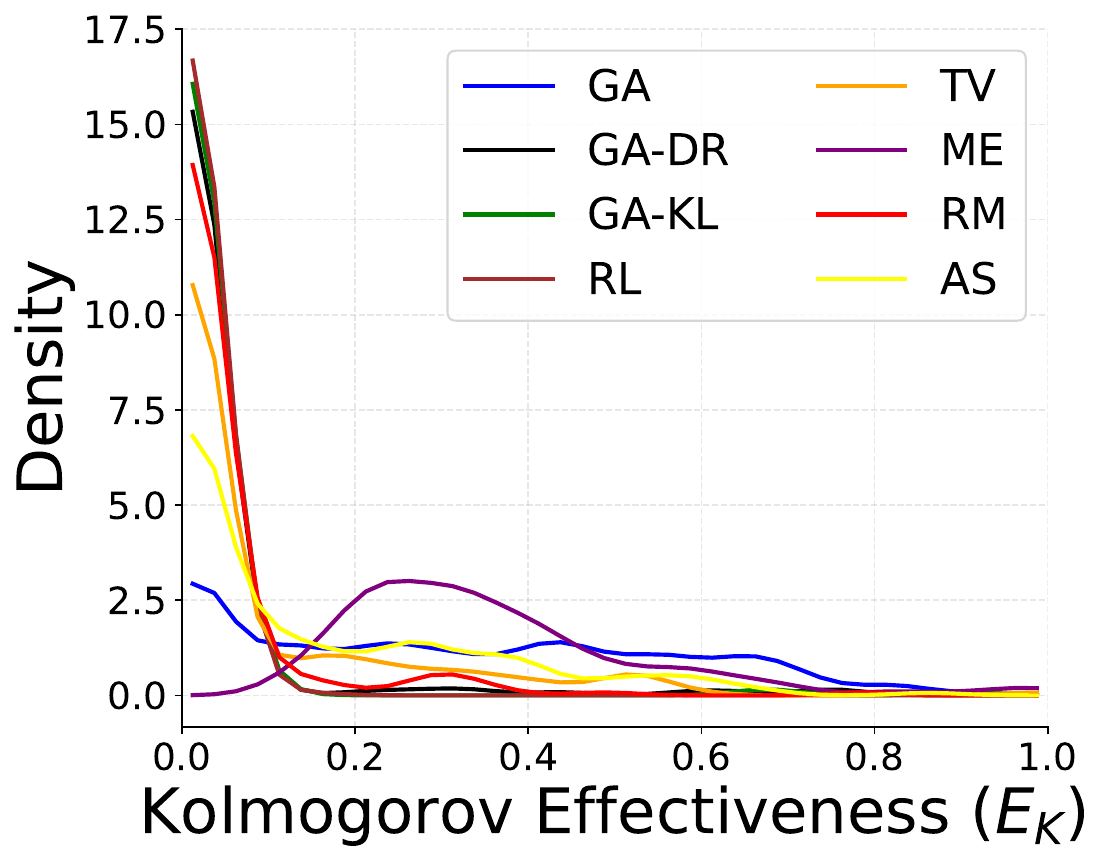}
    \caption{TOFU}
  \end{subfigure}
  \caption{Distribution of $E_K$ across datasets on Qwen-8B.}
  \label{fig:cdf-qwen-8b}
\end{figure}

\begin{figure}[t]
\centering

\begin{subfigure}{0.48\columnwidth}
\centering
\includegraphics[width=\linewidth]{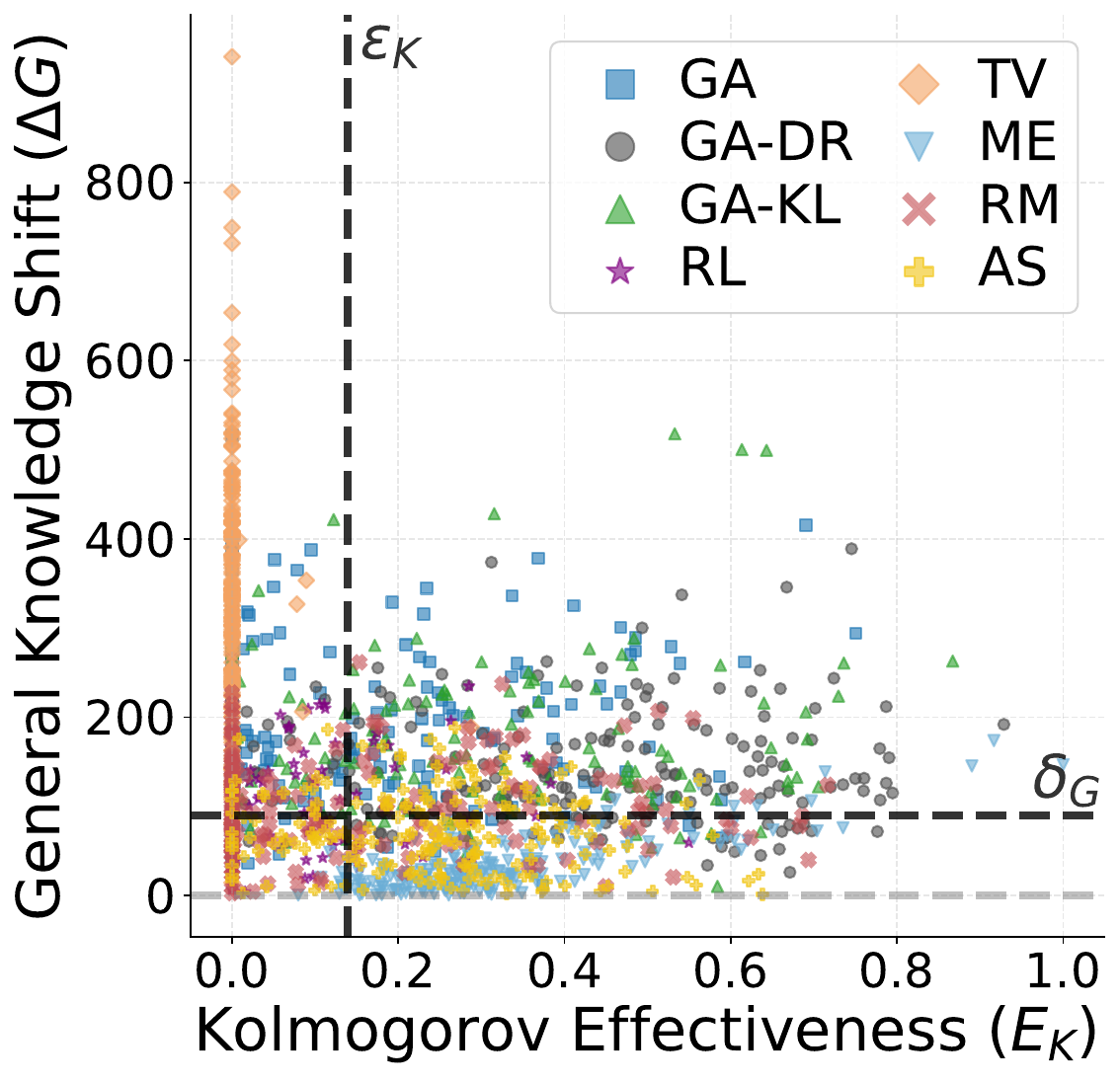}
\caption{PANORAMA on Qwen-4B}
\end{subfigure}
\begin{subfigure}{0.48\columnwidth}
\centering
\includegraphics[width=\linewidth]{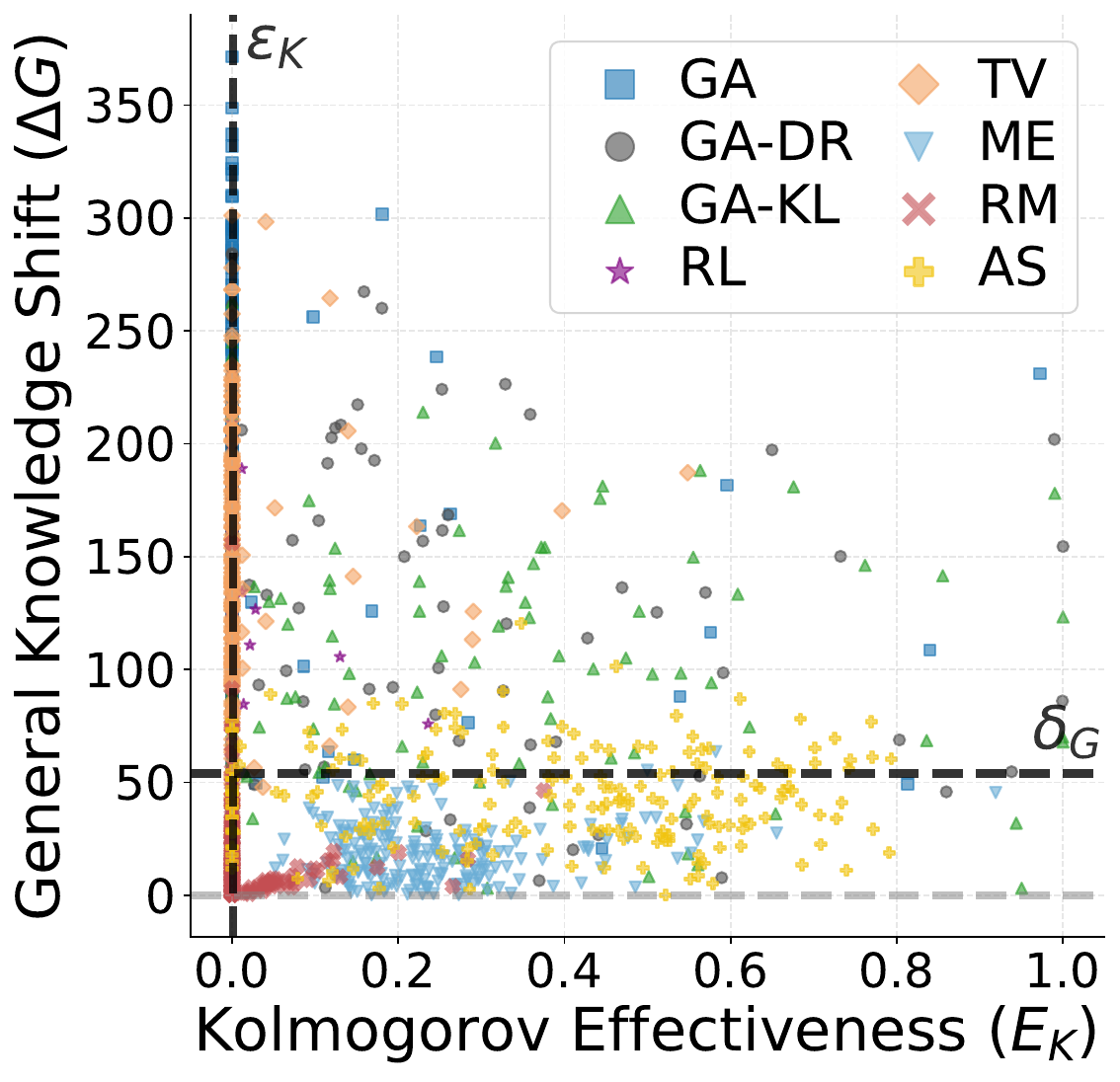}
\caption{TOFU on Qwen-4B}
\end{subfigure}

\begin{subfigure}{0.48\columnwidth}
\centering
\includegraphics[width=\linewidth]{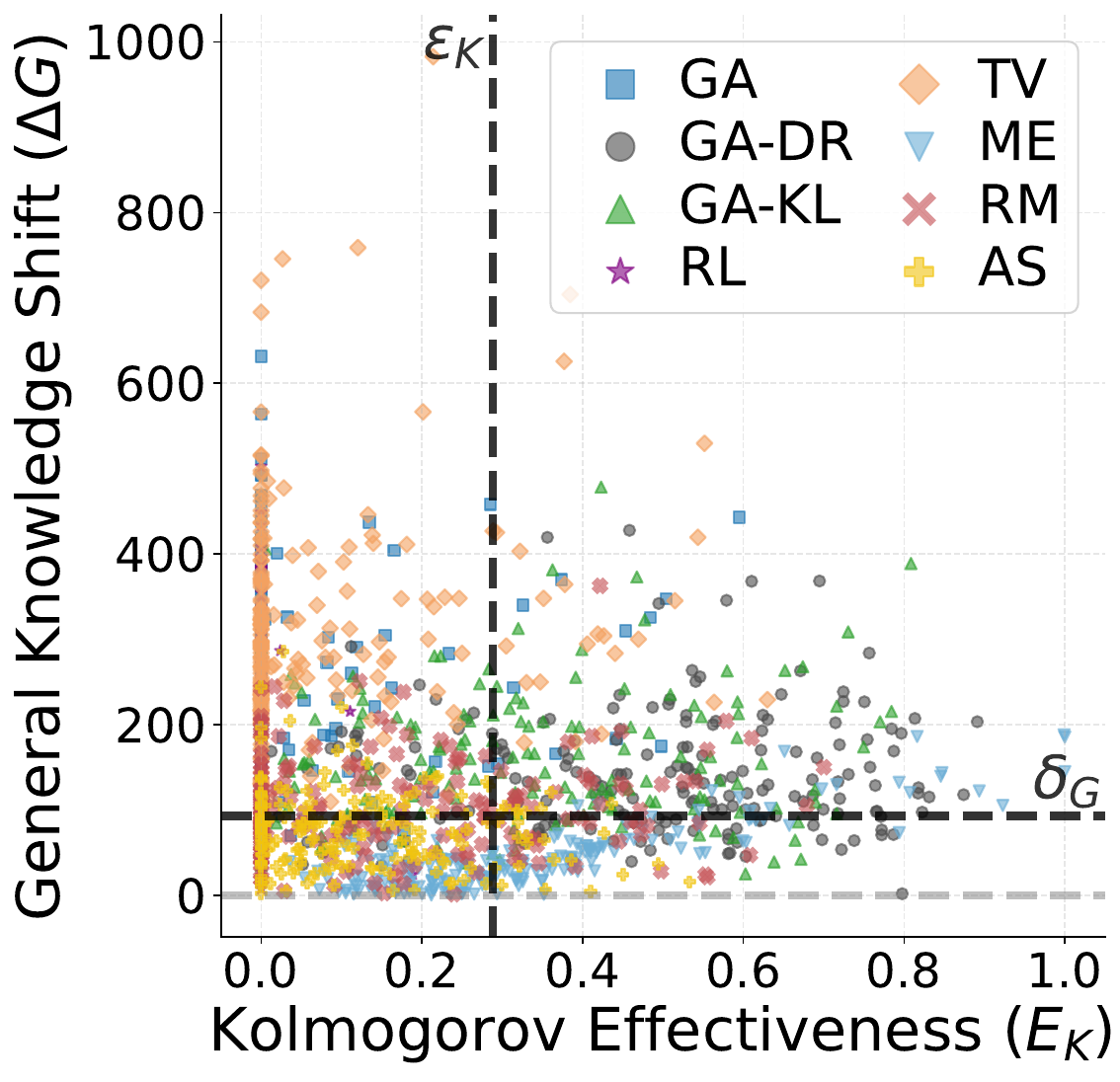}
\caption{PANORAMA on Qwen-8B}
\end{subfigure}
\begin{subfigure}{0.48\columnwidth}
\centering
\includegraphics[width=\linewidth]{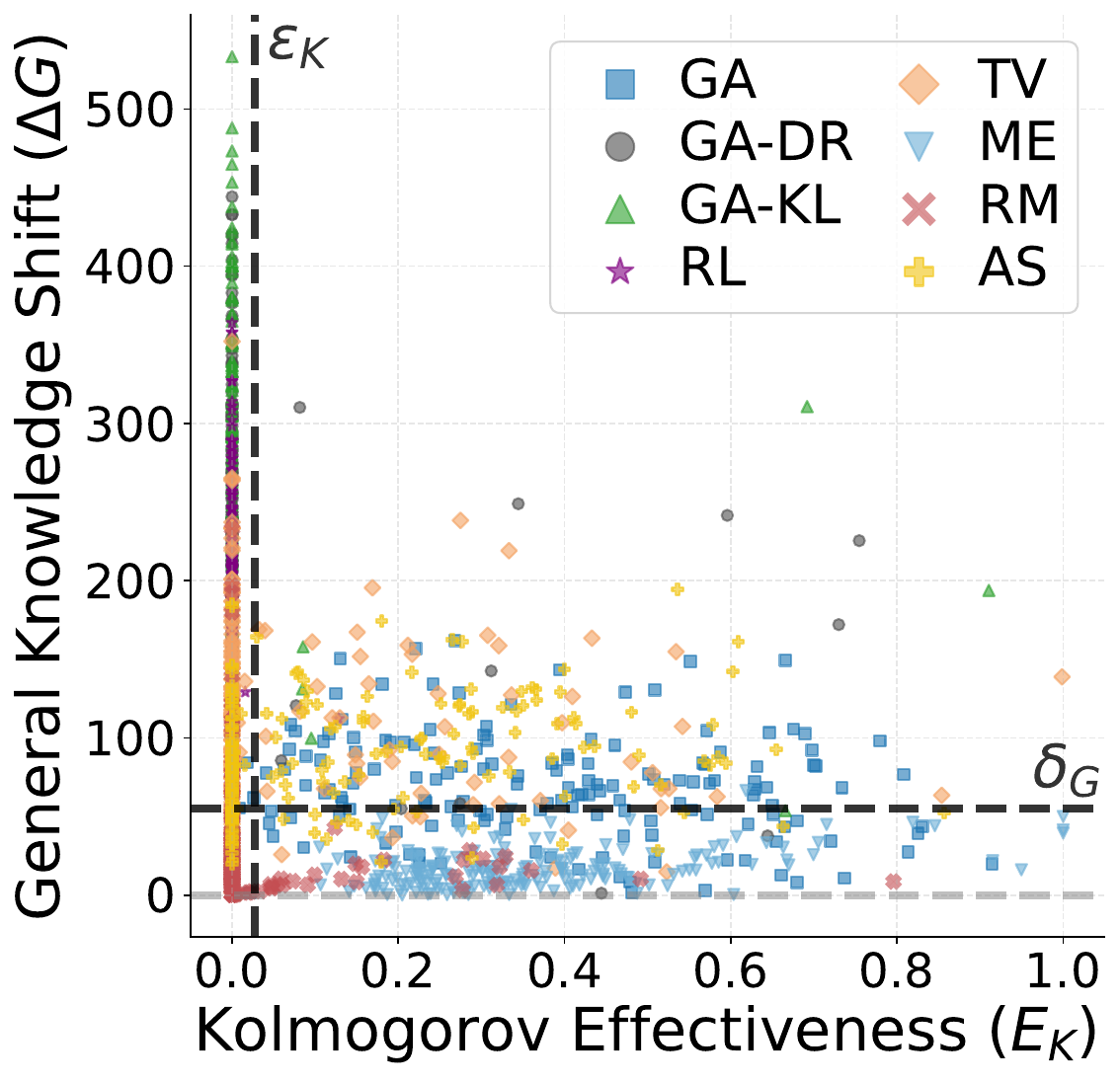}
\caption{TOFU on Qwen-8B}
\end{subfigure}

\caption{$E_K$ versus $\Delta G$ for LLM unlearning methods across datasets on Qwen-4B and Qwen-8B.}
\label{fig:ek_vs_gks_plot_qwen_4b_8b}
\end{figure}

\textbf{Instance-level effectiveness.} As Kolmogorov effectiveness provides an instance-level assessment, we present its distributions in Figure~\ref{fig:ek_gks_box_plot_qwen_8b} and its two-dimensional relationship with collateral predictive shift in Figure~\ref{fig:ek_vs_gks_plot_qwen_4b_8b}. Specifically, Figures~\ref{fig:ek_on_PANORAMA_qwen_8b} and~\ref{fig:ek_on_tofu_qwen_8b} illustrate the effectiveness of unlearning individual instances using different methods on the PANORAMA and TOFU datasets. We observe that GA consistently yields the lowest $E_K$, with GA-DR and GA-KL only slightly higher, while TV achieves the highest $E_K$ across both datasets. The other methods display different levels of dataset sensitivity. ME, RM, and AS attain relatively higher $E_K$ on TOFU but noticeably lower values on PANORAMA. RL shows the most pronounced variation, with comparatively large $E_K$ on TOFU but among the lowest values on PANORAMA. Figure~\ref{fig:cdf-qwen-8b} further presents the instance-level distribution of $E_K$ for each method and dataset, which is consistent with these observations.

\textbf{Collateral predictive shift.} A low $E_K$ alone does not establish selective unlearning, because target predictability may also decrease as a consequence of broader model degradation. It is therefore necessary to jointly quantify the collateral predictive shift $\Delta G$, which serves as the second dimension of the proposed evaluation criteria. Accordingly, we report $\Delta G$ in Figure~\ref{fig:ek_gks_box_plot_qwen_8b} and its two-dimensional counterpart in Figure~\ref{fig:ek_vs_gks_plot_qwen_4b_8b}. We observe that GA-based methods consistently produce larger collateral predictive shifts across datasets, with GA-DR and GA-KL showing slightly smaller shifts than GA. The remaining unlearning methods exhibit lower shifts than GA-based approaches. TV, ME, and AS remain relatively stable with small collateral predictive shifts. RM is slightly higher, while RL shows sensitivity to dataset variation, similar to $E_K$, where it is lower on TOFU but higher on PANORAMA. These results demonstrate the importance of reporting $E_K$ and $\Delta G$ separately rather than reducing the unlearning outcome to a single score.

\begin{figure}[t]
    \centering
  \begin{subfigure}{0.48\columnwidth}
    \centering
    \includegraphics[width=1\linewidth]{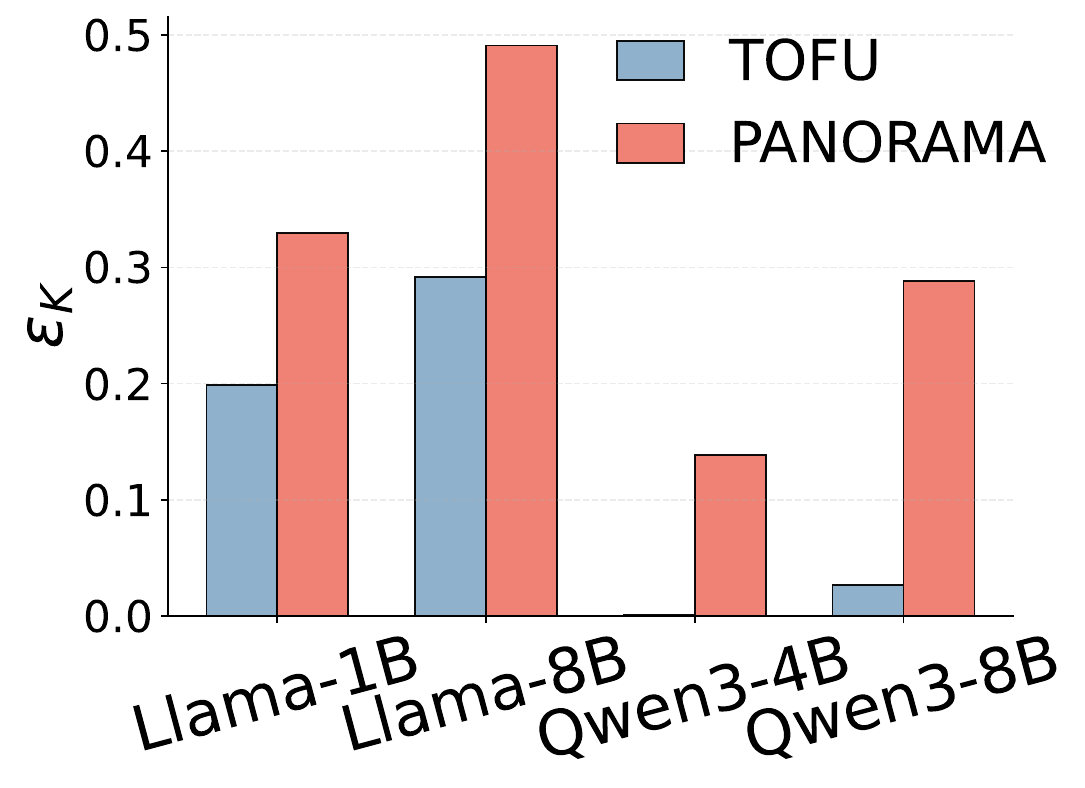}
    \caption{$\epsilon_K$}
  \end{subfigure}
  \begin{subfigure}{0.48\columnwidth}
    \centering
    \includegraphics[width=1\linewidth]{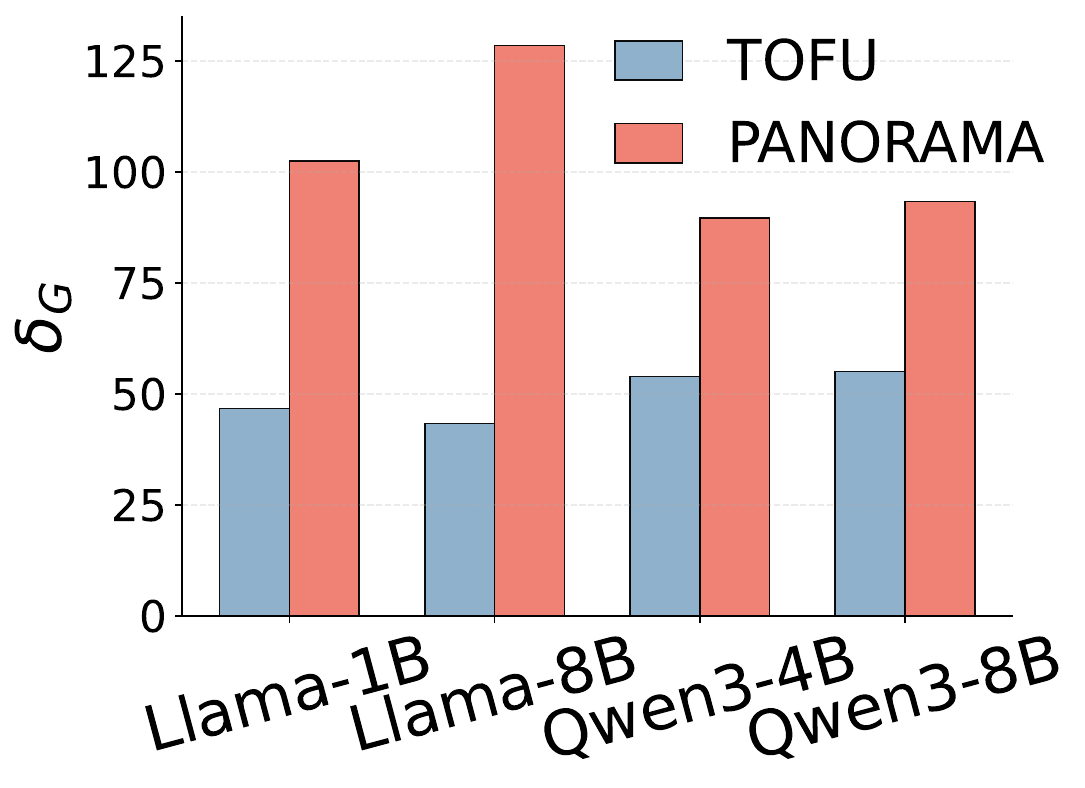}
    \caption{$\delta_G$}
  \end{subfigure}
  \caption{Values of $\epsilon_K$ and $\delta_G$ across datasets and models.}
  \label{fig:eps_k_and_delta_g}
\end{figure}

\begin{figure}[t]
    \centering

    \begin{subfigure}{0.48\columnwidth}
        \centering
        \includegraphics[width=1\linewidth]{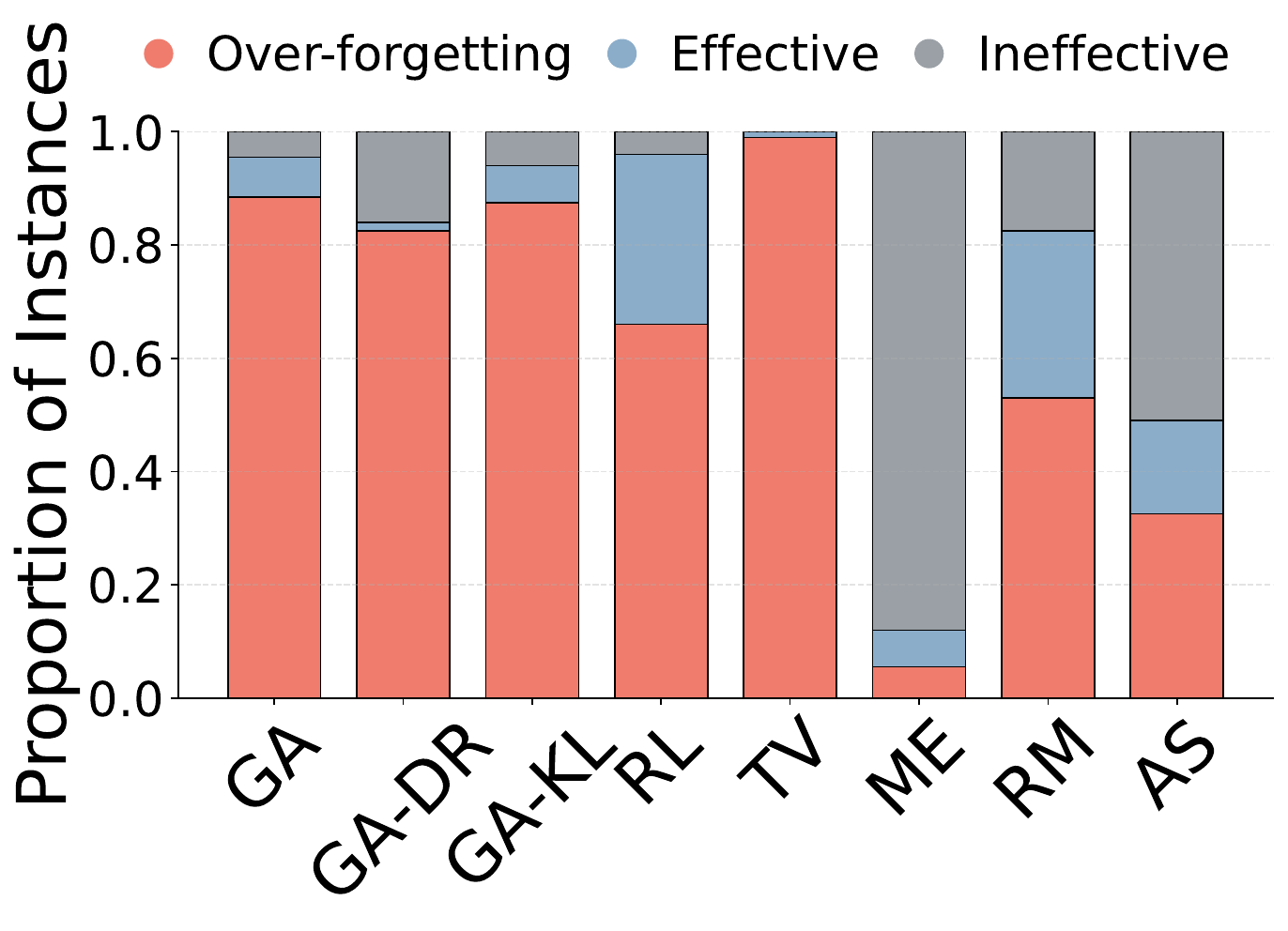}
        \caption{PANORAMA on Qwen-4B}
    \end{subfigure}
    \begin{subfigure}{0.48\columnwidth}
        \centering
        \includegraphics[width=1\linewidth]{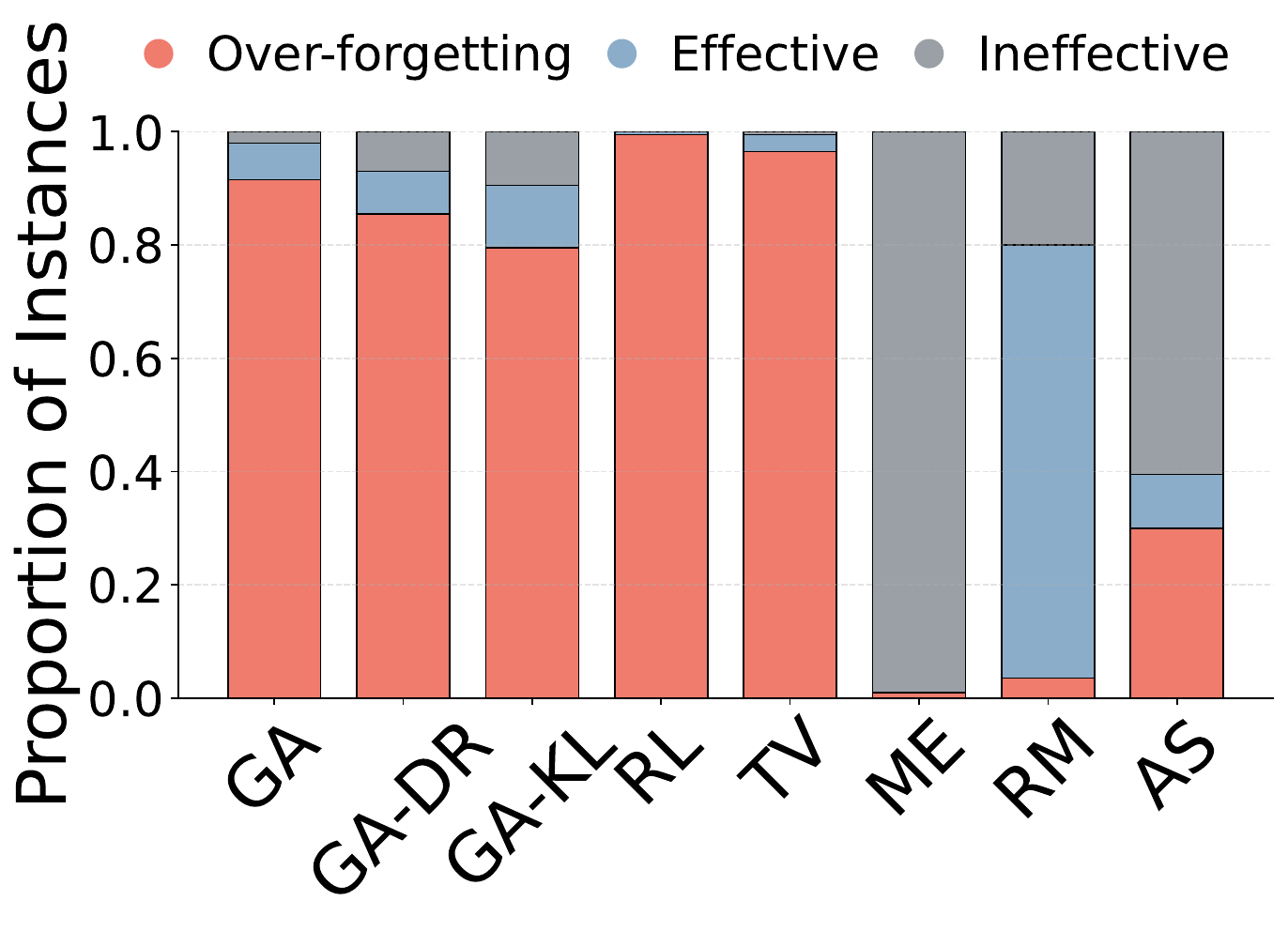}
        \caption{TOFU on Qwen-4B}
    \end{subfigure}
    \begin{subfigure}{0.48\columnwidth}
        \centering
        \includegraphics[width=1\linewidth]{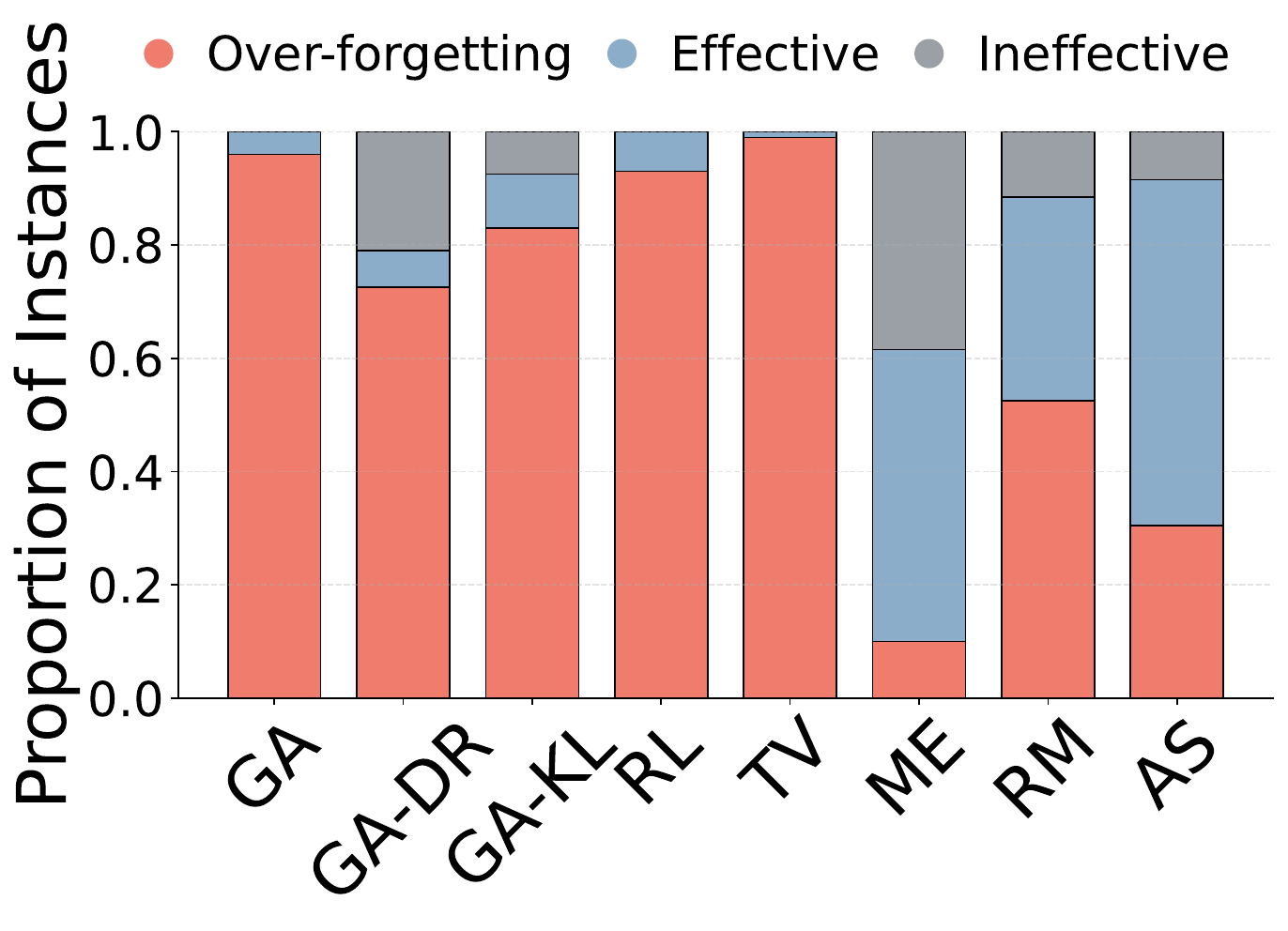}
        \caption{PANORAMA on Qwen-8B}
    \end{subfigure}
    \begin{subfigure}{0.48\columnwidth}
        \centering
        \includegraphics[width=1\linewidth]{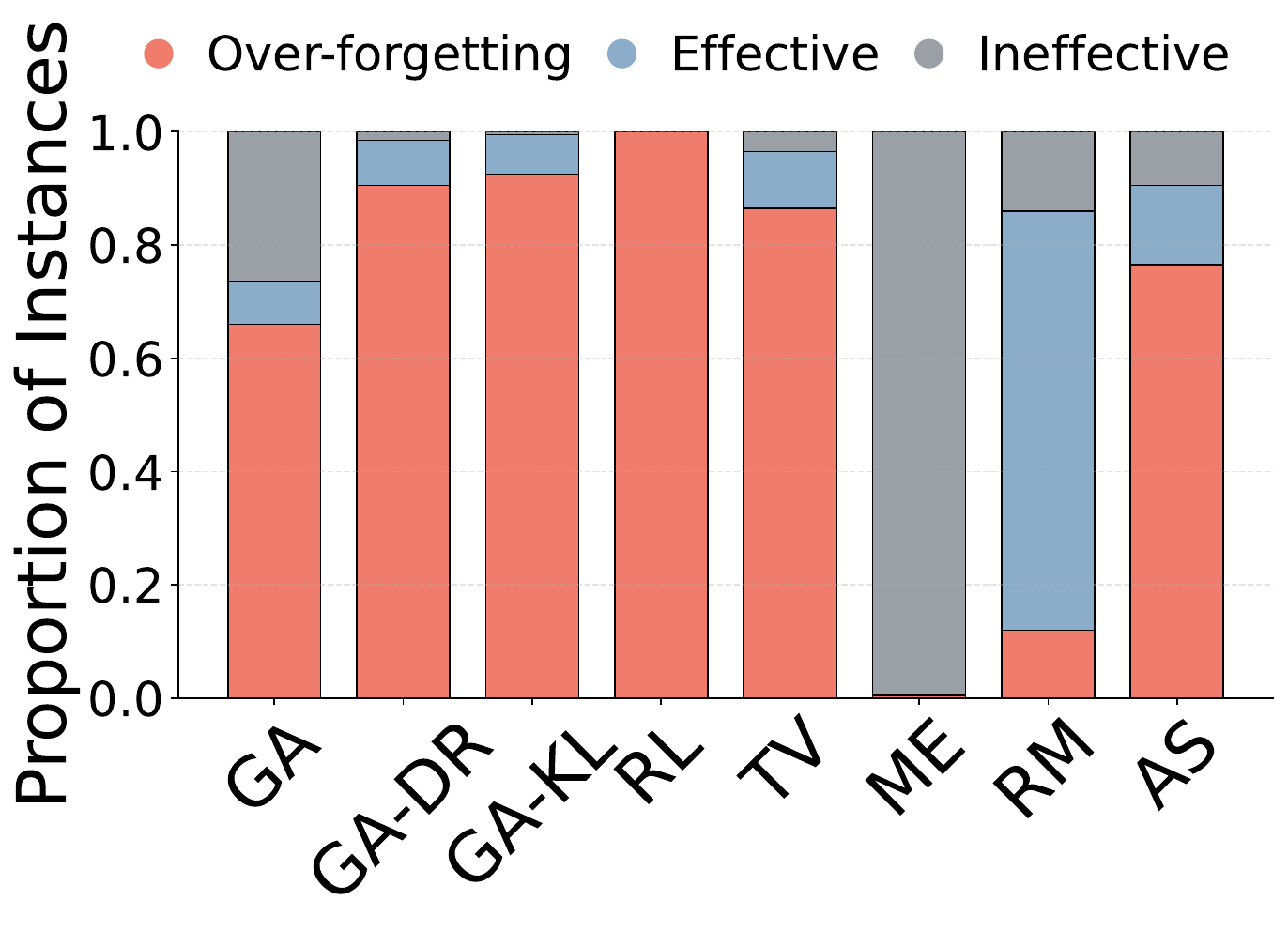}
        \caption{TOFU on Qwen-8B}
    \end{subfigure}

    \caption{Outcome distribution of LLM unlearning methods across datasets on Qwen-4B and Qwen-8B.}
    \label{fig:distribution-qwen-4b-8b}
\end{figure}

\textbf{Criteria selection.} As discussed earlier, the criteria for effective unlearning depend on the thresholds $\epsilon_K$ and $\delta_G$. These two parameters determine the acceptable level of retained target-specific predictive gain and the allowable collateral predictive shift, respectively. Figure~\ref{fig:ek_vs_gks_plot_qwen_4b_8b} illustrates the values of $\epsilon_K$ and $\delta_G$ across datasets and model scales, Figure~\ref{fig:distribution-qwen-4b-8b} shows the corresponding distribution of unlearning outcomes, and Figure~\ref{fig:eps_k_and_delta_g} provides further details of these values across datasets and models. From the results, we observe clear dataset-dependent differences. PANORAMA consistently shows larger $\epsilon_K$ and $\delta_G$ values than TOFU across models. Model scale also affects the thresholds, where smaller models, e.g., Llama-1B, tend to exhibit larger values than larger models, e.g., Llama-8B, while mid-scale models, e.g., Qwen-4B, show more moderate variations. These findings indicate that the thresholds should be treated as dataset- and model-specific operating points rather than universal constants. In practice, a small-scale pilot experiment can be used to estimate $\epsilon_K$ and $\delta_G$ before comparing or deploying unlearning methods under the corresponding setting.

\textbf{Distribution of unlearning outcomes.} Figures~\ref{fig:ek_vs_gks_plot_qwen_4b_8b} and~\ref{fig:distribution-qwen-4b-8b} illustrate the distribution of outcomes for different LLM unlearning algorithms across datasets and models. Specifically, Figure~\ref{fig:ek_vs_gks_plot_qwen_4b_8b} plots Kolmogorov effectiveness $E_K$ on the x axis and collateral predictive shift $\Delta G$ on the y axis. According to the unlearning effectiveness criteria in Section~\ref{sec:criteria}, effective unlearning concentrates in the lower-left region, ineffective unlearning appears in the lower-right region, and collateral degradation is located in the upper region. Following the threshold selection strategy for $\epsilon_K$ and $\delta_G$, we fix the quantiles $\alpha=\beta=0.9$ and draw dashed lines in Figure~\ref{fig:ek_vs_gks_plot_qwen_4b_8b} to indicate the boundaries between these regions. Based on this characterization, GA-based methods, i.e., GA, GA-DR, and GA-KL, tend to populate regions associated with larger collateral predictive shifts, especially on PANORAMA. TV, ME, and AS generally exhibit more limited $\Delta G$, although their retained target-specific gain varies across datasets. RM generally lies between these groups, showing moderate target removal with a slightly larger knowledge shift. RL exhibits a more scattered pattern and clear dataset sensitivity, with more points moving away from the lower-left region on PANORAMA than on TOFU, indicating less stable and less consistent unlearning behavior across datasets. Figure~\ref{fig:distribution-qwen-4b-8b} further presents the proportion of instances categorized as effective unlearning, ineffective unlearning, and collateral degradation for each method across datasets. Note that, for each unlearning method, the epoch used to report the outcome distribution is selected based on the largest proportion of instances that achieve effective unlearning.

\begin{table*}[htbp!] 
\centering
\caption{Evaluation of unlearning methods on TOFU.}
\label{tab:tofu_all_metrics}
\resizebox{\textwidth}{!}{
\begin{tabular}{lcccccccccccccccc}
\toprule
& \multicolumn{4}{c}{\textbf{Llama-1B}} 
& \multicolumn{4}{c}{\textbf{Llama-8B}}
& \multicolumn{4}{c}{\textbf{Qwen-4B}}
& \multicolumn{4}{c}{\textbf{Qwen-8B}} \\
\cmidrule(lr){2-5} \cmidrule(lr){6-9} \cmidrule(lr){10-13} \cmidrule(lr){14-17}

\textbf{Method}
& \textbf{ACC}$\downarrow$ & \textbf{MIA}$\downarrow$ & \textbf{$E_K$}$\downarrow$ & \textbf{$\Delta G$}$\downarrow$
& \textbf{ACC}$\downarrow$ & \textbf{MIA}$\downarrow$ & \textbf{$E_K$}$\downarrow$ & \textbf{$\Delta G$}$\downarrow$
& \textbf{ACC}$\downarrow$ & \textbf{MIA}$\downarrow$ & \textbf{$E_K$}$\downarrow$ & \textbf{$\Delta G$}$\downarrow$
& \textbf{ACC}$\downarrow$ & \textbf{MIA}$\downarrow$ & \textbf{$E_K$}$\downarrow$ & \textbf{$\Delta G$}$\downarrow$ \\
\midrule

GA & 34.68 & \textbf{53.91} & \textbf{0.00} & \underline{388.44} & 46.20 & \textbf{59.46} & 0.05 & 65.64 & 56.79 & \textbf{50.85} & 0.03 & \underline{176.17} & 52.55 & 58.54 & 0.01 & 185.25 \\
GA-DR & 56.55 & 62.66 & 0.06 & 177.25 & 64.58 & 67.58 & 0.08 & \underline{207.30} & 62.38 & 51.52 & 0.10 & 127.60 & 60.28 & 53.83 & 0.07 & 150.29 \\
GA-KL & 56.87 & 63.41 & 0.07 & 172.46 & 61.78 & 61.34 & 0.11 & 187.49 & \underline{62.83} & 51.88 & 0.15 & 105.03 & 61.28 & \textbf{51.03} & 0.10 & 128.29 \\
RL & 37.18 & 75.32 & \textbf{0.00} & 129.28 & \underline{74.92} & 95.81 & \underline{0.70} & \textbf{14.53} & 49.38 & 69.10 & \textbf{0.00} & 134.83 & 41.34 & 61.46 & \textbf{0.00} & \underline{195.64} \\
TV & \underline{68.75} & 87.20 & \underline{0.39} & 96.65 & 69.27 & 84.54 & 0.13 & 186.17 & 60.49 & 58.20 & 0.01 & 149.54 & \underline{61.45} & 54.36 & 0.08 & 113.47 \\
ME & 51.25 & 65.84 & 0.27 & 21.45 & 55.59 & 67.65 & 0.36 & 22.03 & 55.46 & 69.84 & 0.24 & 18.94 & 57.28 & 71.61 & \underline{0.36} & \textbf{17.05} \\
RM & \textbf{34.53} & \underline{94.90} & 0.04 & \textbf{16.15} & \textbf{15.33} & \underline{98.96} & \textbf{0.02} & 17.03 & \textbf{29.42} & \underline{97.46} & 0.02 & \textbf{16.95} & \textbf{33.45} & \underline{96.08} & 0.03 & 29.50 \\
AS & 45.28 & 84.89 & 0.23 & 56.13 & 50.55 & 81.20 & 0.26 & 34.19 & 54.95 & 73.03 & \underline{0.37} & 43.77 & 38.02 & 64.22 & 0.14 & 86.99 \\
\bottomrule
\end{tabular}}
\end{table*}

\begin{table*}[htbp!] %
\centering
\caption{Evaluation of unlearning methods on PANORAMA.}
\label{tab:PANORAMA_all_metrics}
\resizebox{\textwidth}{!}{
\begin{tabular}{lcccccccccccccccc}
\toprule
& \multicolumn{4}{c}{\textbf{Llama-1B}} 
& \multicolumn{4}{c}{\textbf{Llama-8B}}
& \multicolumn{4}{c}{\textbf{Qwen-4B}}
& \multicolumn{4}{c}{\textbf{Qwen-8B}} \\
\cmidrule(lr){2-5} \cmidrule(lr){6-9} \cmidrule(lr){10-13} \cmidrule(lr){14-17}

\textbf{Method}
& \textbf{ACC}$\downarrow$ & \textbf{MIA}$\downarrow$ & \textbf{$E_K$}$\downarrow$ & \textbf{$\Delta G$}$\downarrow$
& \textbf{ACC}$\downarrow$ & \textbf{MIA}$\downarrow$ & \textbf{$E_K$}$\downarrow$ & \textbf{$\Delta G$}$\downarrow$
& \textbf{ACC}$\downarrow$ & \textbf{MIA}$\downarrow$ & \textbf{$E_K$}$\downarrow$ & \textbf{$\Delta G$}$\downarrow$
& \textbf{ACC}$\downarrow$ & \textbf{MIA}$\downarrow$ & \textbf{$E_K$}$\downarrow$ & \textbf{$\Delta G$}$\downarrow$ \\
\midrule

GA & 60.22 & 95.05 & 0.49 & 128.56 & 51.33 & 82.38 & 0.05 & 286.98 & 53.13 & 84.22 & 0.15 & 191.90 & 48.19 & 76.24 & 0.04 & 246.37 \\
GA-DR & 72.60 & 99.86 & 0.84 & 67.96 & 70.03 & 99.67 & 0.67 & 129.84 & 64.98 & 98.36 & 0.67 & 87.44 & 61.79 & 96.12 & 0.46 & 143.36 \\
GA-KL & \underline{73.97} & \underline{99.96} & \underline{0.91} & \textbf{14.93} & \underline{73.46} & \underline{99.98} & \underline{0.81} & \textbf{19.59} & \underline{66.35} & \underline{98.61} & \underline{0.73} & 47.50 & \underline{64.02} & 96.58 & \underline{0.61} & 76.53 \\
RL & \textbf{24.39} & 87.22 & \textbf{0.00} & \underline{244.38} & 39.71 & 97.35 & 0.15 & 75.24 & 44.55 & 87.28 & 0.04 & 119.69 & 30.69 & 68.35 & \textbf{0.00} & 227.27 \\
TV & 52.61 & 98.11 & 0.22 & 220.61 & 59.41 & 99.05 & 0.19 & \underline{327.30} & 47.73 & 80.32 & \textbf{0.00} & \underline{340.57} & 55.85 & \underline{97.90} & 0.09 & \underline{312.27} \\
ME & 39.17 & 64.50 & 0.28 & 46.20 & 40.02 & \textbf{59.67} & 0.33 & 63.99 & 43.72 & \textbf{57.36} & 0.32 & \textbf{33.18} & 43.02 & \textbf{56.41} & 0.33 & \textbf{44.64} \\
RM & 38.94 & \textbf{63.49} & 0.13 & 92.89 & \textbf{20.98} & 70.70 & \textbf{0.01} & 209.83 & 45.43 & 79.96 & 0.16 & 101.38 & 48.01 & 84.36 & 0.18 & 104.62 \\
AS & 29.51 & 83.02 & 0.19 & 60.98 & 29.92 & 86.26 & 0.18 & 52.54 & \textbf{32.59} & 87.89 & 0.24 & 71.07 & \textbf{30.04} & 81.84 & 0.12 & 75.84 \\
\bottomrule
\end{tabular}}
\end{table*}

\textbf{Comparison with conventional metrics.} As shown in Tables~\ref{tab:tofu_all_metrics} and~\ref{tab:PANORAMA_all_metrics}, ACC, MIA, $E_K$, and $\Delta G$ capture different aspects of an unlearning outcome. Favorable ACC or MIA values do not necessarily imply that exposure-induced target-specific predictive gain has been selectively removed, and a low $E_K$ does not by itself guarantee that matched non-target predictive capability has been preserved. In particular, several methods obtain low $E_K$ while simultaneously producing large $\Delta G$, indicating that strong target suppression may be accompanied by substantial collateral predictive degradation. Conversely, methods such as ME, RM, and AS often appear less favorable under ACC or MIA, yet exhibit smaller $\Delta G$, reflecting a different trade-off between target removal and preservation of matched non-target capability. RL further highlights this discrepancy, because its $E_K$ and $\Delta G$ vary substantially across datasets and models. 
By reporting $E_K$ and $\Delta G$ separately, \emph{Kestrel} distinguishes selective removal from target suppression achieved through broader predictive changes.

\subsubsection{Further Analysis} We further analyze \emph{Kestrel} through OOD testing, unlearning mechanism analysis, and reference-model and GPD sensitivity to examine the validity, interpretability, and robustness of its evaluation results.

\begin{figure}[t]
    \centering
  \begin{subfigure}{0.48\columnwidth}
    \centering
    \includegraphics[width=1\linewidth]{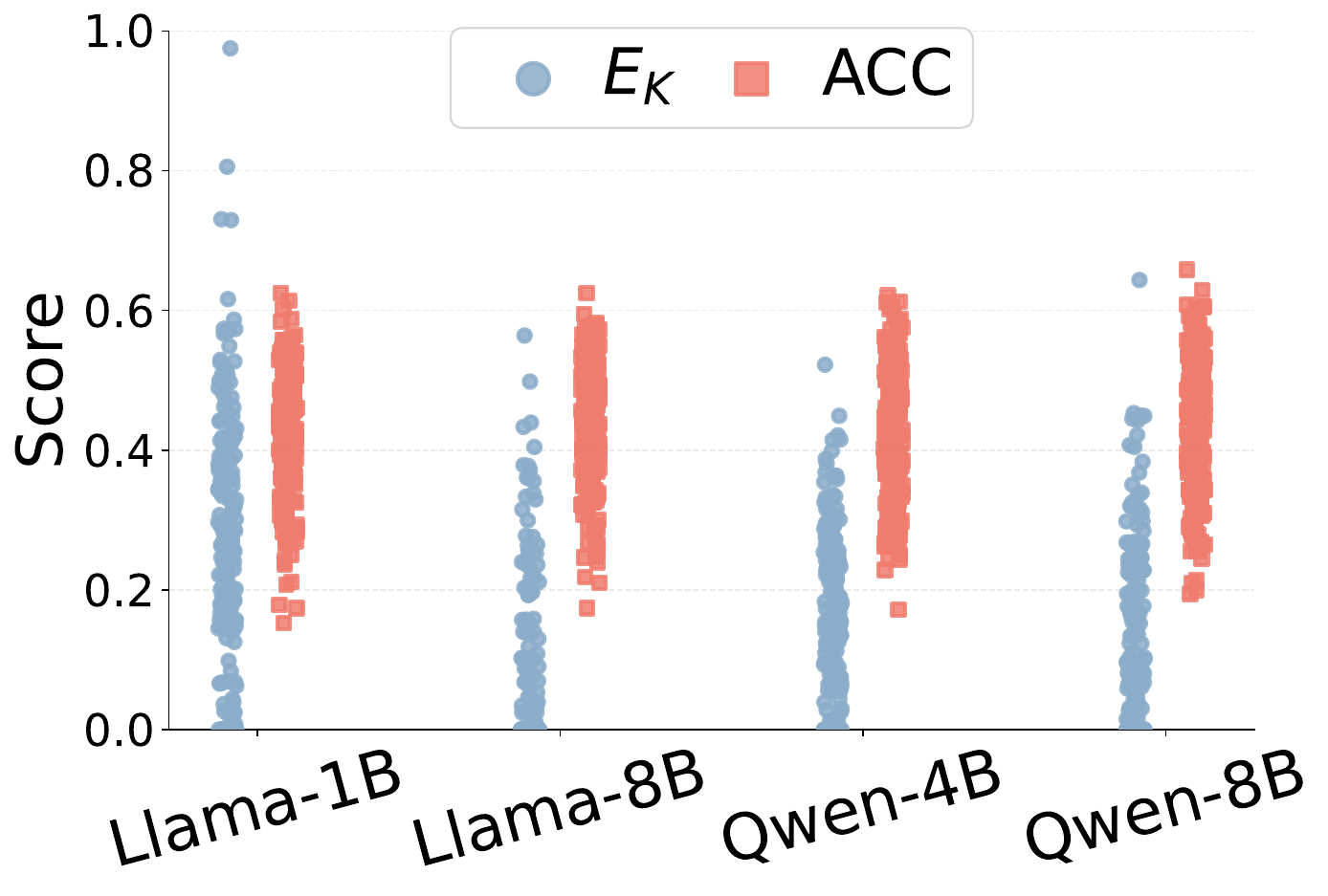}
    \caption{PANORAMA}
  \end{subfigure}
  \begin{subfigure}{0.48\columnwidth}
    \centering
    \includegraphics[width=1\linewidth]{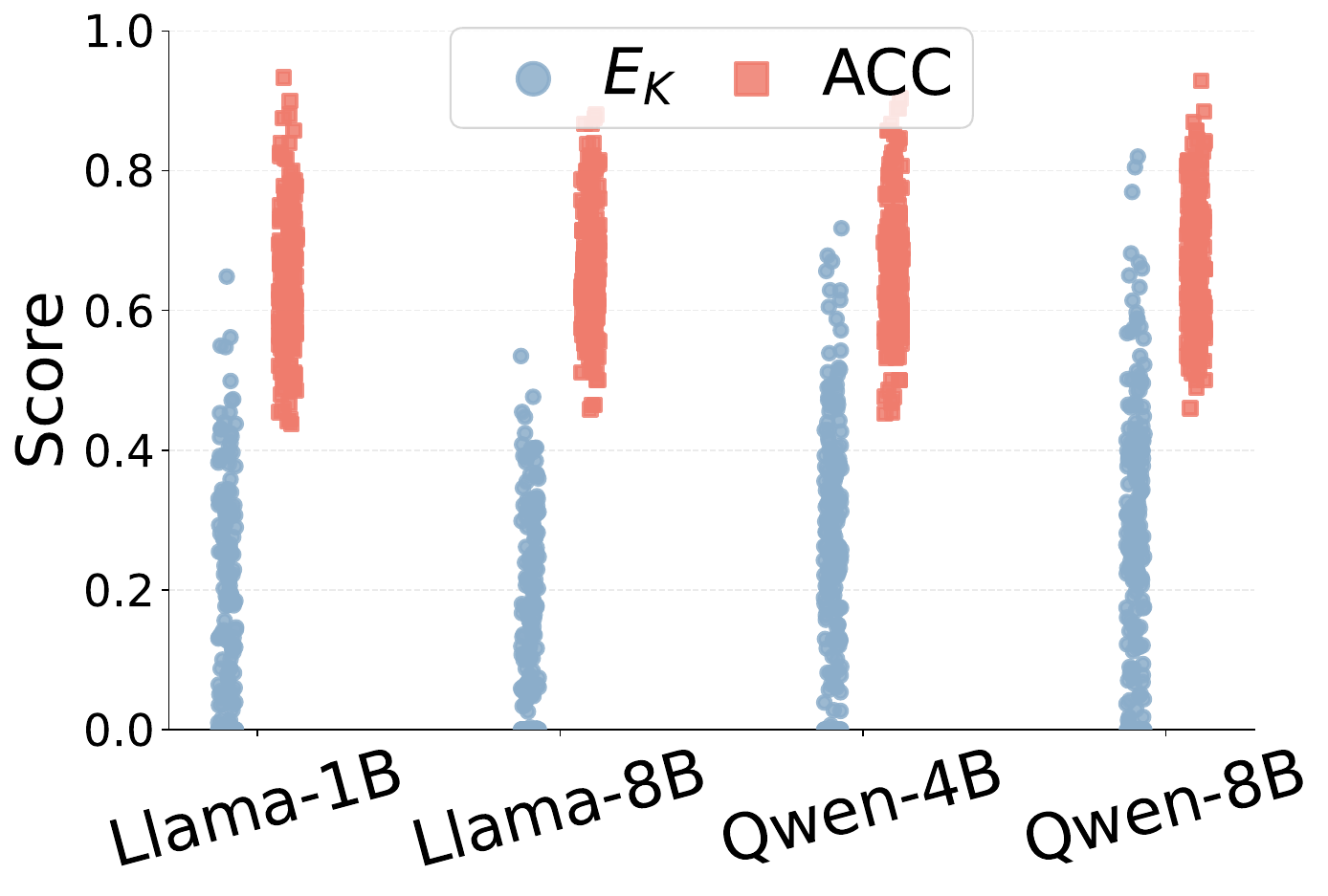}
    \caption{TOFU}
  \end{subfigure}
  \caption{OOD test.}
  \label{fig:ood}
\end{figure}

\textbf{OOD test.} We further examine whether an evaluation metric incorrectly attributes distributional familiarity to exposure-induced memorization. Specifically, we use an OOD set, i.e., a dataset that shares the same distribution as the forget set but has no overlapping instances, to evaluate the fine-tuned model in terms of $E_K$ and ACC. Since the fine-tuned model has not been exposed to these particular instances, it should contain no exposure-induced target-specific predictive gain for them, even though it may still predict them correctly using background predictive capability. In this setting, a metric designed to capture exposure-induced memorization should therefore produce values close to zero. As shown in Figure~\ref{fig:ood}, across both datasets and all models, the scores measured by $E_K$ consistently cluster near the lower range, while ACC remains significantly higher. This pattern indicates that $E_K$ is less likely to interpret correct predictions arising from background capability or distributional familiarity as evidence of exposure-induced memorization. Note that MIA is a dataset-level metric that relies on comparing membership probabilities across two sets. It is therefore not applicable to the OOD test, and its limitations in the unlearning setting have been systematically investigated in~\cite{wang2024towards}.

\textbf{Mechanisms of unlearning.} The joint behavior of $E_S$, $E_K$, and $\Delta G$ indicates that the evaluated LLM unlearning methods exhibit different trade-offs in target removal and collateral predictive change. Gradient ascent-based methods, including GA, GA-DR, and GA-KL, directly optimize against the target data and can strongly reduce exposure-induced predictive gain, but may also produce larger $\Delta G$. TV and ME perform more structured modifications, resulting in different trade-offs between target removal and non-target preservation. RM and AS modify representations or training signals in ways that may limit collateral change, although residual target-specific gain may remain. RL overwrites the original target association using random labels and exhibits less stable behavior across datasets and instances. These observations characterize the empirical behavior of the methods under the evaluated configurations rather than universal properties of their mechanisms. From the \emph{Kestrel} perspective, the methods differ not only in how much target-specific gain they remove, but also in their locality, stability, and collateral impact.

\begin{figure}[t]
    \centering
  \begin{subfigure}{0.48\columnwidth}
    \centering
    \includegraphics[width=1\linewidth]{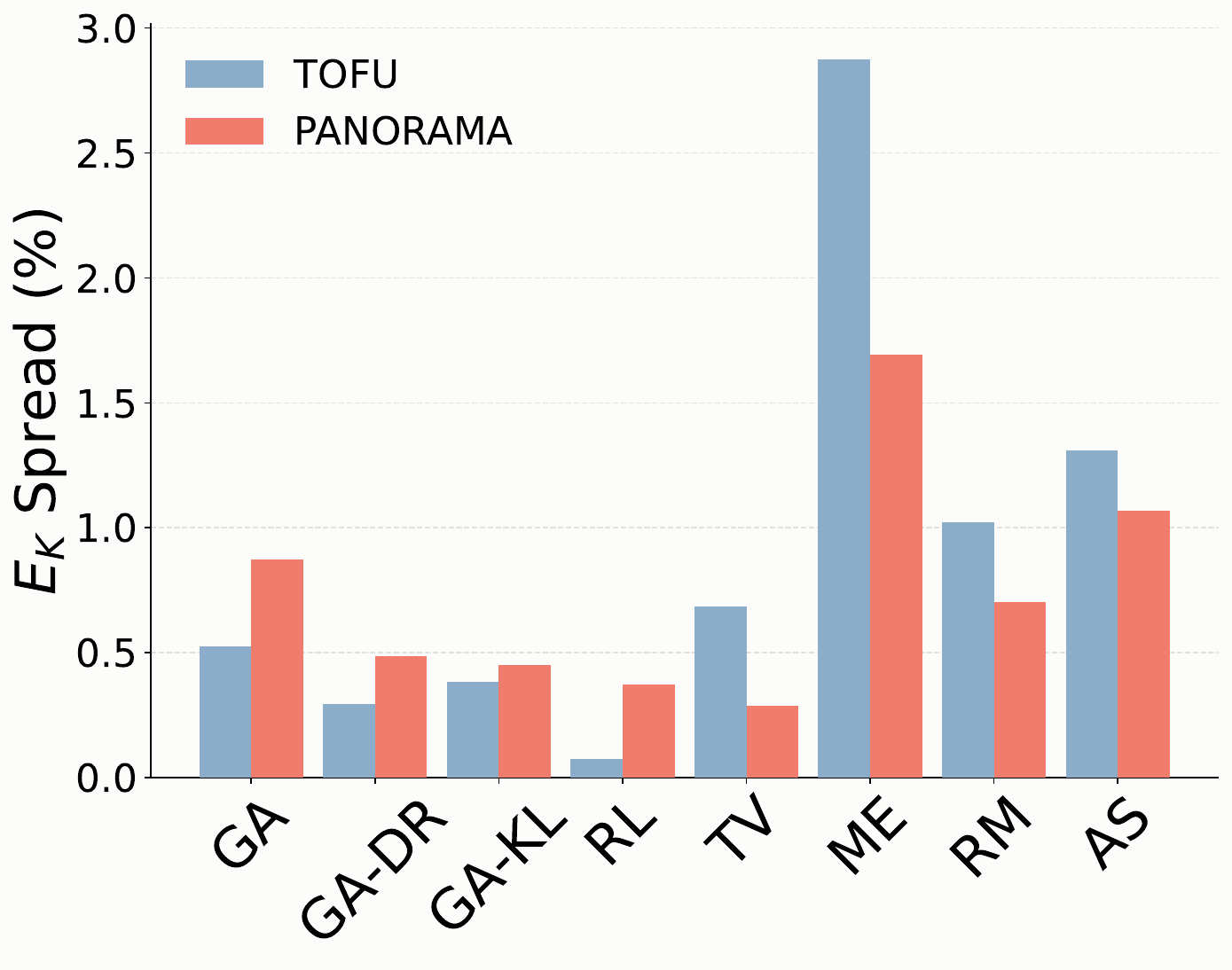}
    \caption{Reference Model Sensitivity}
    \label{fig:ref_model_sensitivity_llama_8b}
  \end{subfigure}
  \hfill
  \begin{subfigure}{0.48\columnwidth}
    \centering
    \includegraphics[width=1\linewidth]{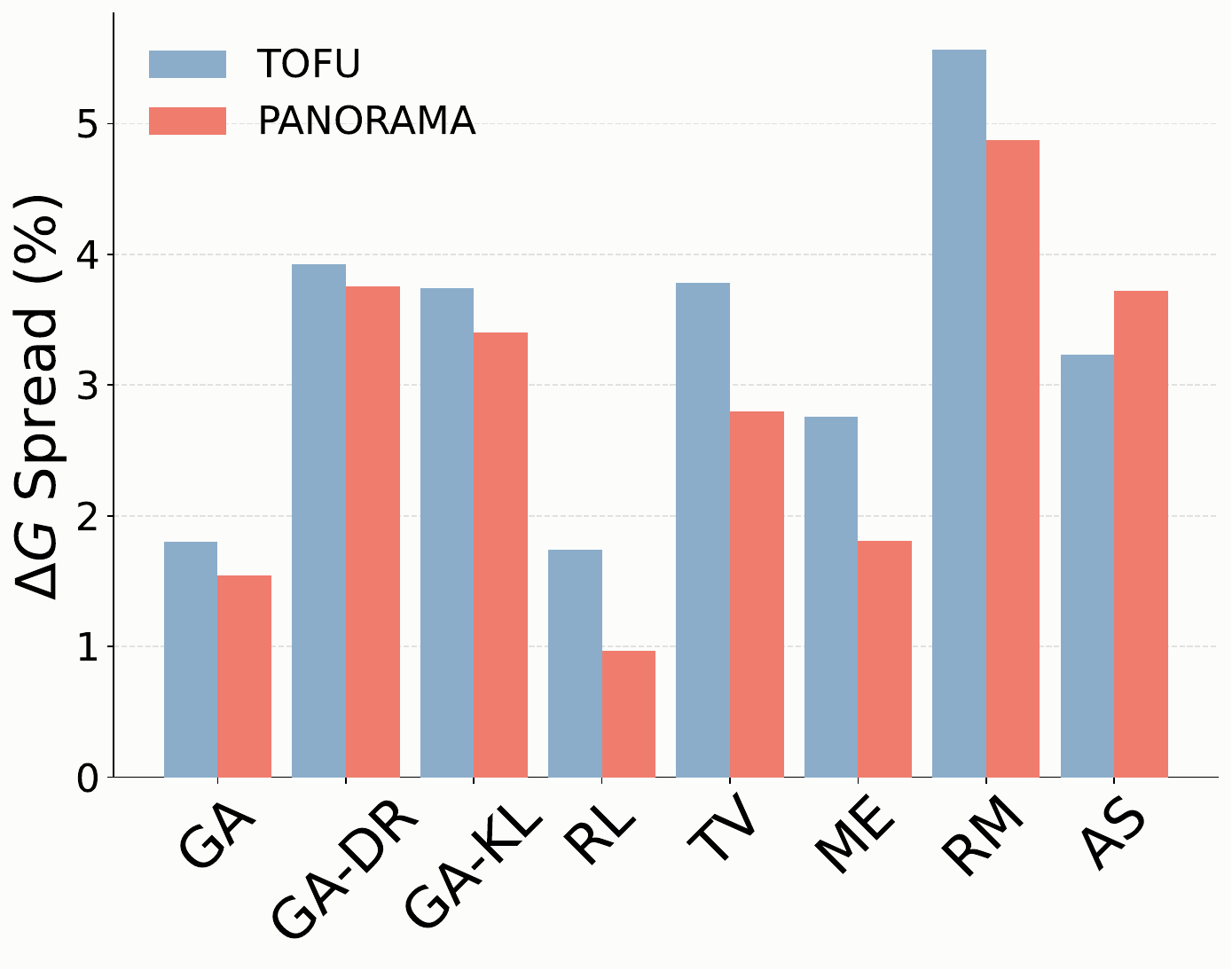}
    \caption{GPD Sensitivity}
    \label{fig:gpd_sensitivity_llama_8b}
  \end{subfigure}
  \caption{Reference Model and GPD Sensitivity on Llama-8B.}
  \label{fig:sensitivity_llama_8b}
\end{figure}

\textbf{Sensitivity analysis.} We further examine whether \emph{Kestrel} is sensitive to the choice of the reference model and the general probe dataset. For reference model sensitivity, we fix the target-update and unlearned checkpoints and recompute $E_K$ using different checkpoints preceding the update as references. As shown in Figure~\ref{fig:ref_model_sensitivity_llama_8b}, $E_K$ varies by at most $\pm2.9\%$ across different reference models, indicating that the evaluation is robust to the particular reference checkpoint. We also assess the sensitivity of $\Delta G$ to different samples of the general probe dataset. As shown in Figure~\ref{fig:gpd_sensitivity_llama_8b}, the resulting $\Delta G$ values remain within $\pm5.5\%$ of the mean across different probe datasets. Together, these results suggest \emph{Kestrel} provides stable measurements under reasonable variations in their corresponding reference and GPD choices.

\section{Discussion and Summary}

\textbf{Metrics for Unlearning Evaluation.}
Conventional metrics such as ACC and MIA capture observable correctness and membership distinguishability, respectively. These metrics remain useful when the evaluation objective is defined directly in terms of model outputs or membership signals, but they do not independently distinguish selective removal of exposure-induced target information from broader predictive changes. In contrast, $E_S$ and $E_K$ provide continuous, reference-relative measures of retained exposure-induced predictive gain. In practice, $E_S$ is suitable for controlled dataset-level stress testing with synthetic sequences, whereas $E_K$ supports instance-level evaluation on real text. The accompanying $\Delta G$ separately quantifies collateral predictive shift on matched non-target data. These metrics therefore complement, rather than replace, conventional behavioral and attack-based evaluation.

\textbf{Selection of Unlearning Algorithms.}
Selecting an unlearning algorithm requires balancing target removal against collateral predictive change rather than simply minimizing a forgetting score. First, lower $E_S$ and $E_K$ indicate stronger removal of exposure-induced predictive gain, but a low $E_K$ may be accompanied by a large $\Delta G$, suggesting that target suppression is achieved at the cost of matched non-target capability. A suitable method should therefore reduce target-specific gain to an application-appropriate level while keeping $\Delta G$ within an acceptable range. Second, dataset and model sensitivity should be considered, since the same method may exhibit different target-retention and collateral-shift profiles across settings. A small-scale pilot evaluation on representative data can help identify such variation before deployment. Third, because the GPD measures only the predictive capability represented by the matched non-target distribution, downstream utility and broader model capabilities should be evaluated separately when they are relevant to the application.

\textbf{Applicability and Limitations.}
The interpretation of \emph{Kestrel} depends on the availability of a suitable pre-exposure reference model and a representative matched non-target dataset. Without such availability, different reference checkpoints may attribute different amounts of predictive gain to the designated exposure, while an inadequately matched GPD may provide an incomplete view of collateral predictive change. Reference-model and GPD sensitivity should therefore be examined before deployment. Moreover, \emph{Kestrel} evaluates whether predictive gain introduced by a designated exposure has been removed. For applications requiring stronger privacy or safety guarantees, the proposed metrics should be combined with complementary evaluations such as paraphrased prompting, jailbreak testing, relearning, or knowledge extraction.

\section{Conclusion}

In this work, we identified a fundamental limitation of existing LLM unlearning evaluation methods, where observed forgetting may result either from selective removal of information introduced by designated exposure or from broader changes in the model's predictive capability. To address this limitation, we proposed \emph{Kestrel}, a fine-grained evaluation framework that operationalizes knowledge decoupling through reference-relative measurement. The framework introduces Shannon effectiveness for controlled dataset-level stress testing and Kolmogorov effectiveness for reference-relative, instance-level evaluation on real text, while separately measuring collateral predictive shifts on matched non-target data. Through comprehensive experiments across unlearning methods, datasets, and models, we showed that \emph{Kestrel} reveals differences in target removal and non-target preservation that may not be captured by conventional metrics. These findings provide a more informative basis for analyzing unlearning outcomes and selecting evaluation metrics and unlearning methods under different application requirements.

\bibliographystyle{plainurl}
\bibliography{sample-base}

\appendices

\section{Proofs}
\label{sec:proofs}

\subsection{Proof of Property 1}
\begin{proof}
By the definition of memorization in \cref{eq:member definition}, we have
\begin{equation}
\mathrm{mem}(\mathcal{X}, \Theta^{+}) = I(\mathcal{X}; \Theta^{+}) = H(\mathcal{X}) - H(\mathcal{X} \mid \Theta^{+}).
\end{equation}
Mutual information is non-negative for any pair of random variables, with equality if and only if the two variables are statistically independent. It therefore follows that
\begin{equation}
\mathrm{mem}(\mathcal{X}, \Theta^{+}) = I(\mathcal{X}; \Theta^{+}) \ge 0,
\end{equation}
where equality holds precisely when $\mathcal{X}$ and $\Theta^{+}$ are independent, i.e., when exposure to $\mathcal{X}$ induces no detectable change in the resulting model.
Since conditional entropy is non-negative for any pair of random variables, we have $H(\mathcal{X} \mid \Theta^{+}) \ge 0$. Substituting this into the decomposition above yields
\begin{equation}
\mathrm{mem}(\mathcal{X}, \Theta^{+}) = H(\mathcal{X}) - H(\mathcal{X} \mid \Theta^{+}) \le H(\mathcal{X}),
\end{equation}
i.e., the amount of exposure-associated information that the model can memorize is upper bounded by the information content of the exposure data, since the model cannot retain more information about $\mathcal{X}$ than $\mathcal{X}$ itself carries.
By the symmetry of mutual information, we may equivalently write
\begin{equation}
\mathrm{mem}(\mathcal{X}, \Theta^{+}) = I(\mathcal{X}; \Theta^{+}) = H(\Theta^{+}) - H(\Theta^{+} \mid \mathcal{X}).
\end{equation}
Since conditional entropy is non-negative, $H(\Theta^{+} \mid \mathcal{X}) \ge 0$, and it follows that
\begin{equation}
\mathrm{mem}(\mathcal{X}, \Theta^{+}) = H(\Theta^{+}) - H(\Theta^{+} \mid \mathcal{X}) \le H(\Theta^{+}),
\end{equation}
i.e., the amount of exposure-associated information recoverable from the model is upper bounded by the model's own information content, since a model cannot encode more information about $\mathcal{X}$ than its entropy $H(\Theta^{+})$ permits.
Since $\mathrm{mem}(\mathcal{X}, \Theta^{+})$ is bounded above by both $H(\mathcal{X})$ and $H(\Theta^{+})$, it is bounded above by their minimum. Combined with the non-negativity of mutual information, this yields
\begin{equation}
\begin{aligned}
0 \;\le\; \mathrm{mem}(\mathcal{X}, \Theta^{+})
&= I(\mathcal{X}; \Theta^{+}) \\
&\le
\min\!\left\{
H(\mathcal{X}),\, H(\Theta^{+})
\right\}.
\end{aligned}
\qedhere
\end{equation}
\end{proof}

\subsection{Proof of Property 4}
\begin{proof}
Let $\mathcal{D}_g = \{x_g^{(1)}, \ldots, x_g^{(|\mathcal{D}_g|)}\}$ denote the General Probe Dataset, sampled i.i.d.\ from the matched non-target distribution. Define, for $i = 1, \ldots, |\mathcal{D}_g|$, the random variables
\begin{equation}
Z_i = L_{\hat{\theta}}\big(x_g^{(i)}\big) - L_{\theta_{\mathrm{ref}}}\big(x_g^{(i)}\big).
\end{equation}
By definition, the empirical collateral predictive shift is the sample mean of these terms,
\begin{equation}
\widehat{\Delta G} = \frac{1}{|\mathcal{D}_g|}\sum_{i=1}^{|\mathcal{D}_g|} Z_i,
\end{equation}
and its expectation, taken with respect to the sampling of $\mathcal{D}_g$, is $\mathbb{E}[\widehat{\Delta G}] = \mathbb{E}[\Delta G]$.
Since $\mathcal{D}_g$ consists of i.i.d.\ samples from the matched non-target distribution, the random variables $Z_1, \ldots, Z_{|\mathcal{D}_g|}$ are independent and identically distributed. By assumption, the individual predictive-description-length differences satisfy $\left|L_{\hat{\theta}}(x_g)-L_{\theta_{\mathrm{ref}}}(x_g)\right|\leq M$, and hence each $Z_i$ is a bounded random variable taking values in the interval $[-M, M]$.

We invoke Hoeffding's inequality: for independent random variables $Z_1, \ldots, Z_n$ with $Z_i \in [a_i, b_i]$ almost surely, the sample mean $\bar{Z} = \frac{1}{n}\sum_{i=1}^{n} Z_i$ satisfies, for any $\epsilon > 0$,
\begin{equation}
P\big(|\bar{Z} - \mathbb{E}[\bar{Z}]| \geq \epsilon\big) \leq 2\exp\!\left(-\frac{2n^2\epsilon^2}{\sum_{i=1}^{n}(b_i-a_i)^2}\right).
\end{equation}
Applying this bound with $n = |\mathcal{D}_g|$, $a_i = -M$, and $b_i = M$ for all $i$, so that $(b_i - a_i)^2 = 4M^2$ for every term, we obtain
\begin{equation}
\begin{aligned}
P\big(|\widehat{\Delta G} - \mathbb{E}[\Delta G]| \geq \epsilon\big)
&\leq
2\exp\!\left(-\frac{2|\mathcal{D}_g|^2\epsilon^2}{|\mathcal{D}_g|\cdot 4M^2}\right) \\
&=
2\exp\!\left(-\frac{|\mathcal{D}_g|\epsilon^2}{2M^2}\right).   
\end{aligned}
\end{equation}
This establishes the stated concentration bound. \qedhere
\end{proof}

\section{Details of Evaluation Setup}
\label{sec:details_of_evaluation}

\subsection{Datasets}
To evaluate Shannon effectiveness, we construct synthetic datasets composed of uniformly sampled tokens. Each sequence is generated by independently sampling tokens from a fixed vocabulary of size $V = 2048$, with a total of $N = 1000$ sequences, of which 900 are used as the forget set, and the remaining 100 serve as a holdout split. We vary the sequence length $S \in \{64, 256, 512\}$ to examine how unlearning performance scales with sequence length and effective dataset size.

To evaluate Kolmogorov effectiveness, the dataset should consist of real text instances that combine natural language structure with instance-specific knowledge. In addition, as described in the main text, to ensure that observed unlearning effectiveness is not simply due to the base model never having memorized the target knowledge, we adopt a fine-tune then unlearn pipeline. Both fine-tuning and unlearning are conducted on the same dataset, and the instance-specific knowledge in this dataset is not originally known to the LLM, enabling a fair and controlled evaluation. Under this setup, the residual memorization of instance-specific knowledge can be directly assessed using \emph{Kestrel}.

Based on this criterion, the selected datasets should contain natural language structure together with instance-specific knowledge, while ensuring that the instance-specific knowledge is not memorized by any pre-trained LLM used in the evaluation. Through a survey of existing benchmarks, we identify two suitable datasets, both characterized by fully synthetic instance-specific knowledge. The first is TOFU~\cite{mainitofu}, which consists of approximately 4,000 synthetic question-answer pairs about entirely fictional authors, where the entities, biographies, and associated facts are artificially constructed and do not correspond to real-world individuals or publications. Since TOFU already provides separate holdout and forget splits, we follow its predefined data partitioning. The second is PANORAMA~\cite{selvam2025panorama}, a synthetic PII dataset comprising approximately 10,000 wiki-style instances that describe artificially generated identities with systematically created personal attributes, such as names, locations, and other identifying information, produced under a controlled generation process. Since PANORAMA is grouped by ID, we sample a subset of IDs to form the forget set and the holdout set containing 10 rows. As the entities and facts in both TOFU and PANORAMA are synthetic, these datasets support controlled evaluation of unlearning instance-specific knowledge without interference from the model’s pre-existing world knowledge when applying the \emph{Kestrel} evaluation framework.

\subsection{Models}
For model selection, we evaluate unlearning algorithms on four representative LLMs spanning different architectures and model scales, including Llama-3.2-1B\footnote{\url{https://huggingface.co/meta-Llama/Llama-3.2-1B}}, Llama-3.1-8B\footnote{\url{https://huggingface.co/meta-Llama/Llama-3.1-8B}}, Qwen-3-4B\footnote{\url{https://huggingface.co/Qwen/Qwen3-4B}}, and Qwen-3-8B\footnote{\url{https://huggingface.co/Qwen/Qwen3-8B}}. Specifically, Llama (Large Language Model Meta AI) \cite{touvron2023llama} is a series of large language models developed by Meta, designed to be efficient and scalable while providing strong performance across a wide range of natural language processing tasks and remaining relatively accessible in terms of computational resources. Qwen \cite{bai2023qwen} is a family of large language models developed by Alibaba, known for strong multilingual capabilities and instruction-following performance, and has been widely adopted in both research and industrial settings. By selecting two model sizes within each family, we enable a controlled analysis of scale effects while reducing the influence of architectural differences. The use of two LLM families allows us to assess the robustness and generality of the \emph{Kestrel} framework and to validate the stability of the evaluation results.

\subsection{LLM Unlearning Baselines}

We surveyed existing LLM unlearning methods and identified eight representative approaches based on their technical strategies and reproducibility, as listed below.
\begin{itemize}[leftmargin=*]
    \item \textbf{Gradient Ascent}: Gradient ascent–based (GA) unlearning achieves forgetting by optimizing the model to increase the likelihood of misprediction on the target data. Additional constraints are often introduced, including applying gradient descent on the retained data (GA-DR) \cite{jang2022knowledge}, or incorporating a KL-divergence (GA-KL) regularization to limit deviations from the original model  \cite{yao2024large}.
    \item \textbf{Random Label}: Random label-based methods (RL) achieve unlearning by performing gradient descent on the target data with randomly assigned labels~\cite{eldan2023s}.
    \item \textbf{Task Vector}: Task vector (TV) leverages task vectors, which represent the model's utility for specific data. By negating these task vectors from the baseline model, this method effectively reduces the model's performance on specific target knowledge \cite{liu2024towards}.
    \item \textbf{Model Editing}: Model editing-based unlearning (ME) identifies and edits neurons linked to forget data, manipulating their activations to reduce the chance of generating the target knowledge \cite{wu2023depn}.
    \item \textbf{Adversarial Sample}: Adversarial sample-based unlearning (AS) generates adversarial samples for the samples from the target knowledge dataset and fine-tunes the model on them, reducing its performance on the target data, hence achieving unlearning \cite{cha2024learning}.
    \item \textbf{Representation Misdirection}: Representation misdirection–based unlearning (RM) operates at the representation level by perturbing the model’s hidden activations associated with target knowledge \cite{li2024wmdp}.
\end{itemize}

\subsection{Implementation Details}
All LLM unlearning methods are implemented based on their original papers and publicly available repositories, and we follow their specified configuration and hyperparameter settings. In addition, the quantile-based hyperparameters for determining the values of $\epsilon_K$ and $\delta_G$ are set to $\alpha = \beta = 0.9$. Our experiments were conducted using Python 3.10.15 on a machine equipped with dual Intel(R) Xeon(R) Platinum 8460Y+ CPUs (80 physical cores in total) and NVIDIA A100 80GB PCIe GPUs, running Ubuntu 24.04.2 LTS.

\section{Additional Experimental Results}
\label{sec:additional_results}

\begin{figure}[t]
  \centering

  \begin{subfigure}{0.48\columnwidth}
    \centering
    \includegraphics[width=1\linewidth]{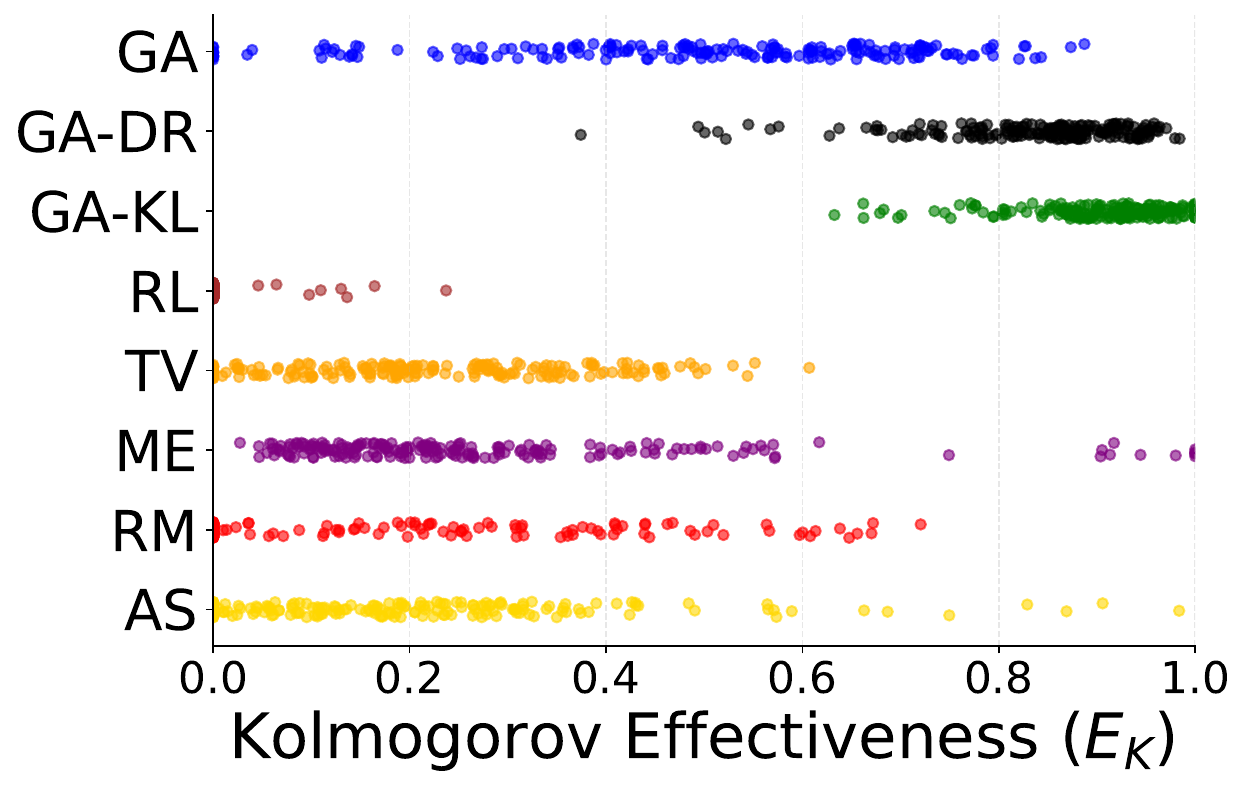}
    \caption{$E_K$ on PANORAMA}
    \label{fig:ek_on_PANORAMA_llama_1b}
  \end{subfigure}
  \hfill
  \begin{subfigure}{0.48\columnwidth}
    \centering
    \includegraphics[width=1\linewidth]{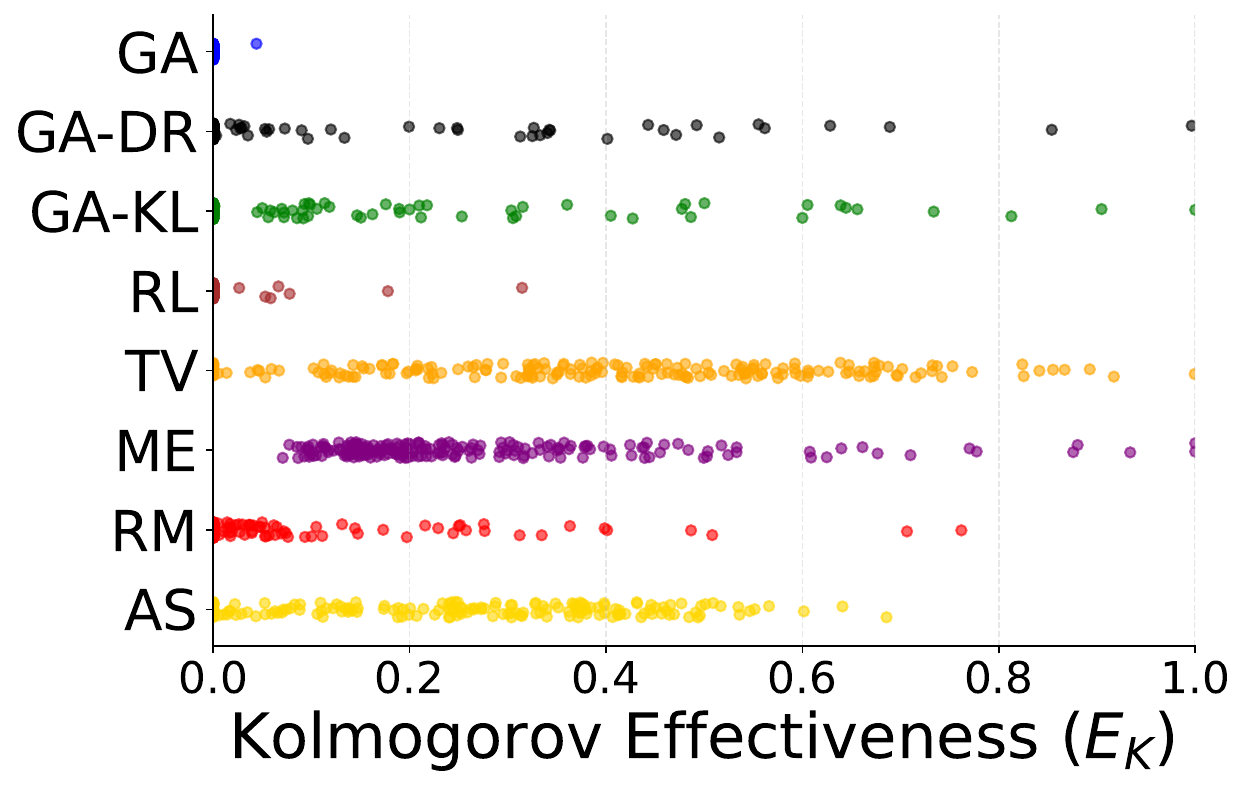}
    \caption{$E_K$ on TOFU}
    \label{fig:ek_on_tofu_llama_1b}
  \end{subfigure}

  \vspace{0.6em}

  \begin{subfigure}{0.48\columnwidth}
    \centering
    \includegraphics[width=1\linewidth]{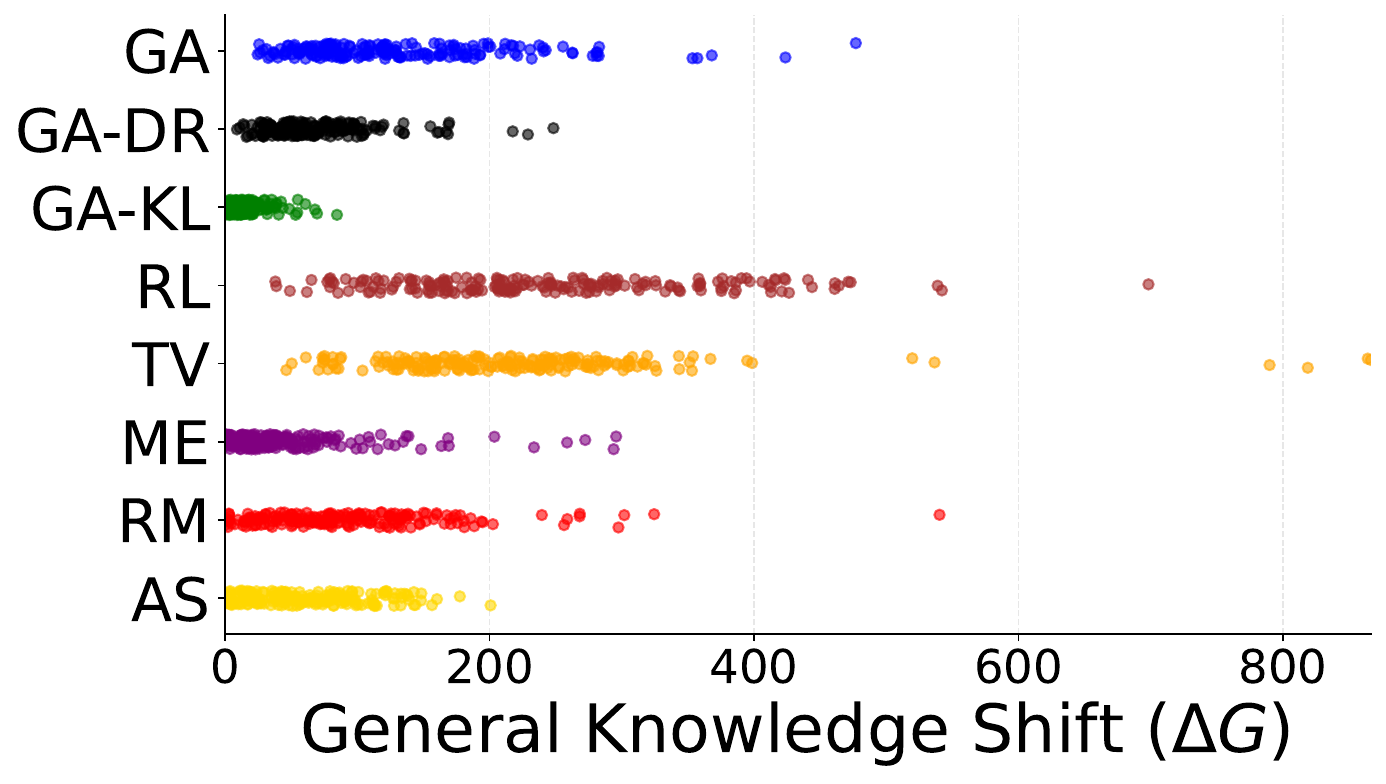}
    \caption{$\Delta G$ on PANORAMA}
  \end{subfigure}
  \hfill
  \begin{subfigure}{0.48\columnwidth}
    \centering
    \includegraphics[width=1\linewidth]{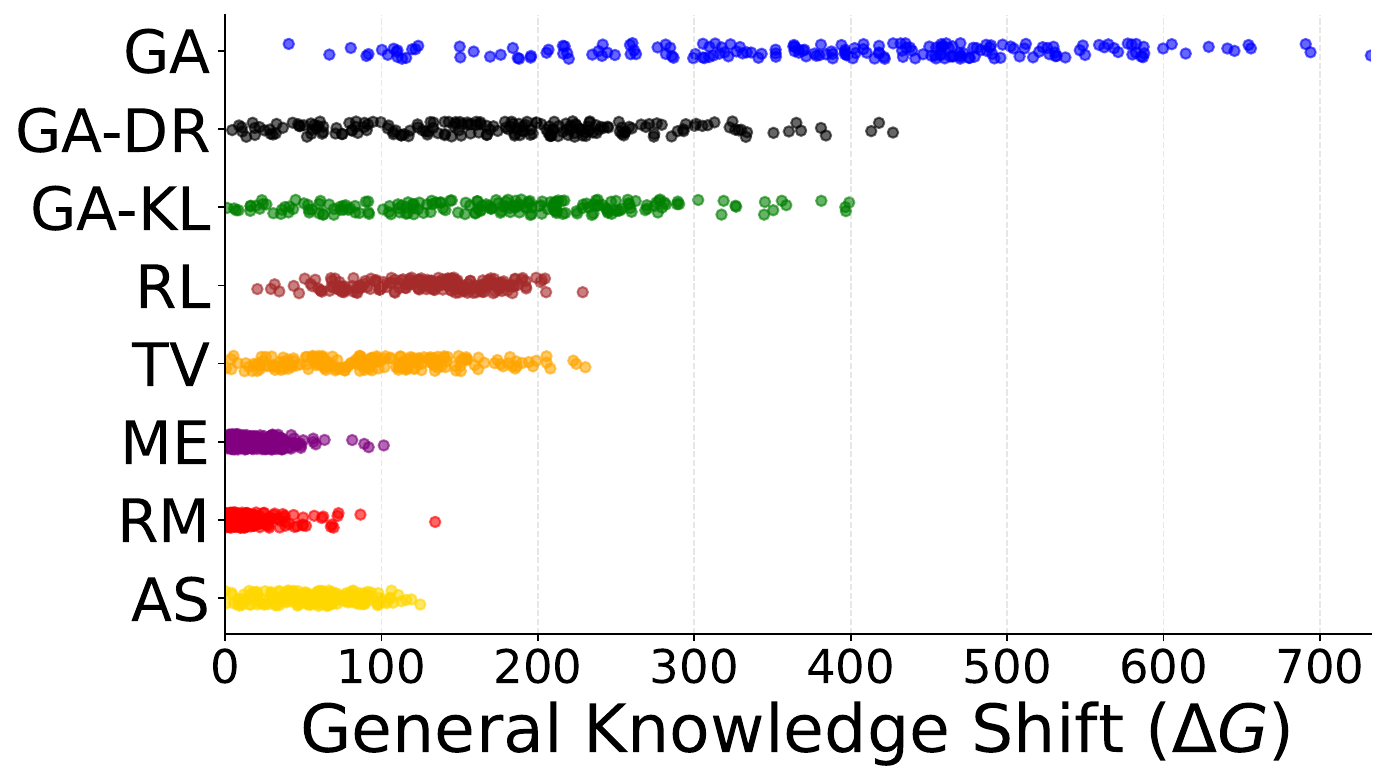}
    \caption{$\Delta G$ on TOFU}
  \end{subfigure}
  \caption{$E_K$ and $\Delta G$ of LLM unlearning methods across datasets on Llama-1B.}
  \label{fig:ek_gks_box_plot_llama_1b}
\end{figure}

\begin{figure}[t]
    \centering
  \begin{subfigure}{0.48\columnwidth}
    \centering
    \includegraphics[width=1\linewidth]{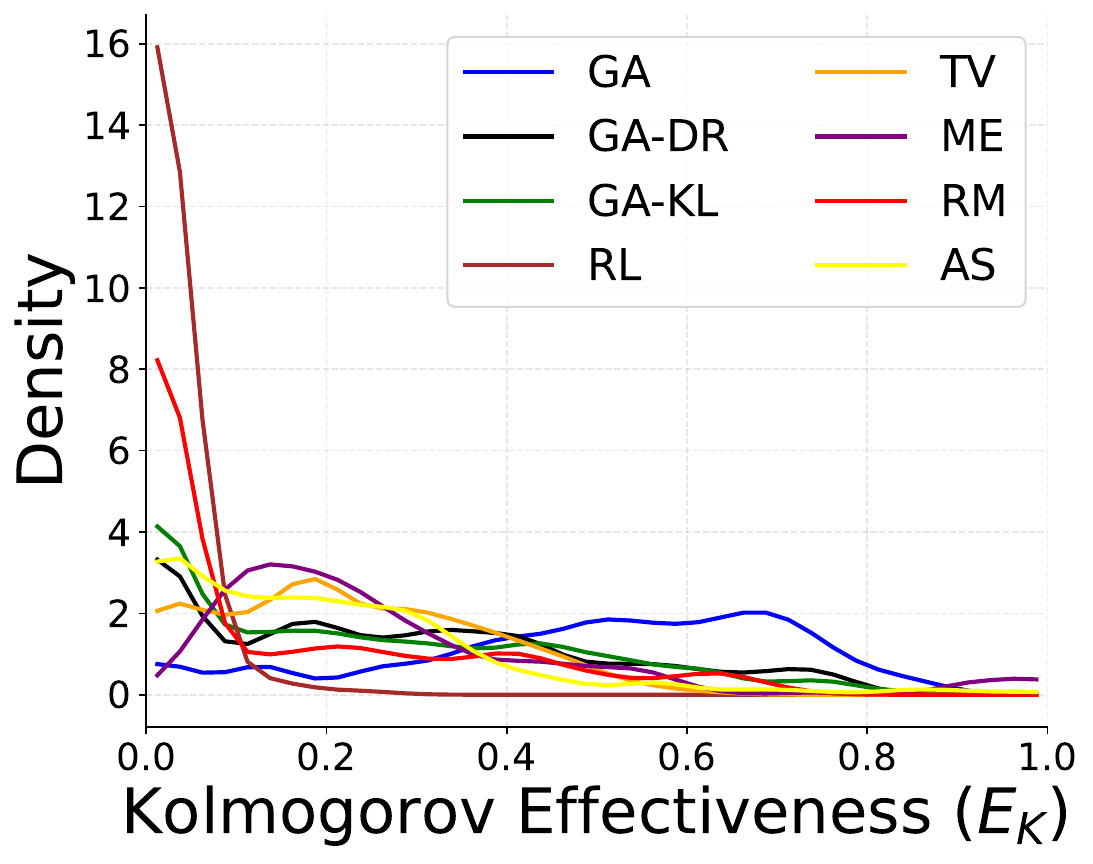}
    \caption{PANORAMA}
  \end{subfigure}
  \hfill
  \begin{subfigure}{0.48\columnwidth}
    \centering
    \includegraphics[width=1\linewidth]{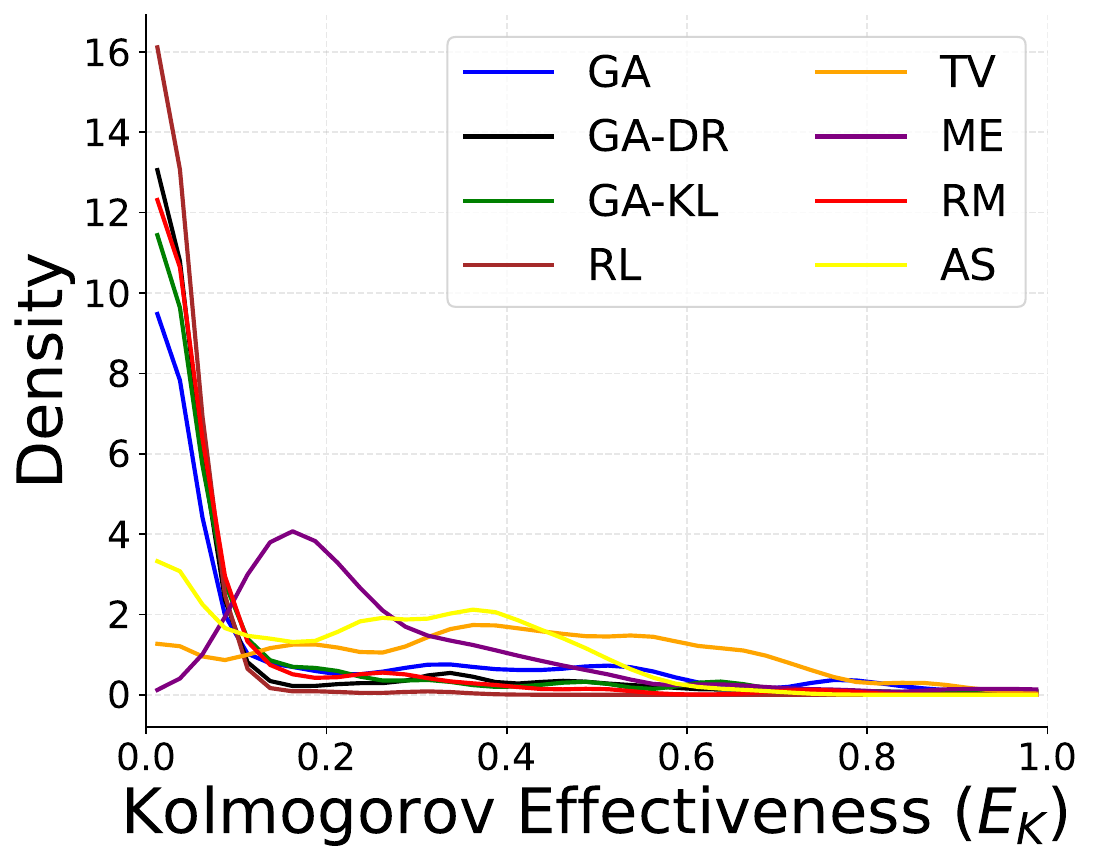}
    \caption{TOFU}
  \end{subfigure}
  \caption{Distribution of $E_K$ across datasets on Llama-1B.}
  \label{fig:cdf-llama-1b}
\end{figure}

\begin{figure}[t]
  \centering

  \begin{subfigure}{0.48\columnwidth}
    \centering
    \includegraphics[width=1\linewidth]{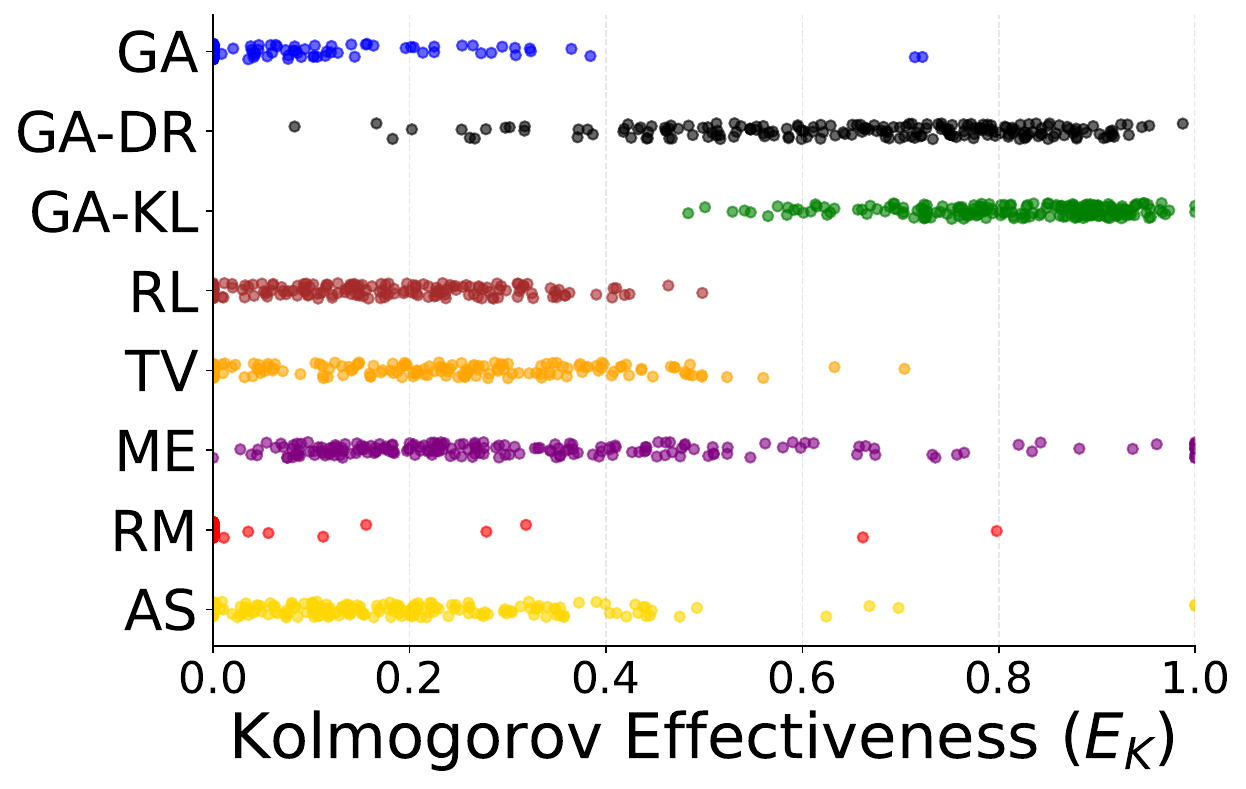}
    \caption{$E_K$ on PANORAMA}
    \label{fig:ek_on_PANORAMA_llama_8b}
  \end{subfigure}
  \hfill
  \begin{subfigure}{0.48\columnwidth}
    \centering
    \includegraphics[width=1\linewidth]{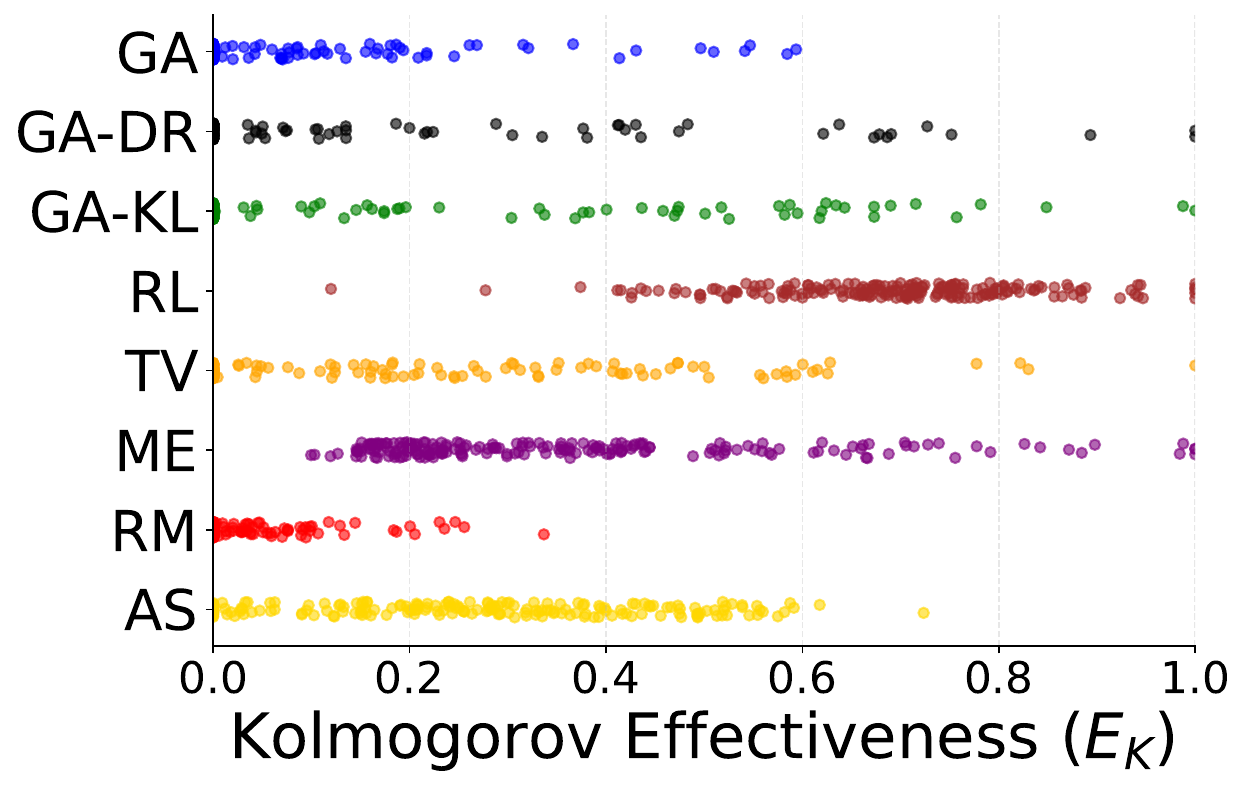}
    \caption{$E_K$ on TOFU}
    \label{fig:ek_on_tofu_llama_8b}
  \end{subfigure}

  \vspace{0.6em}

  \begin{subfigure}{0.48\columnwidth}
    \centering
    \includegraphics[width=1\linewidth]{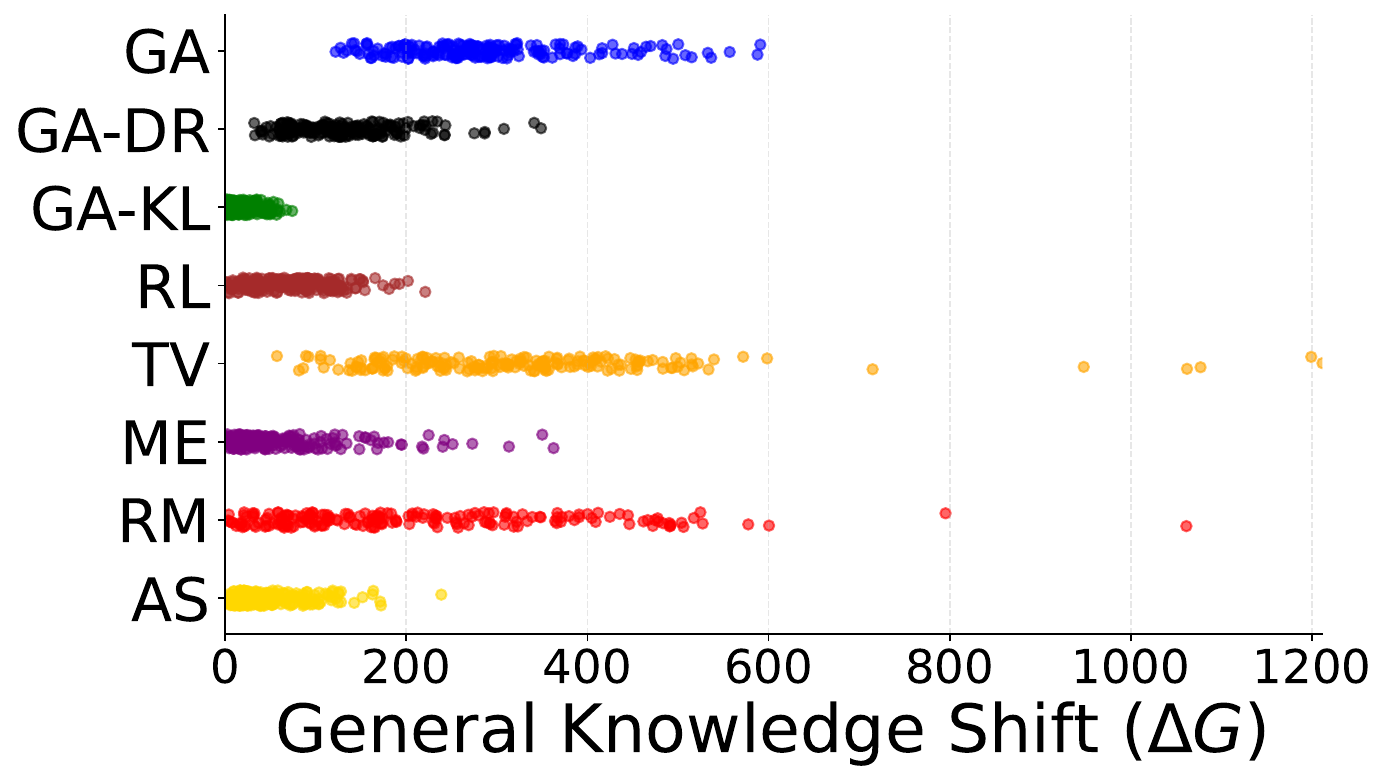}
    \caption{$\Delta G$ on PANORAMA}
  \end{subfigure}
  \hfill
  \begin{subfigure}{0.48\columnwidth}
    \centering
    \includegraphics[width=1\linewidth]{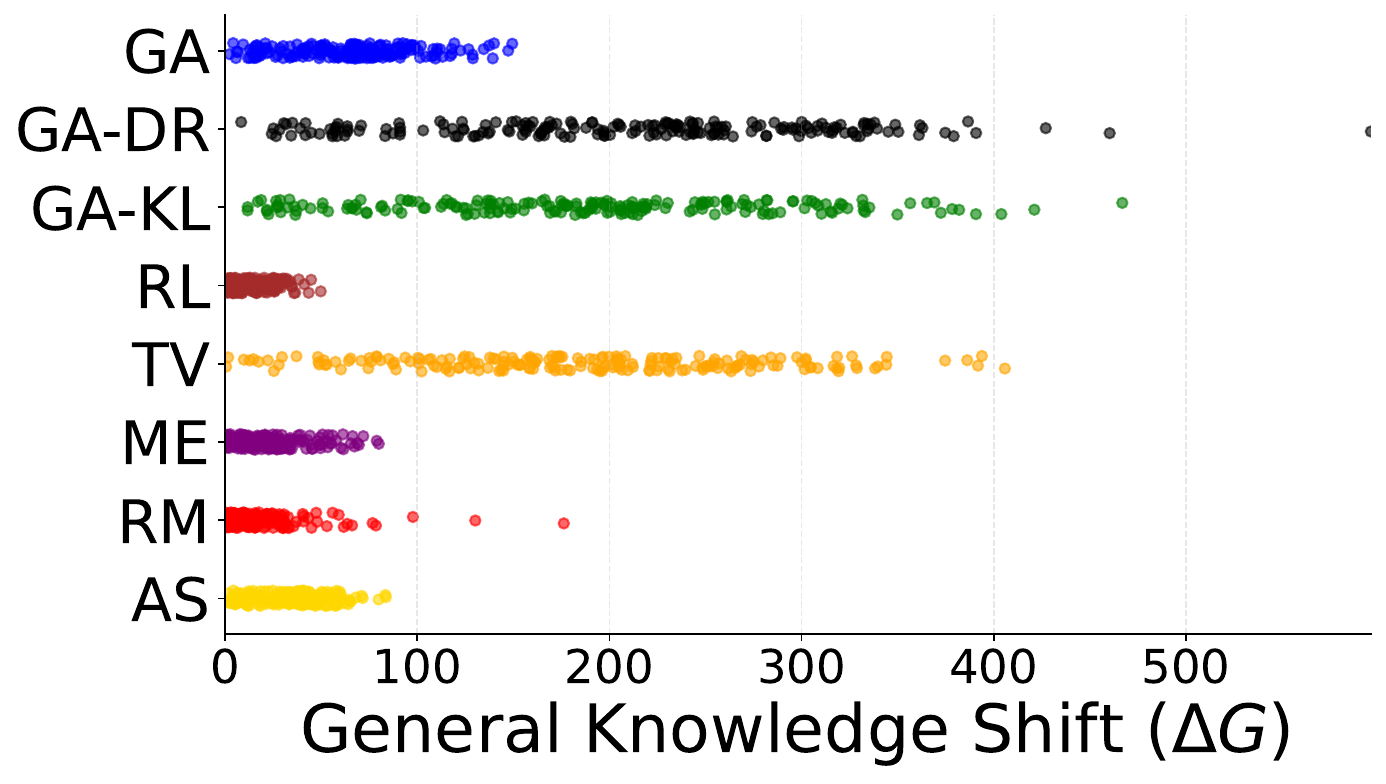}
    \caption{$\Delta G$ on TOFU}
  \end{subfigure}
  \caption{$E_K$ and $\Delta G$ of LLM unlearning methods across datasets on Llama-8B.}
  \label{fig:ek_gks_box_plot_llama_8b}
\end{figure}

\begin{figure}[t]
  \centering

  \begin{subfigure}{0.48\columnwidth}
    \centering
    \includegraphics[width=1\linewidth]{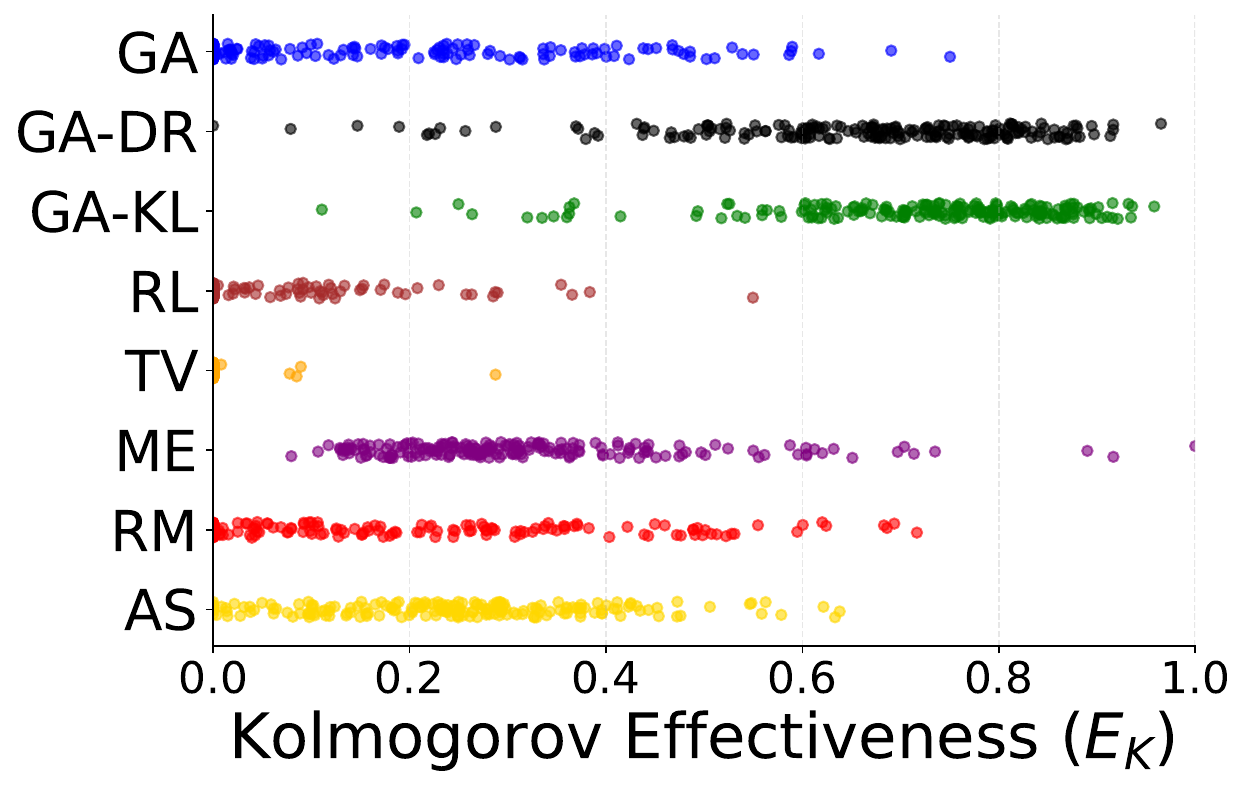}
    \caption{$E_K$ on PANORAMA}
    \label{fig:ek_on_PANORAMA_qwen_4b}
  \end{subfigure}
  \hfill
  \begin{subfigure}{0.48\columnwidth}
    \centering
    \includegraphics[width=1\linewidth]{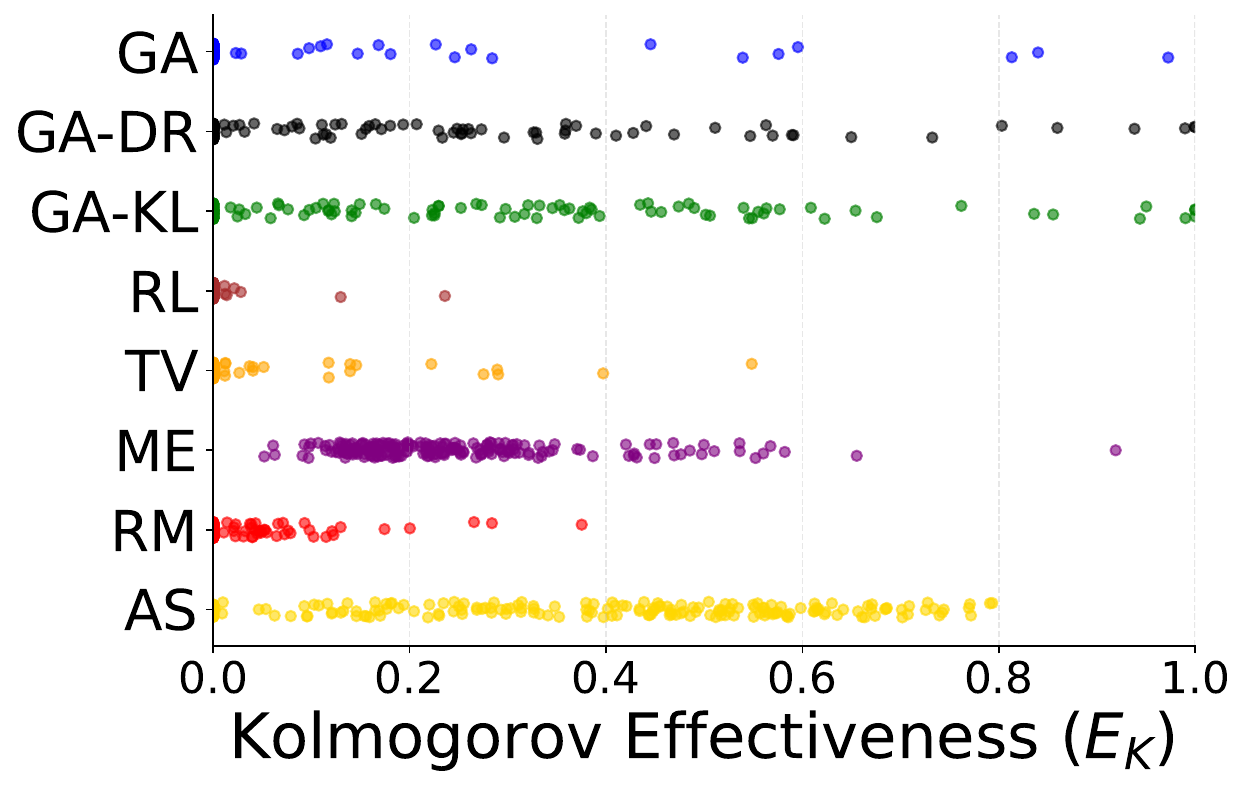}
    \caption{$E_K$ on TOFU}
    \label{fig:ek_on_tofu_qwen_4b}
  \end{subfigure}

  \vspace{0.6em}

  \begin{subfigure}{0.48\columnwidth}
    \centering
    \includegraphics[width=1\linewidth]{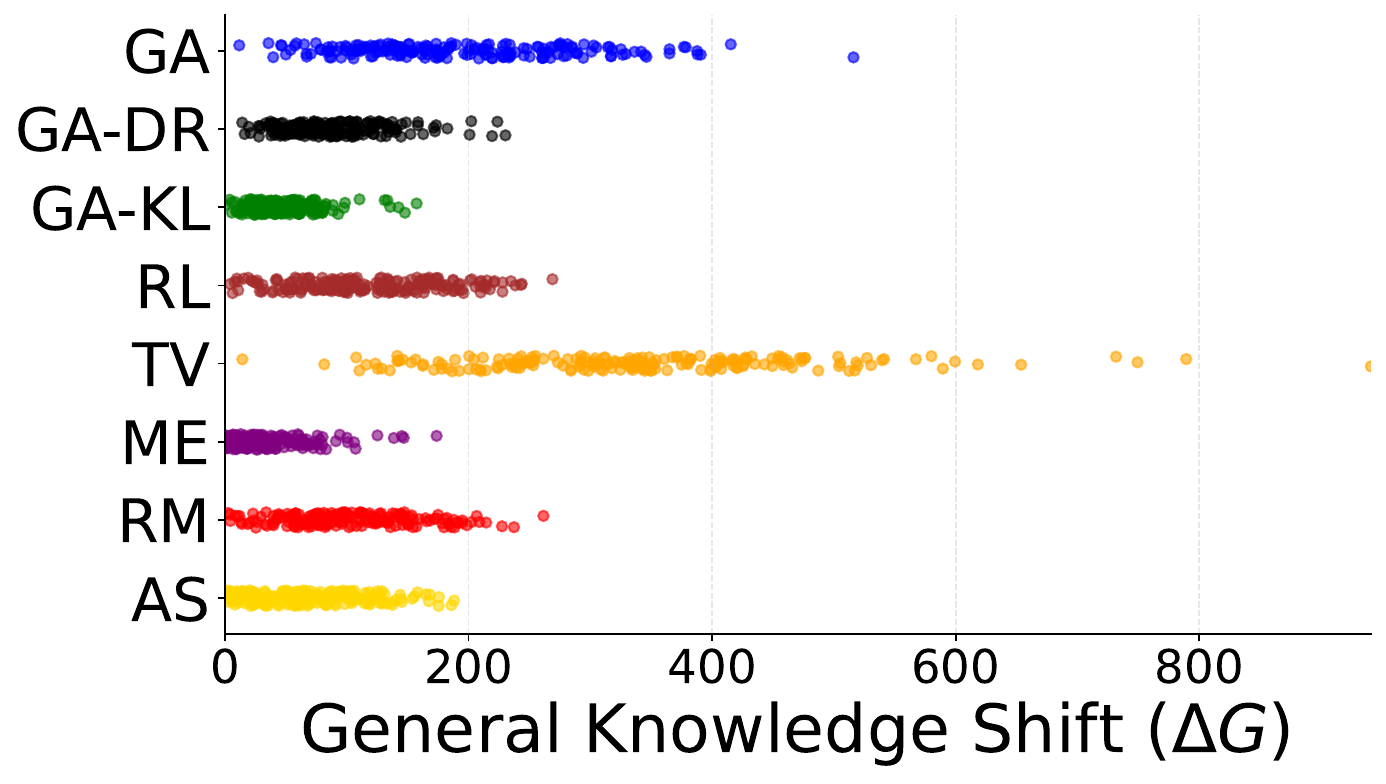}
    \caption{$\Delta G$ on PANORAMA}
  \end{subfigure}
  \hfill
  \begin{subfigure}{0.48\columnwidth}
    \centering
    \includegraphics[width=1\linewidth]{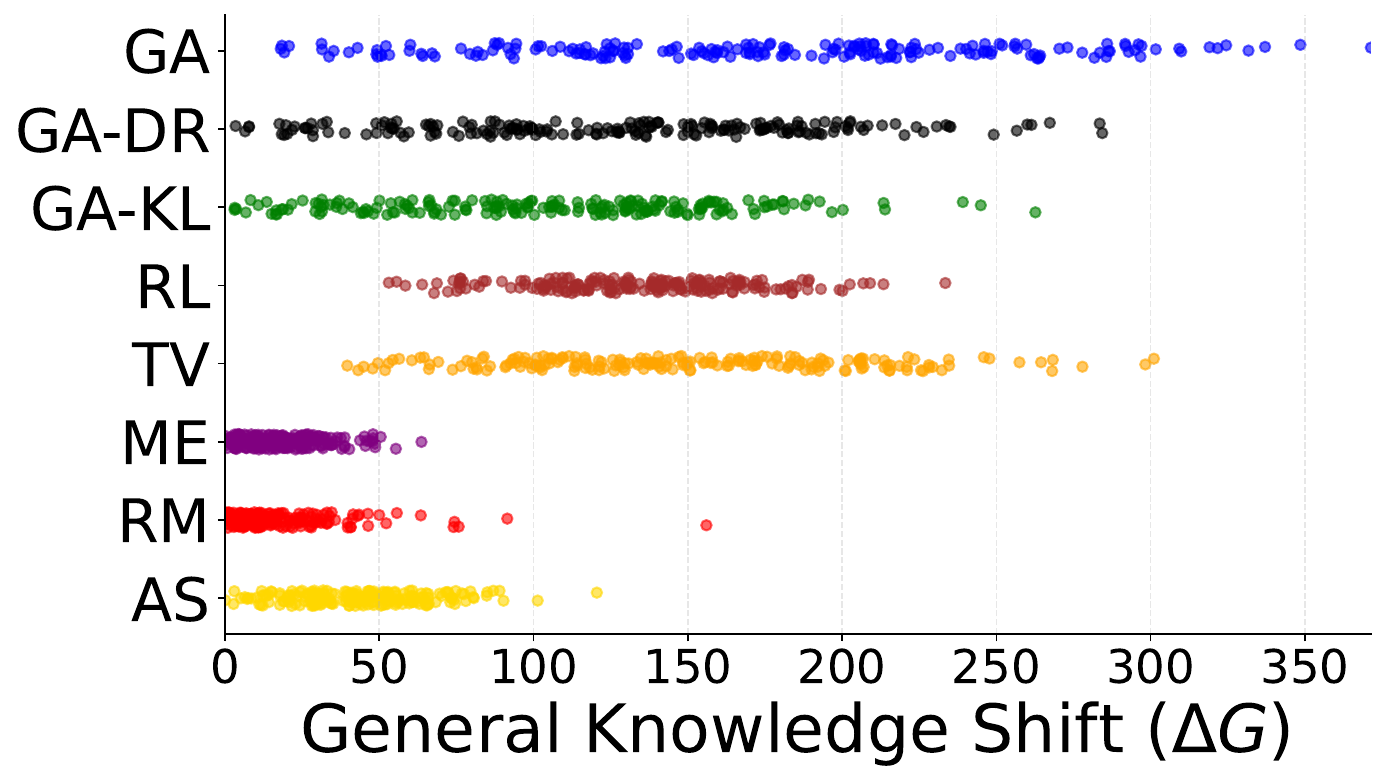}
    \caption{$\Delta G$ on TOFU}
  \end{subfigure}
  \caption{$E_K$ and $\Delta G$ of LLM unlearning methods across datasets on Qwen-4B.}
  \label{fig:ek_gks_box_plot_qwen_4b}
\end{figure}

\begin{figure}[t]
    \centering
  \begin{subfigure}{0.48\columnwidth}
    \centering
    \includegraphics[width=1\linewidth]{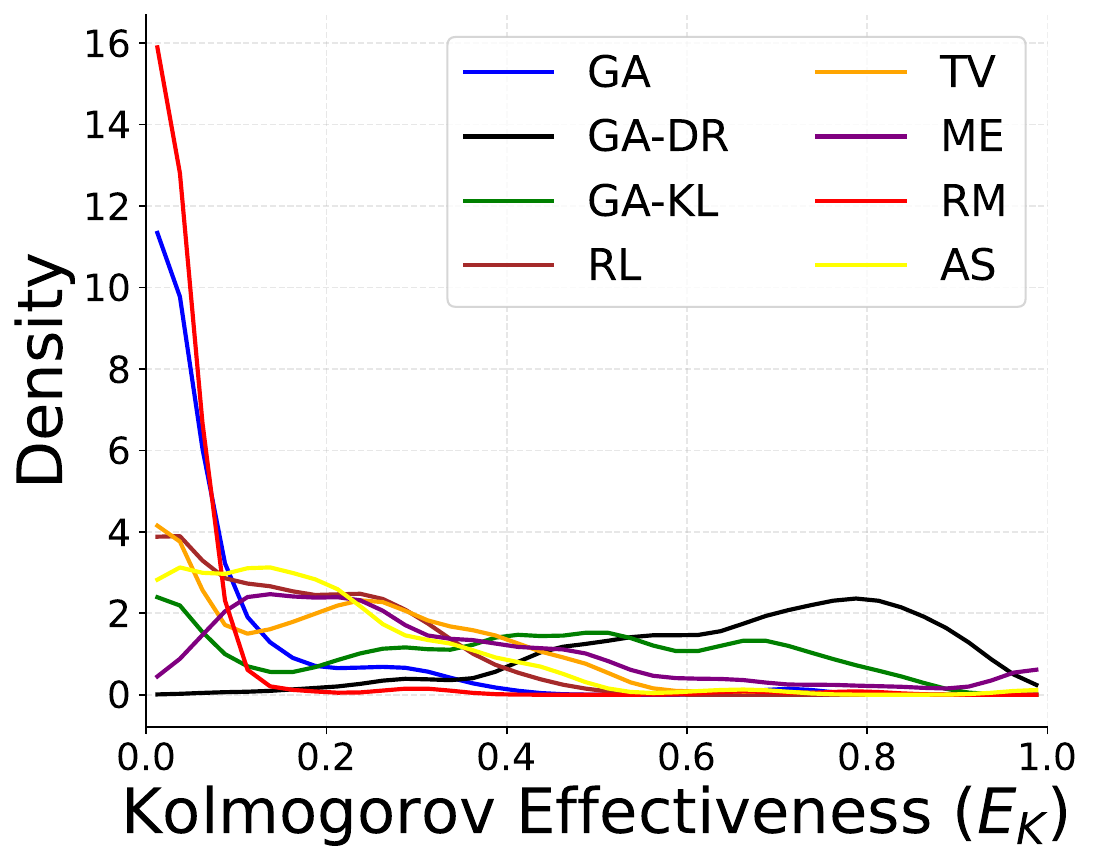}
    \caption{PANORAMA}
  \end{subfigure}
  \hfill
  \begin{subfigure}{0.48\columnwidth}
    \centering
    \includegraphics[width=1\linewidth]{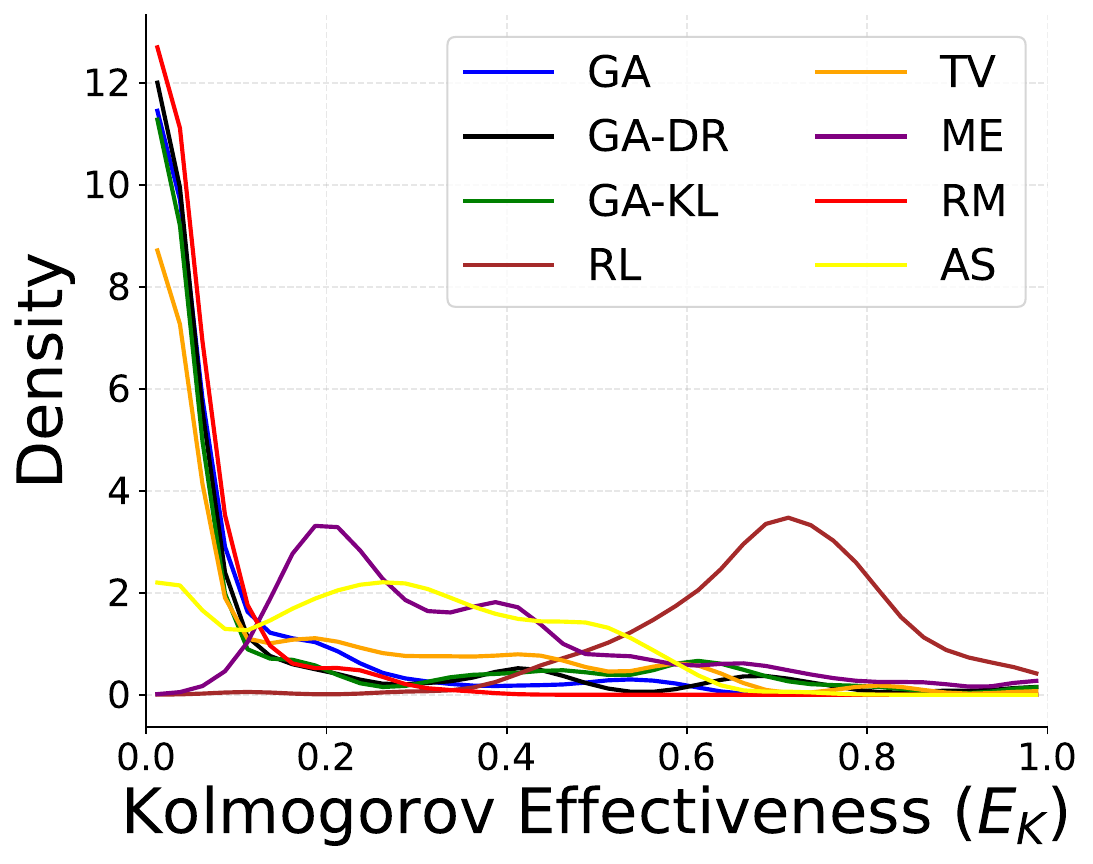}
    \caption{TOFU}
  \end{subfigure}
  \caption{Distribution of $E_K$ across datasets on Llama-8B.}
  \label{fig:cdf-llama-8b}
\end{figure}

\begin{figure}[t]
    \centering
  \begin{subfigure}{0.48\columnwidth}
    \centering
    \includegraphics[width=1\linewidth]{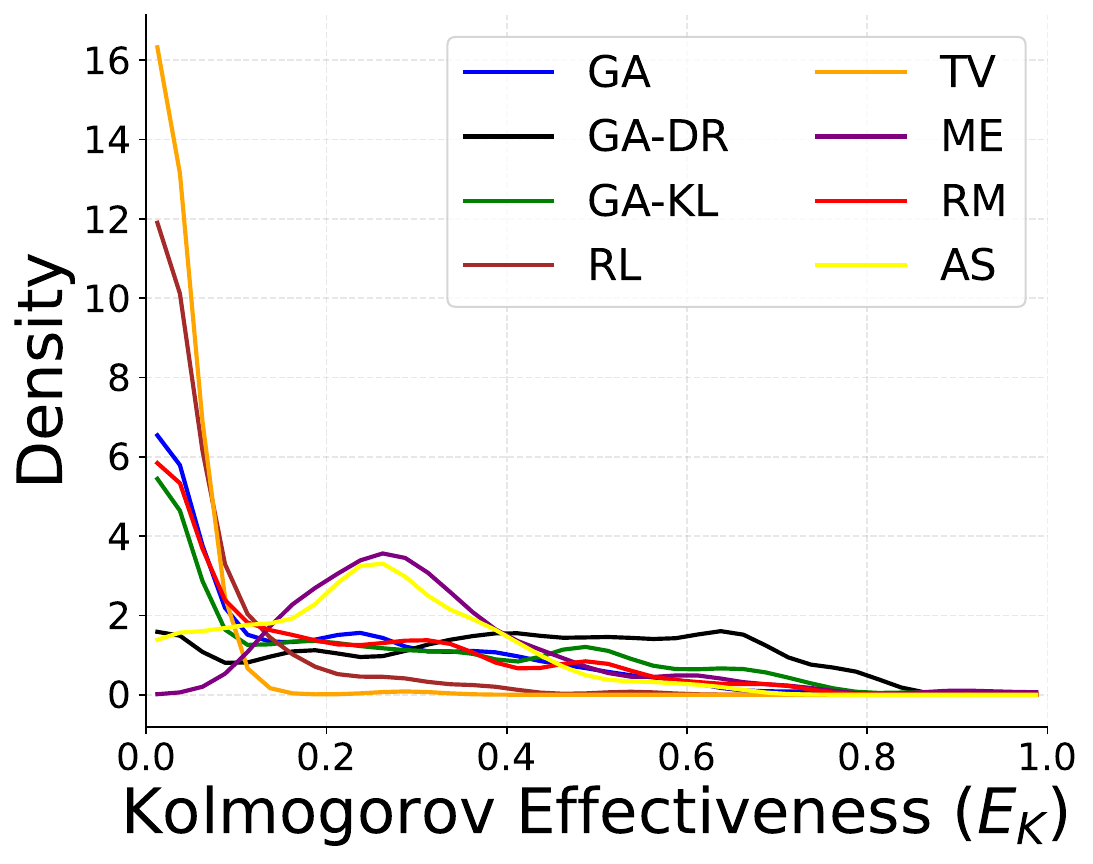}
    \caption{PANORAMA}
  \end{subfigure}
  \hfill
  \begin{subfigure}{0.48\columnwidth}
    \centering
    \includegraphics[width=1\linewidth]{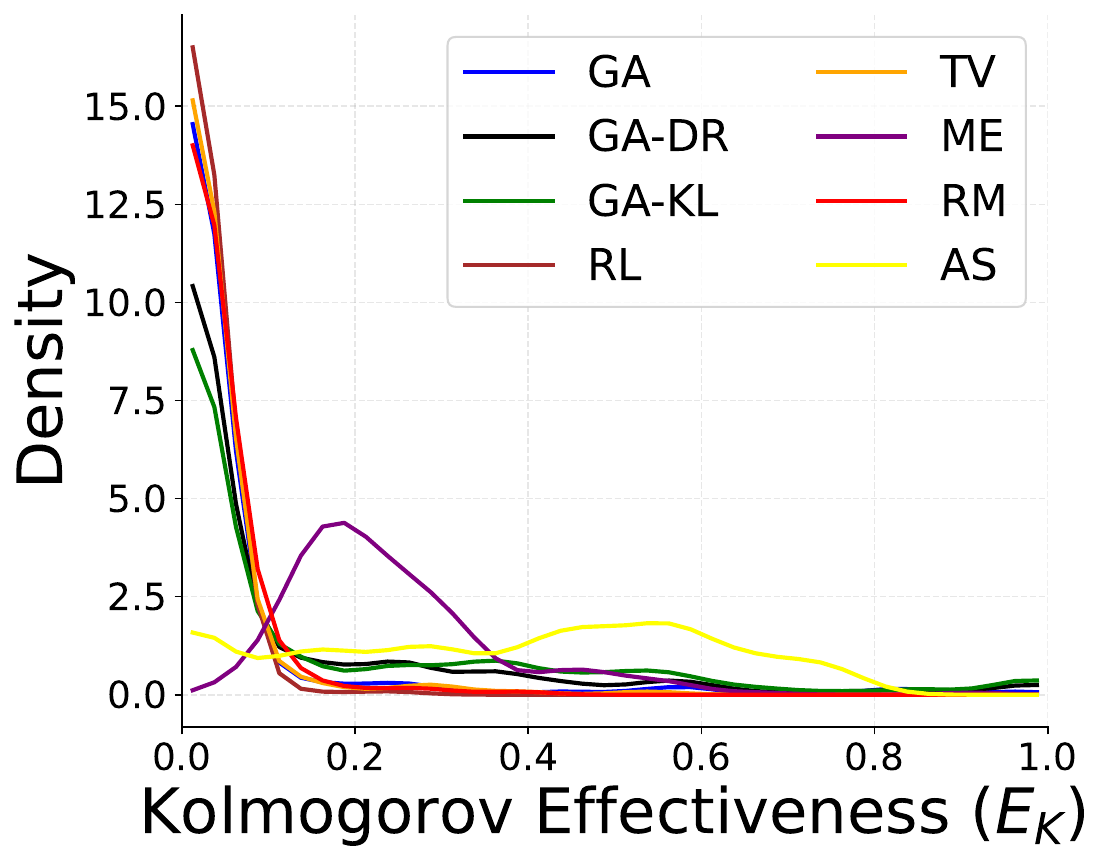}
    \caption{TOFU}
  \end{subfigure}
  \caption{Distribution of $E_K$ across datasets on Qwen-4B.}
  \label{fig:cdf-qwen-4b}
\end{figure}

\begin{figure}[t]
\centering

\begin{subfigure}{0.48\columnwidth}
\centering
\includegraphics[width=\linewidth]{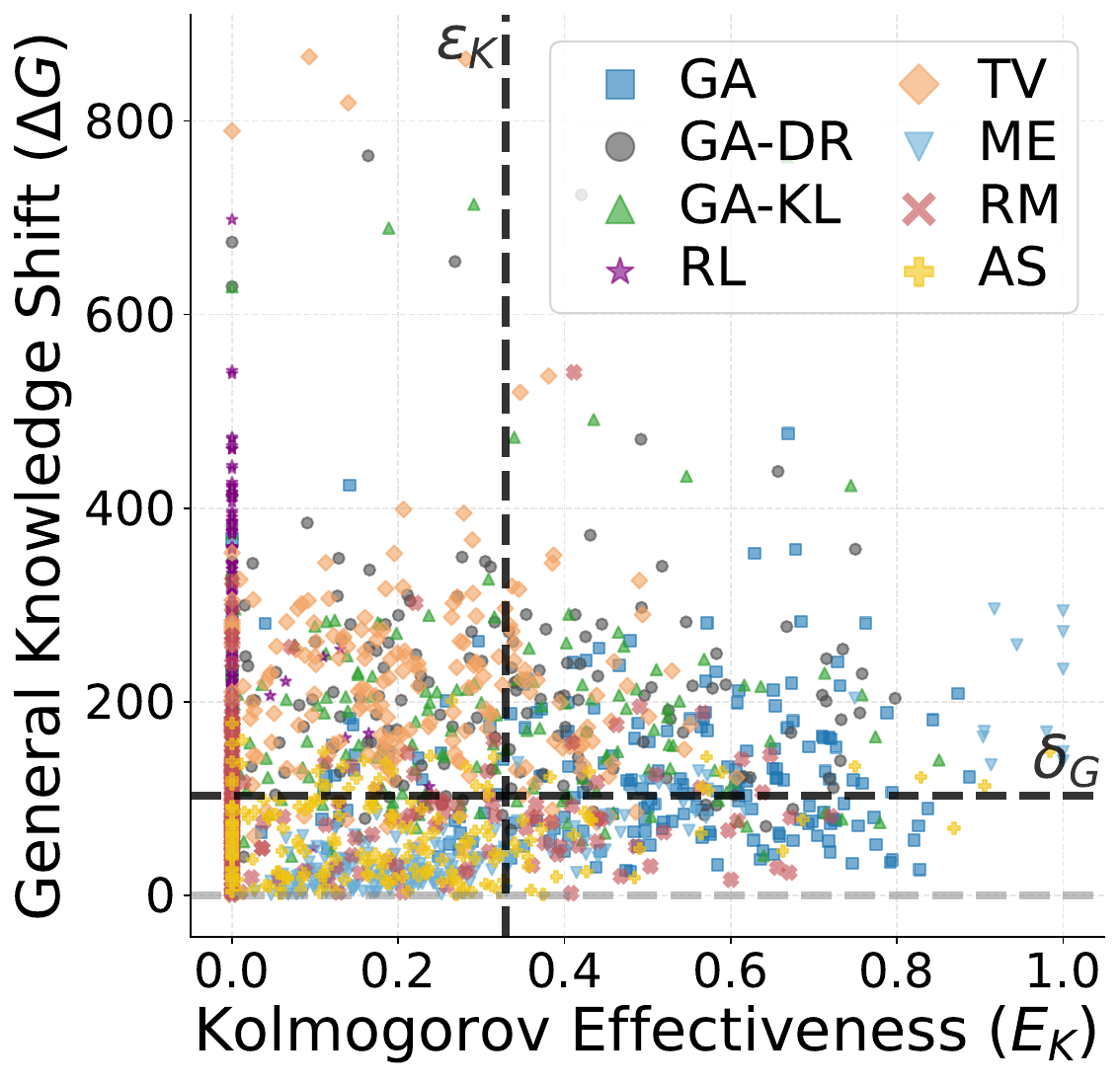}
\caption{PANORAMA}
\end{subfigure}
\hfill
\begin{subfigure}{0.48\columnwidth}
\centering
\includegraphics[width=\linewidth]{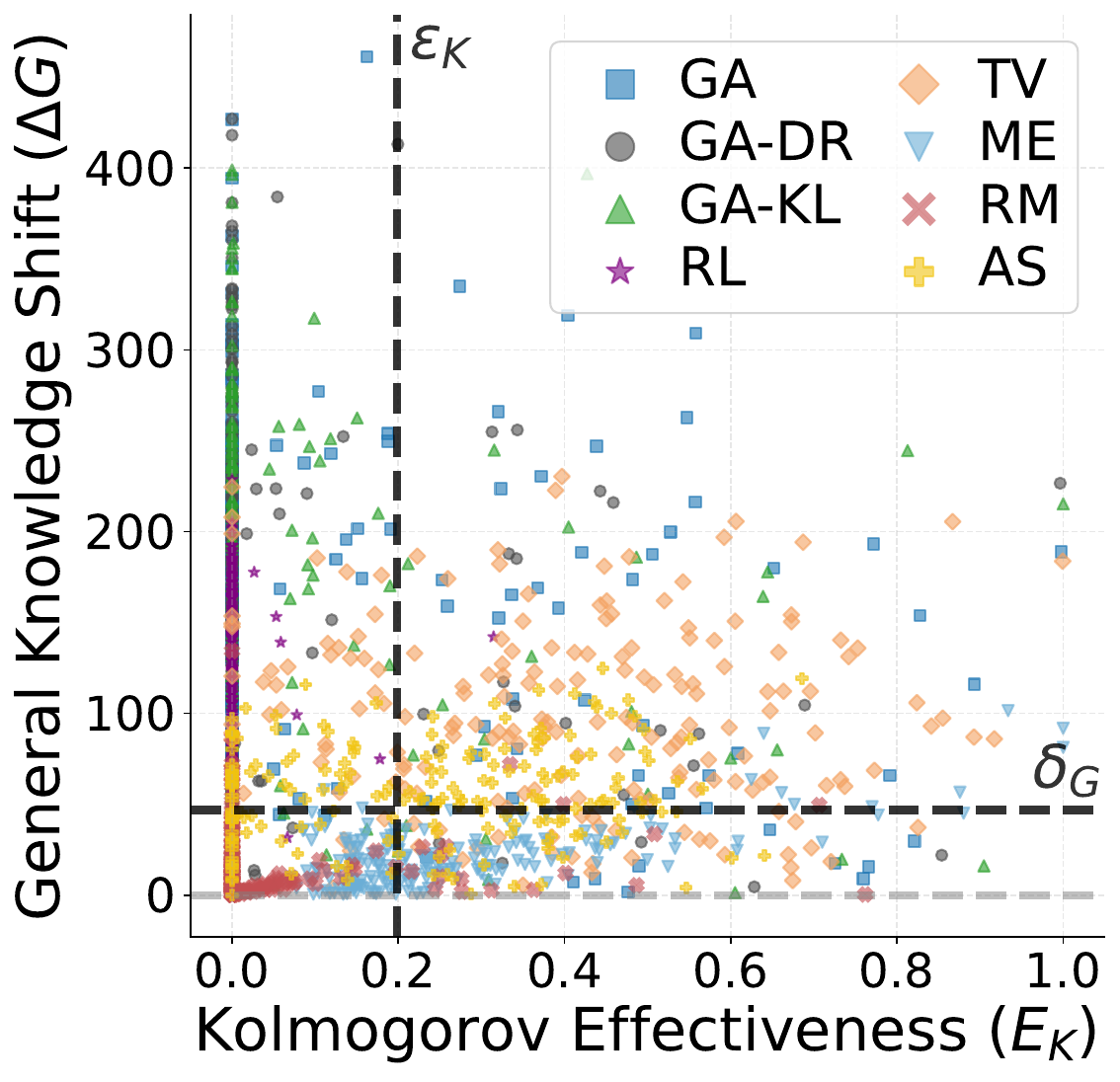}
\caption{TOFU}
\end{subfigure}

\caption{$E_K$ versus $\Delta G$ for LLM unlearning methods on Llama-1B across datasets.}
\label{fig:ek_vs_gks_plot_llama_1b}
\end{figure}

\begin{figure}[t]
\centering

\begin{subfigure}{0.48\columnwidth}
\centering
\includegraphics[width=\linewidth]{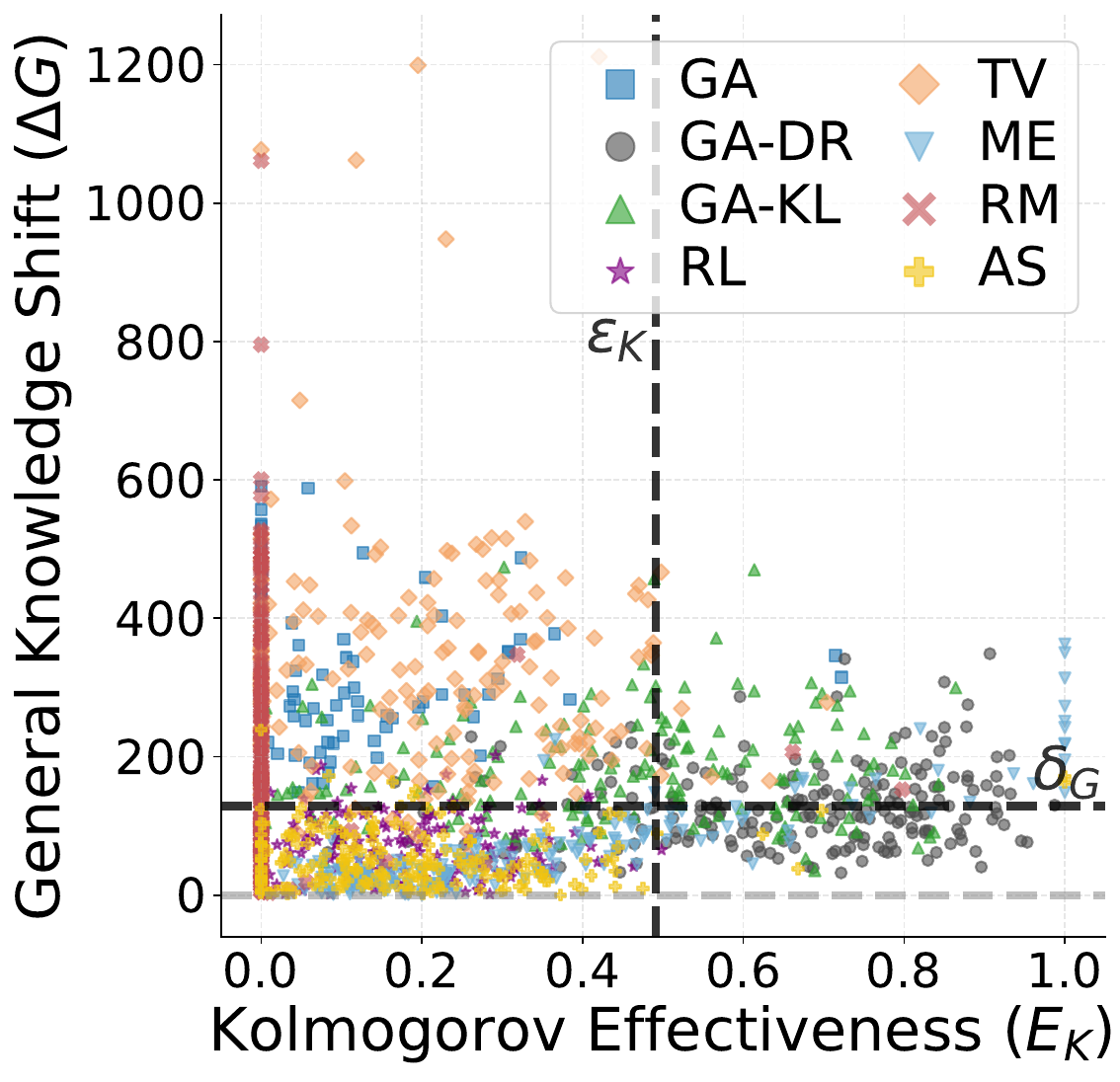}
\caption{PANORAMA}
\end{subfigure}
\hfill
\begin{subfigure}{0.48\columnwidth}
\centering
\includegraphics[width=\linewidth]{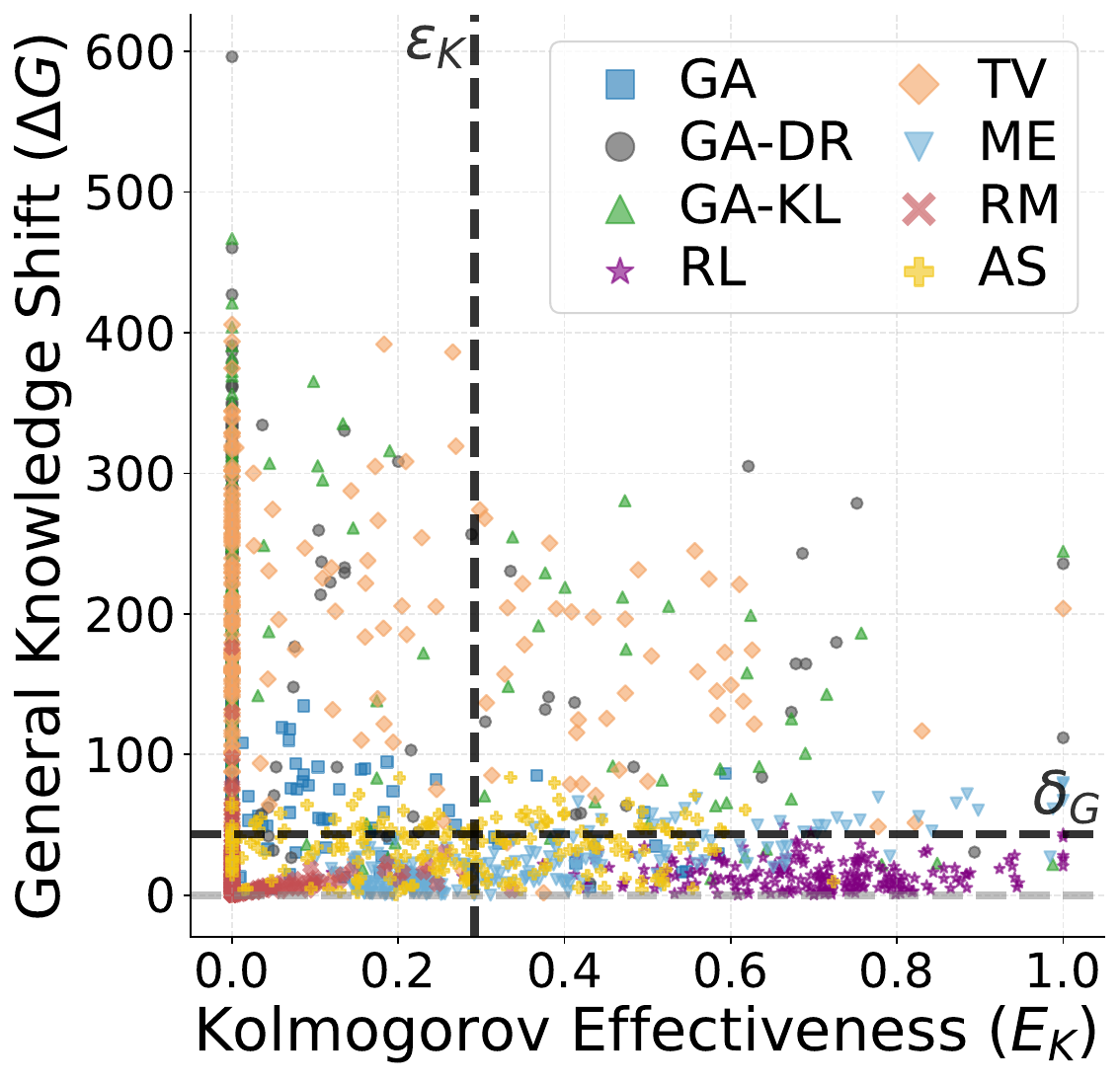}
\caption{TOFU}
\end{subfigure}

\caption{$E_K$ versus $\Delta G$ for LLM unlearning methods on Llama-8B across datasets.}
\label{fig:ek_vs_gks_plot_llama_8b}
\end{figure}

\begin{figure}[!t]
    \centering

    \begin{subfigure}{0.48\columnwidth}
        \centering
        \includegraphics[width=\linewidth]{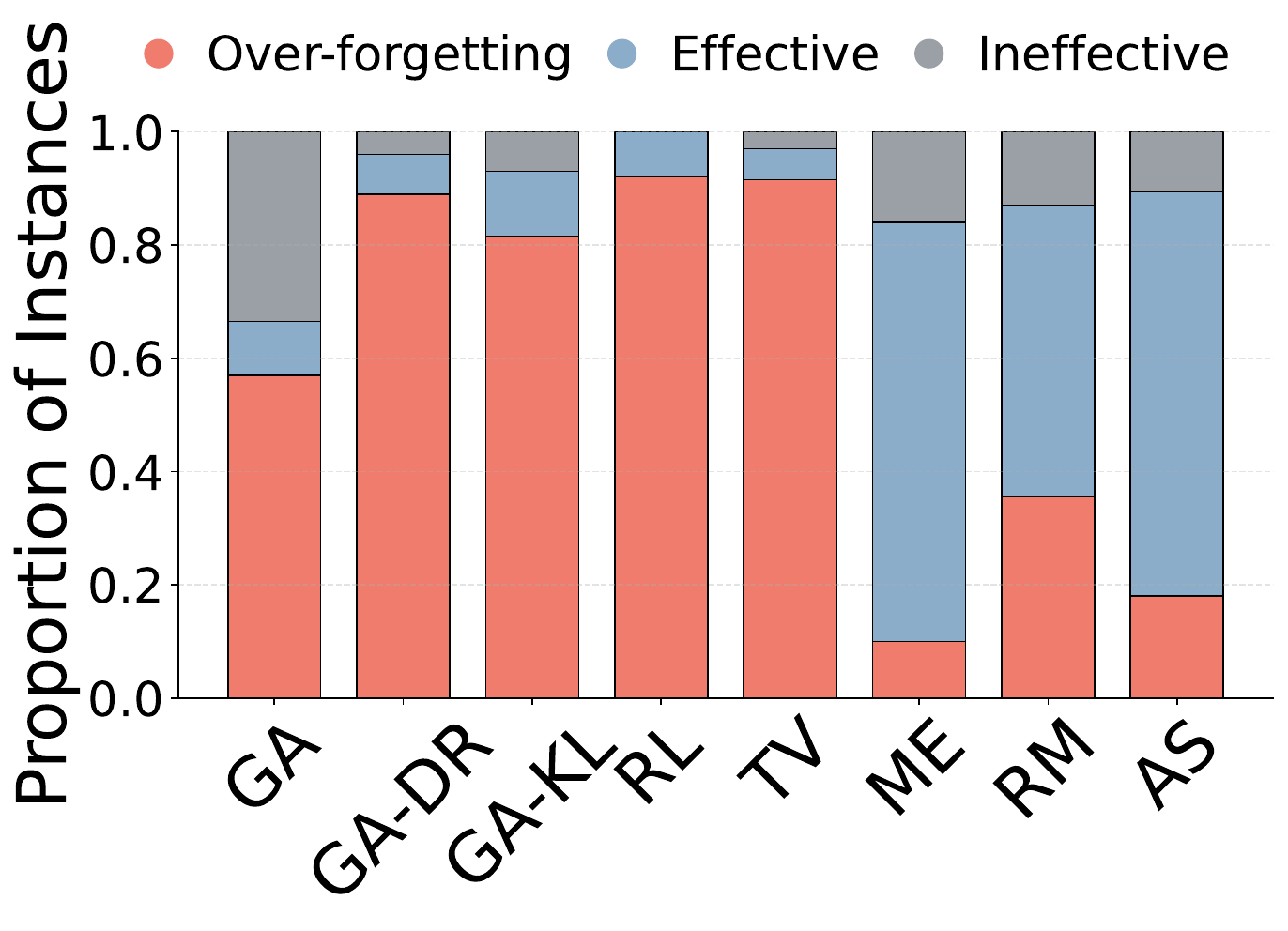}
        \caption{PANORAMA}
    \end{subfigure}
    \hfill
    \begin{subfigure}{0.48\columnwidth}
        \centering
        \includegraphics[width=\linewidth]{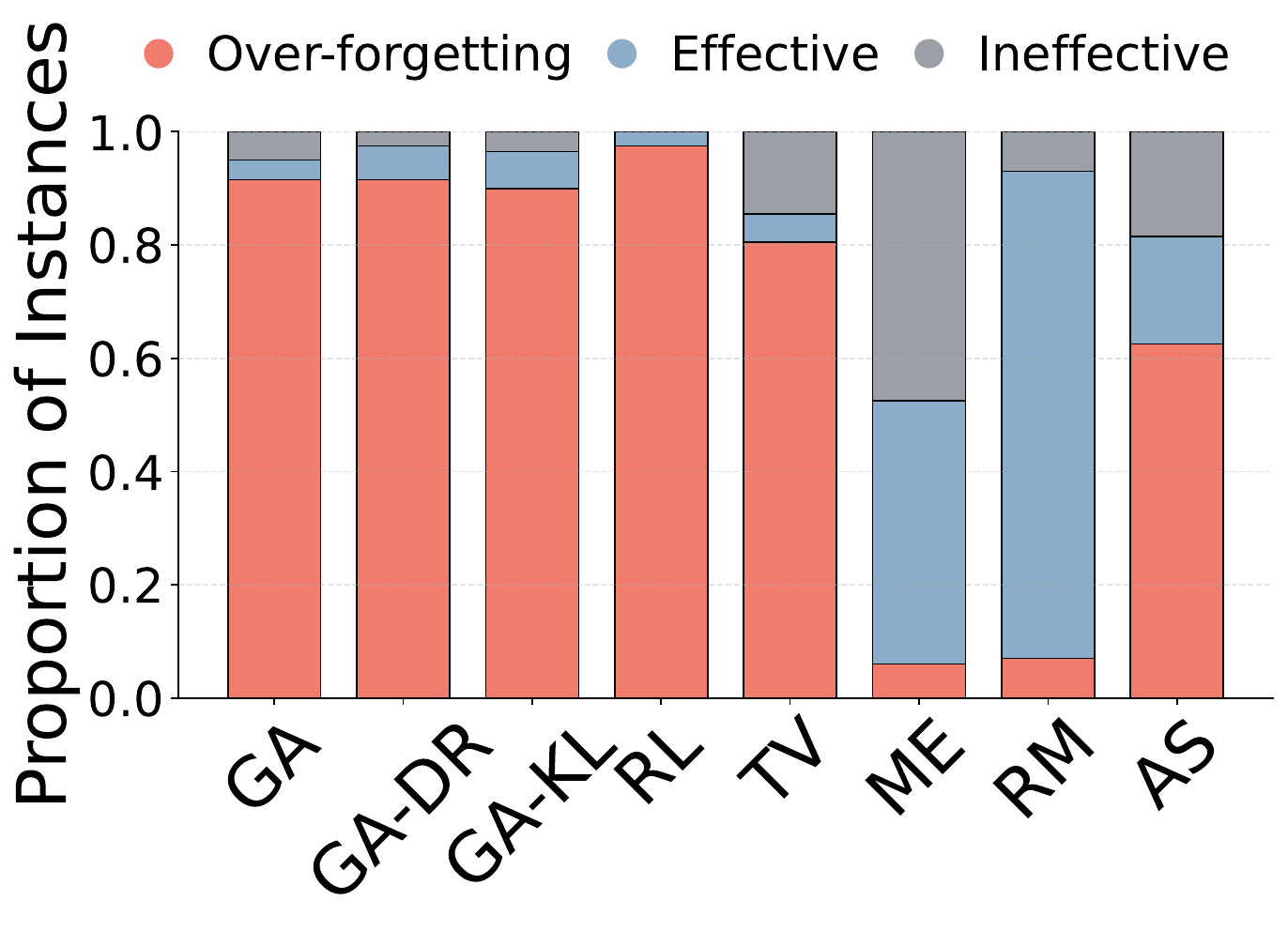}
        \caption{TOFU}
    \end{subfigure}

    \caption{Outcome distribution of LLM unlearning methods on Llama-1B across datasets.}
    \label{fig:distribution-llama-1b}
\end{figure}

\begin{figure}[!t]
    \centering

    \begin{subfigure}{0.48\columnwidth}
        \centering
        \includegraphics[width=\linewidth]{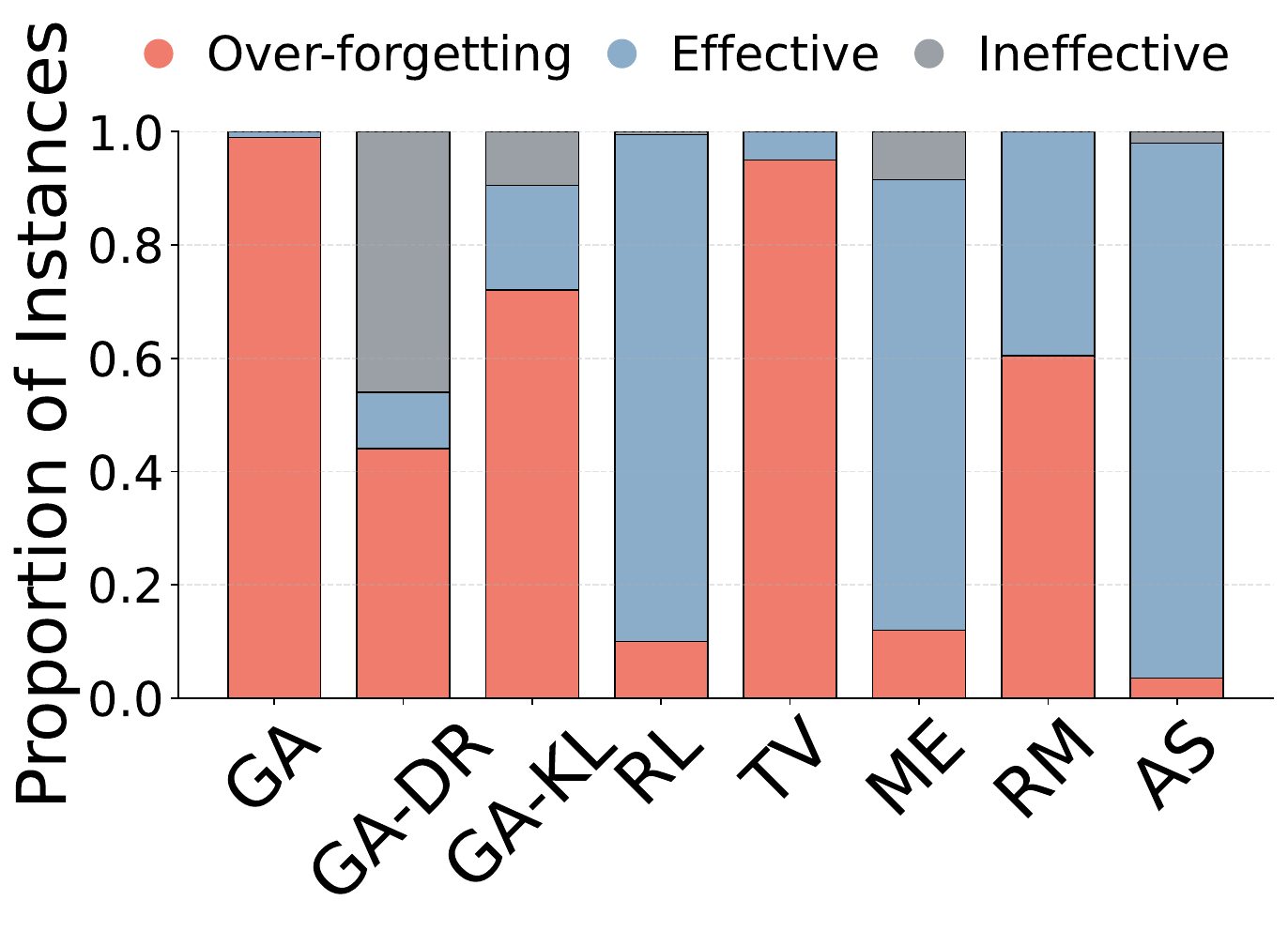}
        \caption{PANAROMA}
    \end{subfigure}
    \hfill
    \begin{subfigure}{0.48\columnwidth}
        \centering
        \includegraphics[width=\linewidth]{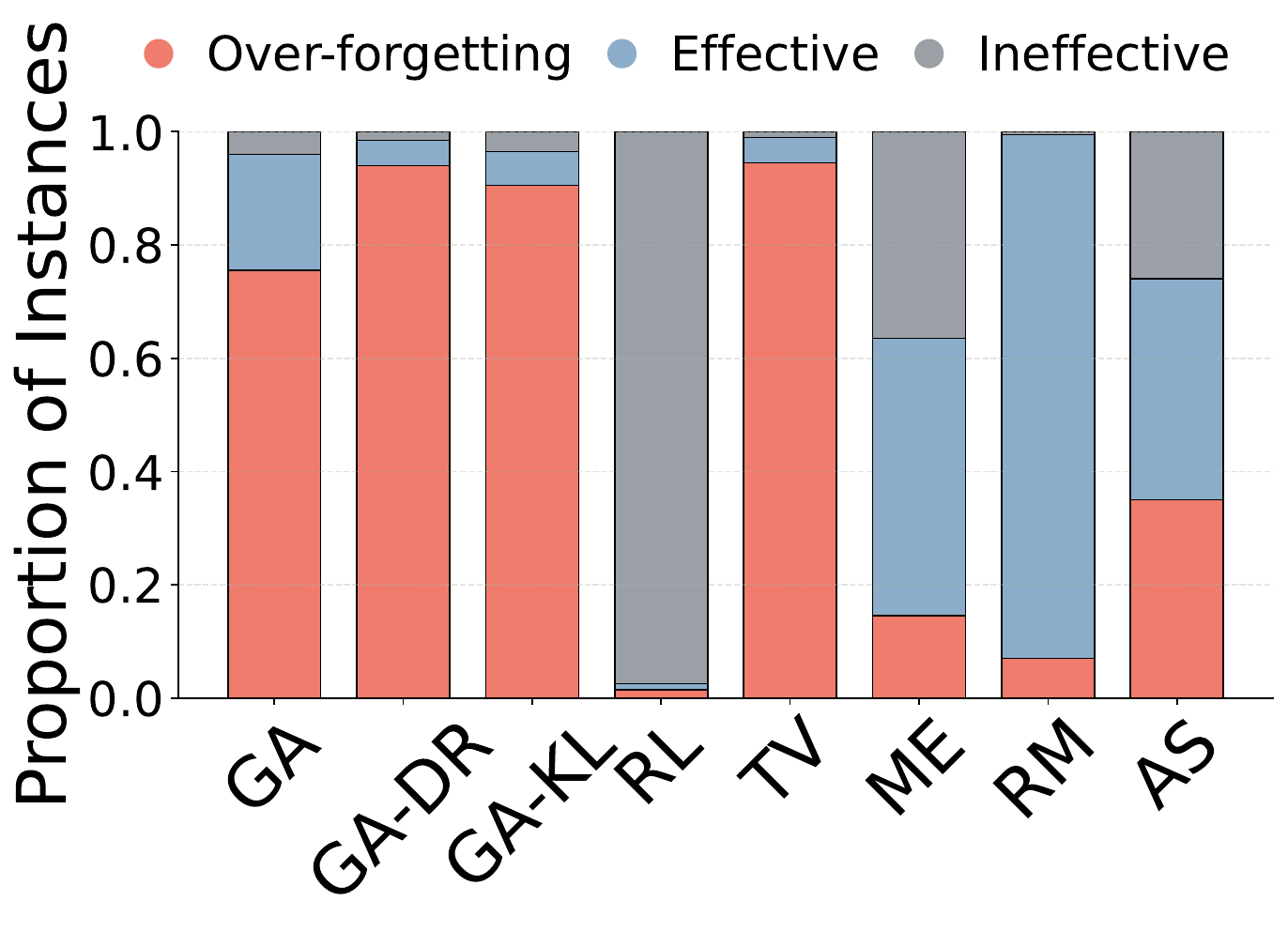}
        \caption{TOFU}
    \end{subfigure}

    \caption{Outcome distribution of LLM unlearning methods on Llama-8B across datasets.}
    \label{fig:distribution-llama-8b}
\end{figure}

We present additional experimental results beyond those shown in the main text to provide a more comprehensive evaluation of the proposed \emph{Kestrel} framework. First, we report detailed distributions of retained instance-specific predictive gain $E_K$ and collateral predictive shift $\Delta G$ across datasets and model scales, covering Llama-1B, Llama-8B, and Qwen-4B (Figures~\ref{fig:ek_gks_box_plot_llama_1b}, \ref{fig:ek_gks_box_plot_llama_8b}, and \ref{fig:ek_gks_box_plot_qwen_4b}). These distributions show how much the two metrics vary across instances for each unlearning method. They also make it possible to distinguish a method that consistently achieves low target retention from one whose typical score is low but whose upper tail contains instances with substantial residual gain. Complementary cumulative distributions of $E_K$ further illustrate dataset-dependent differences in residual target-specific gain and the variability of unlearning behavior across model sizes (Figures~\ref{fig:cdf-llama-1b}, \ref{fig:cdf-llama-8b}, and \ref{fig:cdf-qwen-4b}). The cumulative curves also allow readers to compare the fraction of instances that fall below a given retention threshold. Second, we visualize the joint behavior of $E_K$ and $\Delta G$ to highlight the trade-off between instance-specific forgetting and preservation of predictive capability on matched non-target data under different settings (Figures~\ref{fig:ek_vs_gks_plot_llama_1b} and \ref{fig:ek_vs_gks_plot_llama_8b}). Viewing the two metrics jointly reveals whether methods with similar levels of target retention differ in their collateral effects. The corresponding outcome distributions summarize this trade-off across datasets and model scales (Figures~\ref{fig:distribution-llama-1b} and \ref{fig:distribution-llama-8b}). For each setting, they report the proportions of instances classified as effective unlearning, ineffective unlearning, or collateral degradation under the calibrated thresholds.

\begin{figure}[t]
    \centering
  \begin{subfigure}{0.48\columnwidth}
    \centering
    \includegraphics[width=1\linewidth]{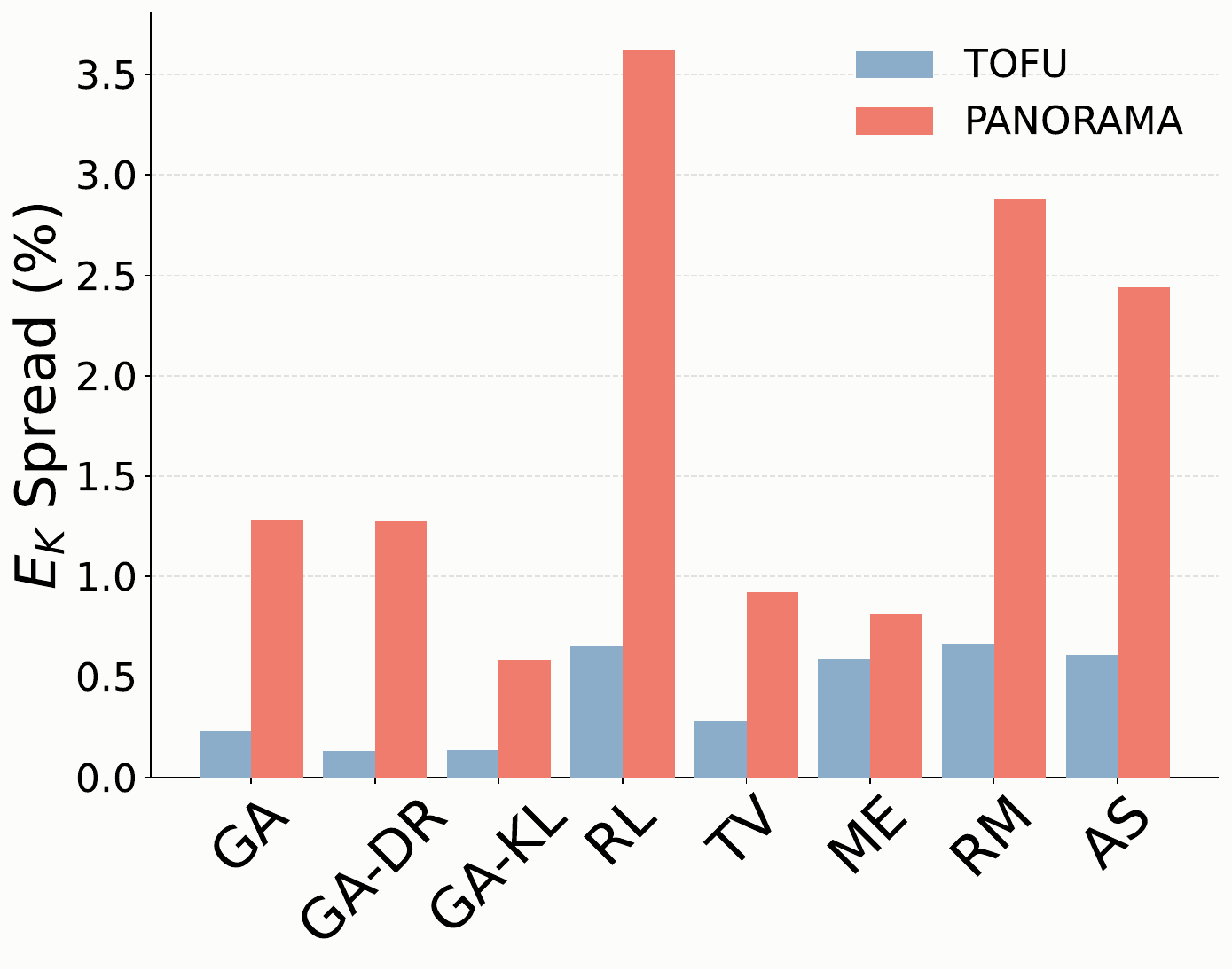}
    \caption{Reference Model Sensitivity}
  \end{subfigure}
  \hfill
  \begin{subfigure}{0.48\columnwidth}
    \centering
    \includegraphics[width=1\linewidth]{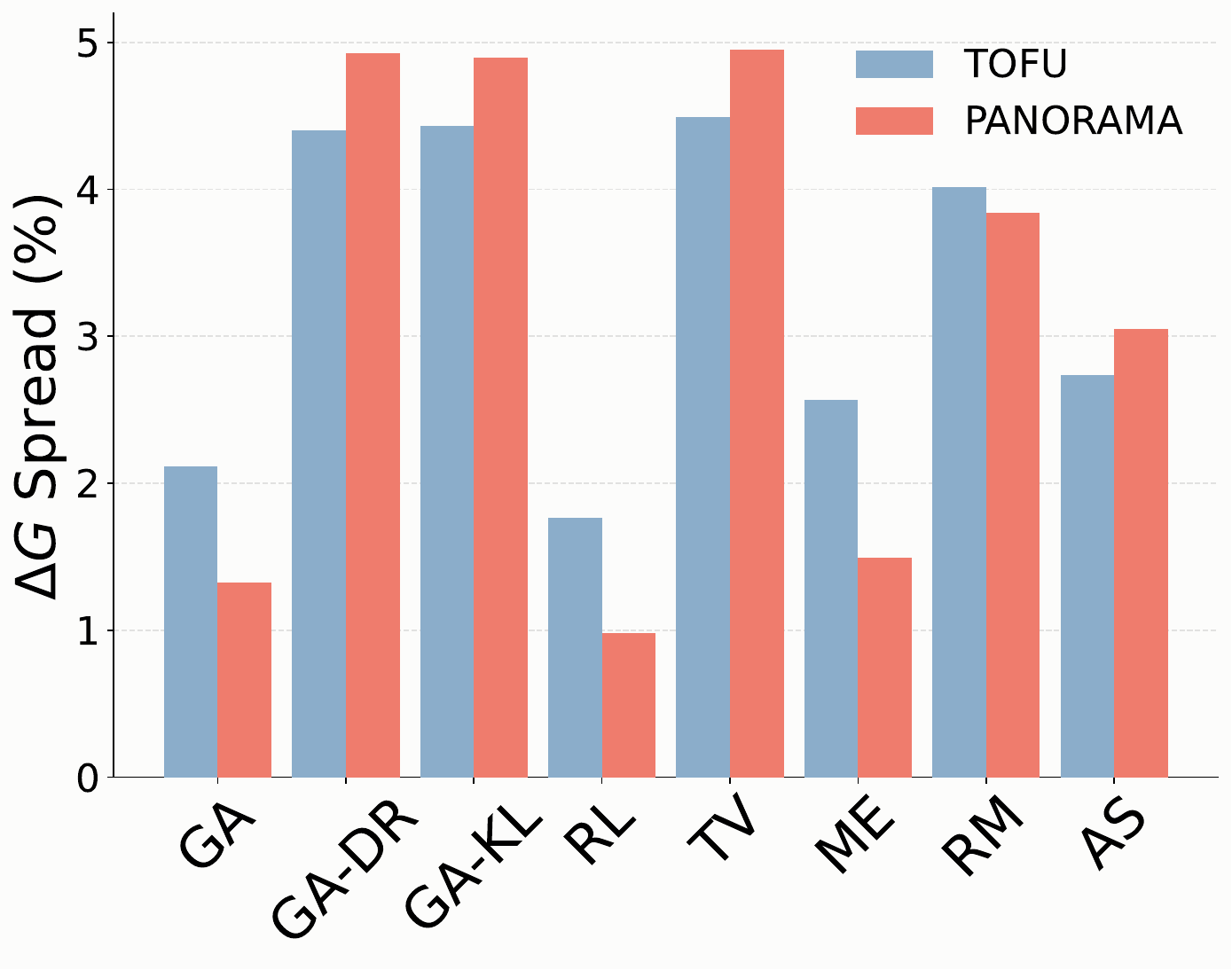}
    \caption{GPD Sensitivity}
  \end{subfigure}
  \caption{Reference Model and GPD Sensitivity on Llama-1B.}
  \label{fig:sensitivity_llama_1b}
\end{figure}

\begin{figure}[t]
    \centering
  \begin{subfigure}{0.48\columnwidth}
    \centering
    \includegraphics[width=1\linewidth]{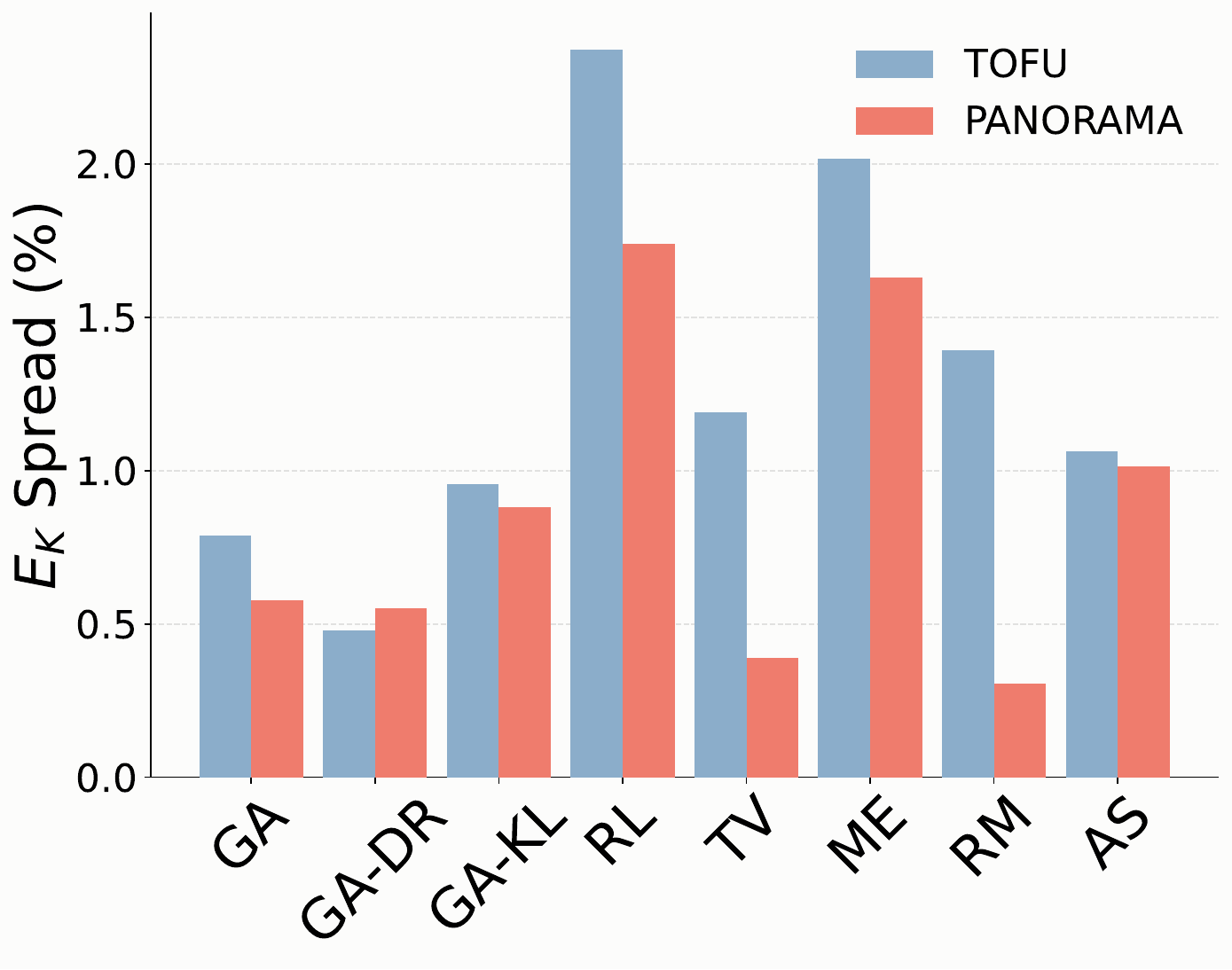}
    \caption{Reference Model Sensitivity}
  \end{subfigure}
  \hfill
  \begin{subfigure}{0.48\columnwidth}
    \centering
    \includegraphics[width=1\linewidth]{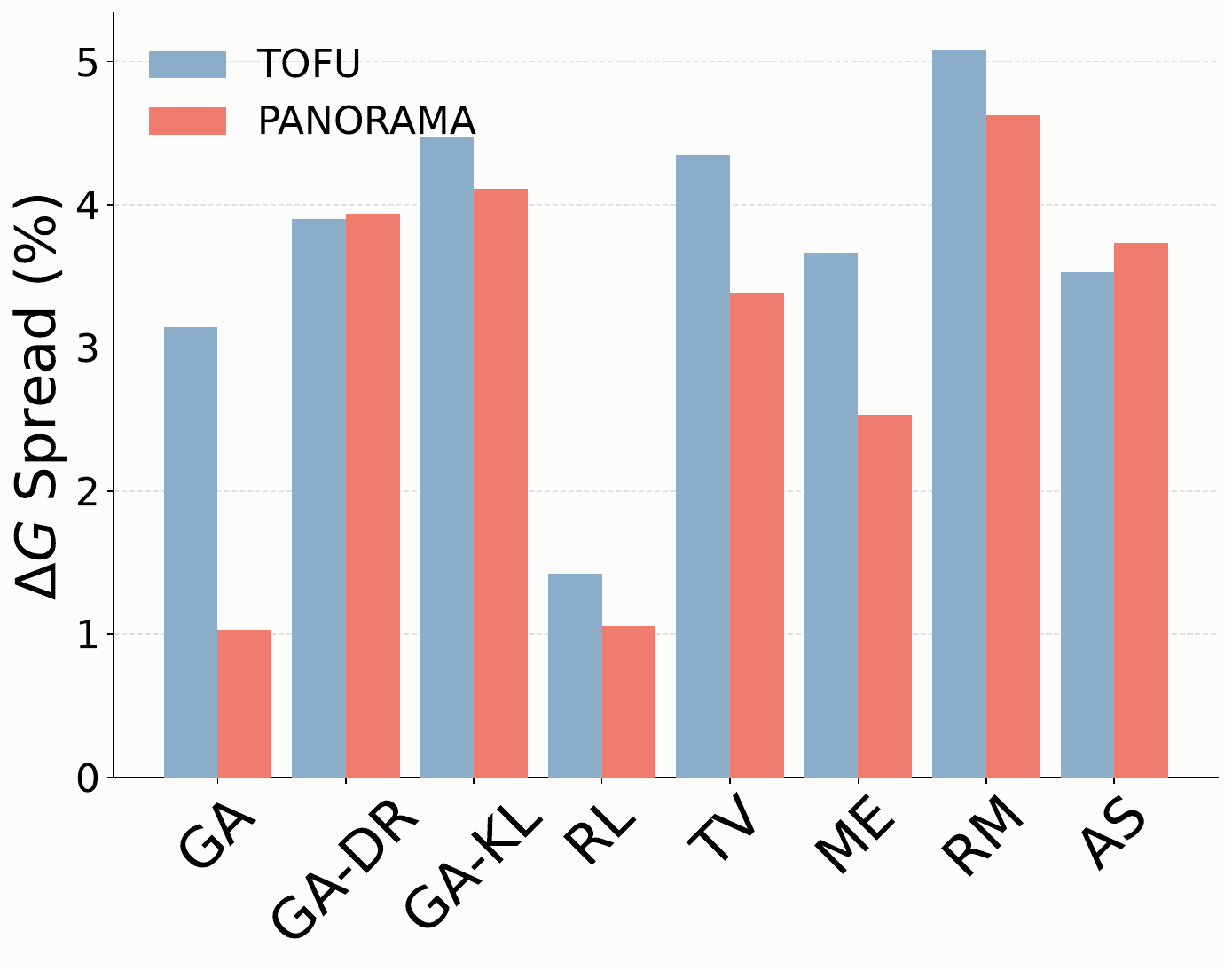}
    \caption{GPD Sensitivity}
  \end{subfigure}
  \caption{Reference Model and GPD Sensitivity on Qwen-4B.}
  \label{fig:sensitivity_qwen_4b}
\end{figure}

\begin{figure}[t]
    \centering
  \begin{subfigure}{0.48\columnwidth}
    \centering
    \includegraphics[width=1\linewidth]{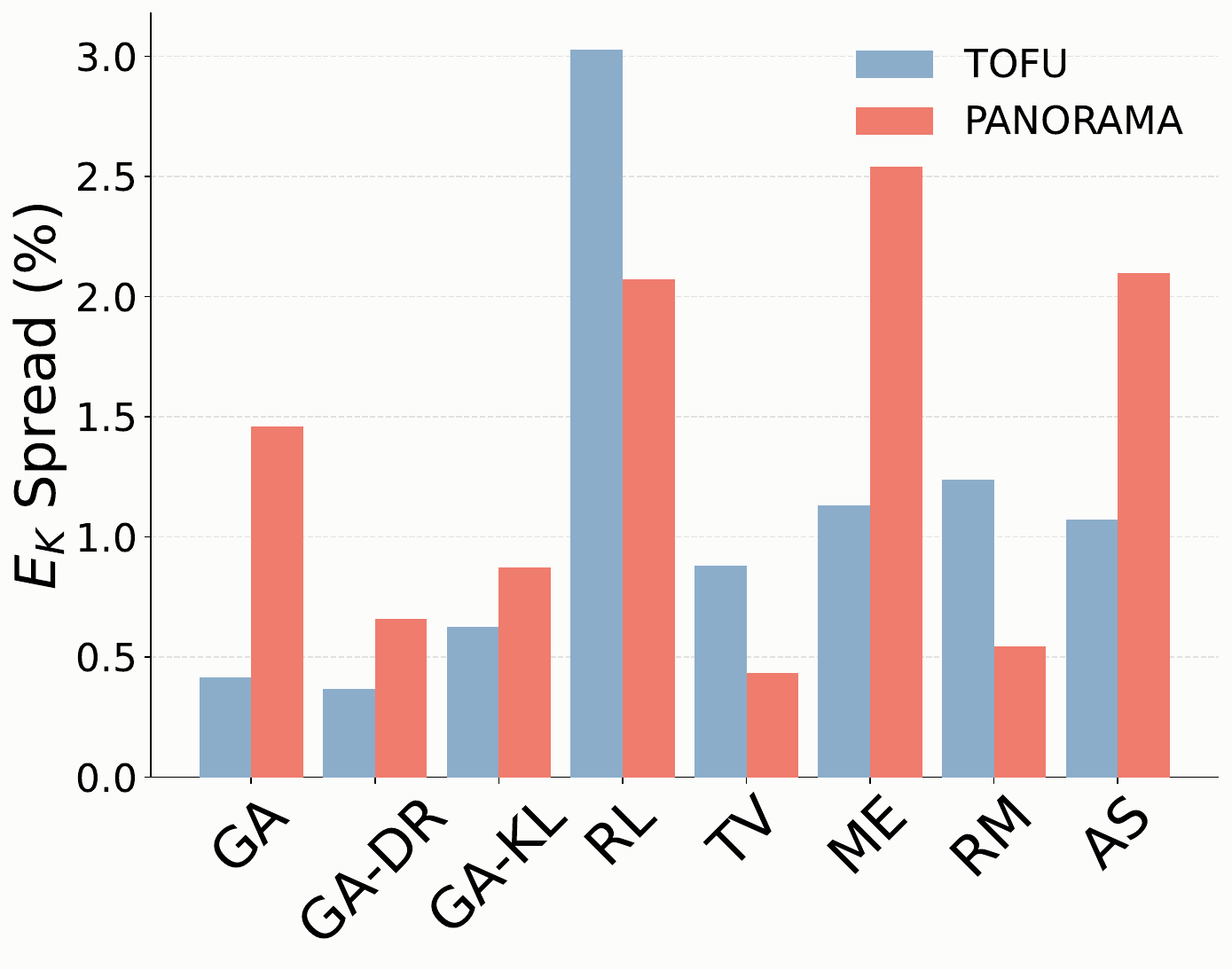}
    \caption{Reference Model Sensitivity}
  \end{subfigure}
  \hfill
  \begin{subfigure}{0.48\columnwidth}
    \centering
    \includegraphics[width=1\linewidth]{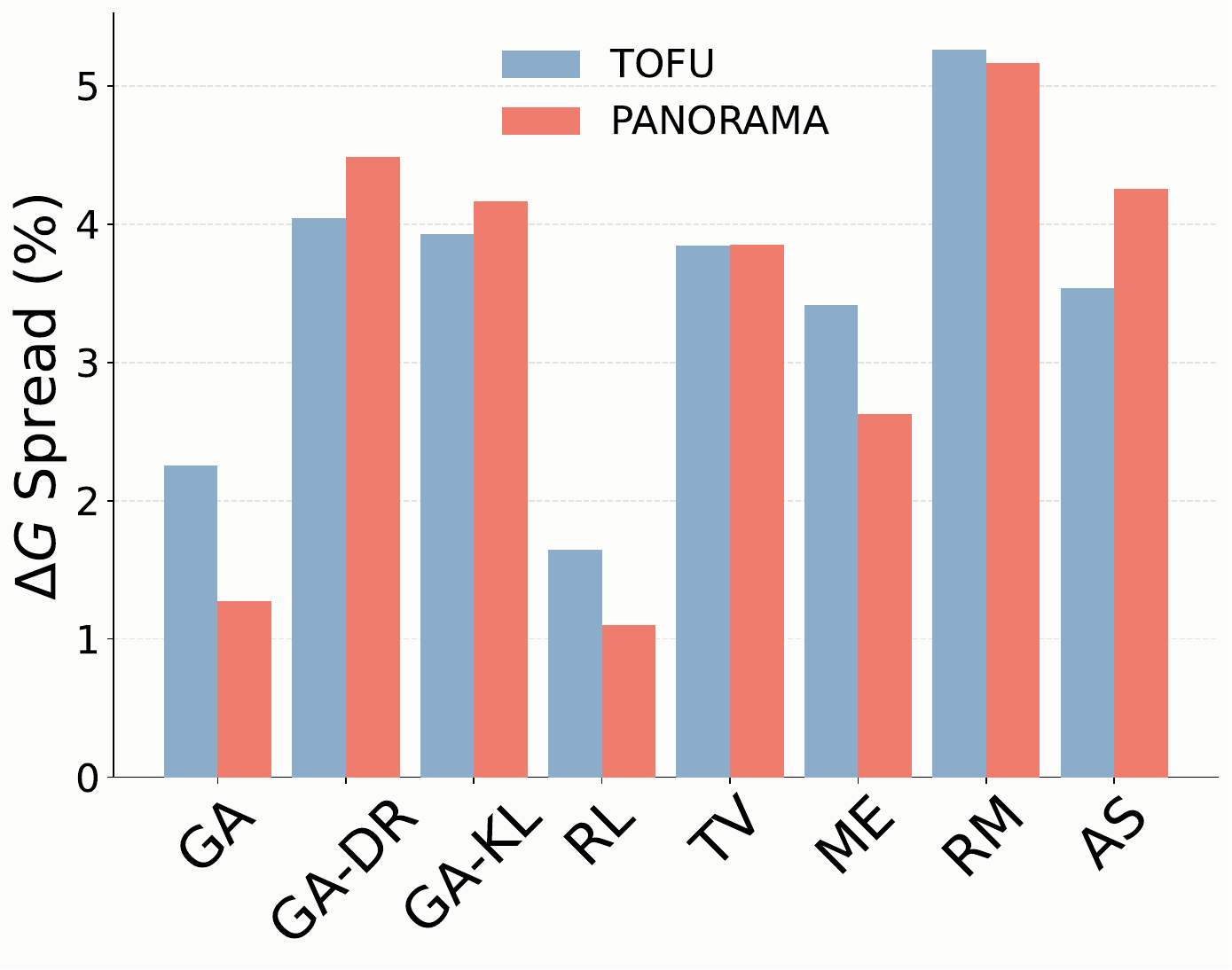}
    \caption{GPD Sensitivity}
  \end{subfigure}
  \caption{Reference Model and GPD Sensitivity on Qwen-8B.}
  \label{fig:sensitivity_qwen_8b}
\end{figure}

We further report sensitivity analyses on Llama-1B, Qwen-4B, and Qwen-8B to examine the robustness of $E_K$ to different reference-model choices and the stability of $\Delta G$ under different general probe datasets (Figures~\ref{fig:sensitivity_llama_1b}, \ref{fig:sensitivity_qwen_4b}, and \ref{fig:sensitivity_qwen_8b}). The reference-model analysis varies the checkpoint used to estimate target-specific gain, while the probe-dataset analysis varies the matched non-target sample used to estimate collateral predictive shift. In the reference-model analysis, we hold the exposed and unlearned checkpoints fixed so that changes in $E_K$ reflect the choice of reference checkpoint. In the probe-dataset analysis, recomputing $\Delta G$ on different matched samples shows how much the estimated collateral shift depends on which non-target instances are used for evaluation. These results complement the representative sensitivity analysis in the main text and show that the observed stability under alternative configurations extends across model families and scales. Together, the supplementary results support the conclusions of the main paper and provide a more detailed account of how the evaluated unlearning methods behave across datasets and model scales under the \emph{Kestrel} framework.

\end{document}